\documentclass[11pt]{article}

\usepackage{amsmath,amssymb,amsfonts,amsthm,mathtools}
\usepackage{thmtools}
\makeatletter
\@ifundefined{newcounteralias}{}{%
  \renewcommand\thmt@autorefsetup{%
    \@xa\def\csname\thmt@envname autorefname\@xa\endcsname
      \@xa{\thmt@thmname}%
  }%
}
\IfFormatAtLeastTF{2024-11-01}{
  \renewcommand*\@addtoreset[2]{%
    \bgroup
      \edef\aliasctr@@truelist{\aliasctr@follow{#2}}%
      \let\@elt\relax
      \expandafter\@cons\aliasctr@@truelist{{#1}}%
    \egroup
    \expandafter\xdef\csname theH#1\endcsname{%
      \expandafter\noexpand\csname theH#2\endcsname.%
      \noexpand\the\noexpand\value{#1}}%
  }
}{}
\makeatother
\usepackage{thm-restate}

\usepackage[utf8]{inputenc}
\usepackage[T1]{fontenc}
\usepackage[tt=false, type1=true]{libertine}
\usepackage[varqu]{zi4}
\usepackage[libertine]{newtxmath}
\usepackage[margin=1in]{geometry}
\usepackage{microtype,parskip}
\usepackage{placeins}
\usepackage{float}

\usepackage{graphicx,xcolor}
\usepackage{booktabs,array,multirow,tabularx}

\usepackage[ruled,vlined]{algorithm2e}
\SetKwInput{KwRequire}{Requires}
\SetAlgoNoLine
\DontPrintSemicolon
\LinesNumbered
\SetKwComment{Comment}{\textcolor{blue}{// }}{}

\usepackage{subcaption}
\definecolor{ForestGreen}{rgb}{0.1333,0.5451,0.1333}
\definecolor{DarkRed}{rgb}{0.65,0,0}
\usepackage[bookmarks]{hyperref}
\hypersetup{
    colorlinks=true,
    linkcolor=DarkRed,
    filecolor=magenta,
    urlcolor=cyan,
    citecolor=ForestGreen,
    linktocpage=true,
    bookmarksopen=true,
    bookmarksnumbered=true
}
\usepackage[nameinlink]{cleveref}
\usepackage{csquotes}
\usepackage[style=alphabetic,natbib=true,maxalphanames=3,minalphanames=3,maxbibnames=99,maxcitenames=3]{biblatex}
\usepackage{xspace,nicefrac}
\theoremstyle{plain}
\newtheorem{theorem}{Theorem}
\newtheorem{corollary}{Corollary}[section]
\newtheorem{lemma}[corollary]{Lemma}

\newtheorem{definition}[corollary]{Definition}
\newtheorem{remark}[corollary]{Remark}

\AddToHook{cmd/appendix/before}{\crefalias{section}{appendix} \crefalias{subsection}{appendix}}

\usepackage{needspace,xurl}
\usepackage{tikz}
\usetikzlibrary{arrows.meta,positioning,calc,decorations.pathreplacing,fit}
\hypersetup{pdftitle={Constructive Arboricity in Almost-Linear Time},pdfauthor={Iman Gholami, Mohammad T. Hajiaghayi, Mahdi JafariRaviz, Alireza Kaviani, Soheil Mohammadkhani, AmirMohammad Shahrezaei}}
\newcommand{\tO}{\widetilde{O}}

\SetKwInput{KwIn}{Input}
\SetKwInput{KwOut}{Output}
\SetKw{Return}{return}
\SetKwFunction{Peel}{Peel}
\SetKwFunction{ExactKCall}{ExactK}
\SetKwFunction{AdditiveOneCall}{AdditiveOne}
\crefname{algocf}{algorithm}{algorithms}
\Crefname{algocf}{Algorithm}{Algorithms}
\newtheorem*{restatedchoose}{Theorem~\ref{thm:choose}}
\newcommand{\cut}{\operatorname{cut}}
\newenvironment{pseudocode}[3]{%
  \begin{algorithm}[H]
  \caption{\textsc{#2}\((#3)\)}
}{\end{algorithm}}
\newcommand{\stepcode}[1]{#1\;}
\newcommand{\codegap}{\BlankLine}
\newenvironment{scopeblock}{\Indp}{\Indm}

\title{Constructive Arboricity in Almost-Linear Time}
\author{
Iman Gholami\textsuperscript{1}\qquad
Mohammad T. Hajiaghayi\textsuperscript{1}\qquad
Mahdi JafariRaviz\textsuperscript{1}\\
Alireza Kaviani\textsuperscript{2}\qquad
Soheil Mohammadkhani\textsuperscript{2}\qquad
AmirMohammad Shahrezaei\textsuperscript{2}\\[1.5ex]
{\normalsize\textsuperscript{1}University of Maryland\qquad
\textsuperscript{2}Independent Researcher}
}
\date{}

\begin{document}
\maketitle
\begingroup
\renewcommand{\thefootnote}{}
\begin{NoHyper}
\footnotetext{\raggedright Email: \texttt{\{imangholami77,\allowbreak hajiaghayi,\allowbreak mahdijafariraviz,\allowbreak akaviani05,\allowbreak mohammadkhani.soheil,\allowbreak s.a.m.shahrezaei\}@gmail.com}}
\end{NoHyper}
\endgroup

\begin{abstract}
The arboricity of a graph is the minimum number of forests into which
its edges can be partitioned. For simple graphs with $n$ vertices and
$m$ edges, Gholami et al.~\cite{GHJ26} find an optimal partition in
$\min\{n^{2+o(1)},m^{4/3+o(1)}\}$ time. We give a deterministic
algorithm that finds the arboricity and an optimal forest partition of
a multigraph with $n$ vertices and $m$ edges in $m^{1+o(1)}$ time.
\end{abstract}

\newpage
\tableofcontents
\newpage

\section{Introduction}\label{sec:intro}

Let $G=(V,E)$ be an undirected multigraph with $n$ vertices and $m$ edges. We allow parallel edges and count each copy separately, but we forbid loops. A \emph{forest} is a graph with no cycle. The \emph{arboricity} $a(G)$ is the minimum number of forests that partition $E$, with $a(G)=0$ when $E$ is empty. We view a partition into $k$ forests as an edge coloring with colors $1,\dots,k$ where each color forms a forest. In a multigraph, two parallel edges form a cycle of length two, so they need different colors. For any $S \subseteq V$, let $e_G(S)$ count the edges of $G$ with both endpoints in $S$. Each forest has at most $|S|-1$ edges inside $S$, so $k$ forests require $e_G(S) \le k(|S|-1)$ for every nonempty $S \subseteq V$. The Nash--Williams theorem~\cite{NashWilliams} shows that this condition is also enough: when $G$ has at least one edge,
\begin{equation*}
  a(G) = \max_{\substack{S \subseteq V \\ |S| \ge 2}} \left\lceil \frac{e_G(S)}{|S|-1} \right\rceil.
\end{equation*}
Arboricity is a basic measure of graph sparsity. Graphs of small arboricity allow faster algorithms for subgraph listing~\cite{chiba1985arboricity,eppstein1994arboricity} and distributed symmetry breaking~\cite{barenboim2010sublogarithmic}. We study how fast one can compute $a(G)$ and an optimal forest partition.

Because the edge sets of forests in $G$ are the independent sets of a matroid, Edmonds's matroid partition algorithm~\cite{Edmonds} runs in polynomial time. Picard and Queyranne~\cite{picard1982network} reduce the problem to $O(n)$ maximum-flow calls, and Gabow and Westermann~\cite{gabow1992forests} specialize matroid partition to forests. For simple graphs, Gabow~\cite{gabow1998graphic} achieves $O(m^{3/2}\log(n^2/m))$ time. Another route orients edges with outdegree at most $k$ and packs $k$ edge-disjoint directed spanning trees (arborescences)~\cite{edmonds1973edge,gabow1991matroid,berczi2010packing}. Combining exact orientation via almost-linear flow~\cite{van2023deterministic} with Gabow's algorithm~\cite{gabow1991matroid} takes $m^{1+o(1)} + O(m \cdot a(G)\log n)$ time. More generally, the $k$-forest problem asks for $k$ forests of maximum size and solves our task at $k = a(G)$. For it, matroid partition achieves $\tO(m + (kn)^{3/2})$ time~\cite{blikstad2023fast,quanrud2024faster}, where $\tO$ hides polylogarithmic factors. Arkhipov and Kolmogorov~\cite{arkhipov2026faster} give $O(k^3\min\{kn,m\}\log^2 n + km^{1+o(1)})$ time, while for multigraphs Zhou~\cite{Zhou26} gives $\tO(km^{1+o(1)} + k^5 n)$ time.

Multigraphs break these bounds and recent simple-graph methods. In a simple graph, $e_G(S) \le \binom{|S|}{2}$ forces $a(G) = O(\sqrt{m})$, keeping the arborescence bound at most $m^{3/2+o(1)}$. In a multigraph, two vertices can share all $m$ edges as parallel copies, so $a(G)$ can reach $m$. Any bound growing with $a(G)$ or $k$ is therefore not almost linear. For simple graphs, Gholami et al.~\cite[Theorem~1]{GHJ26} achieve $\min\{n^{2+o(1)}, m^{4/3+o(1)}\}$ time, almost linear when $m = \Theta(n^2)$. Their approach fails on multigraphs in two ways. First, in simple graphs, $a(G)$ exceeds the smallest possible maximum outdegree of an orientation by at most one, and their method starts from such an orientation. In a multigraph, $m$ parallel edges between two vertices have arboricity $m$, yet admit an orientation of outdegree $\lceil m/2 \rceil$. Orientations thus no longer stay close to forest partitions. Second, they delete $O((n/k)\log n)$ vertices and reinsert them one by one using $O(nk+m)$-size flow networks~\cite[Theorem~4]{GHJ26}. That size is too large when $k$ nears $m$, and even on simple graphs it is almost linear only when $m = \Theta(n^2)$. Finally, Cen et al.~\cite{cen2025fast} reduce computing the value $a(G)$, even for weighted graphs, to directed global minimum cut. Fleischmann et al.~\cite{fleischmann2026directedglobalminimumcut} solve that cut problem in almost-linear time, so together they find the number $a(G)$ in almost-linear time. Chandrasekaran and Sagar~\cite[Section~1.2]{chandrasekaran2026canonical} find the same number more directly, by a reduction to maximum flow instead of directed minimum cut. Their algorithm is randomized and runs in almost-linear time when edge weights are polynomially bounded. Neither route finds the forests. Independently and concurrently, Terao~\cite[Theorem~2]{Terao26} finds an optimal forest partition of a multigraph in $m^{1+o(1)}$ time with a randomized algorithm. Our algorithm is deterministic and uses a very different approach.

\subsection{Main results}

We compute $a(G)$ and an optimal forest partition deterministically in almost-linear time at every density.

\begin{restatable}[Exact arboricity]{theorem}{thmMain}
\label{thm:main}
Given a multigraph with $n$ vertices and $m$ edges, a deterministic algorithm computes its arboricity and a partition of its edges into that many forests in $O(n)+m^{1+o(1)}$ time.
\end{restatable}

To compute $a(G)$, we test whether $k$ forests suffice for a fixed positive integer $k$. A \emph{violating set} is a set $S$ of at least two vertices with $e_G(S) > k(|S|-1)$. Each forest holds at most $|S|-1$ edges inside $S$, so a violating set proves that $k$ forests are not enough. Section~\ref{sec:prelim} defines all terms formally.

\begin{restatable}[Partition into $k$ forests]{theorem}{thmPartition}
\label{thm:partition}
Given a multigraph $G$ with $n$ vertices and $m$ edges and a positive integer $k$, a deterministic algorithm finds either a partition of the edges of $G$ into $k$ forests or a violating set. Its flow networks have $O(m\log k\log^2 m)$ arcs in total, and its other work takes $O(n+m\log k\log^2 m)$ time.
\end{restatable}

Theorem~\ref{thm:partition} counts directed edges, or \emph{arcs}, across all flow networks. Every network is feasible with polynomially bounded integer parameters. By van den Brand et al.~\cite[Theorem~1.1 and Lemma~4.1]{van2023deterministic} (Lemma~\ref{lem:mincost}), an $a$-arc network takes $a^{1+o(1)}$ time. If $k \ge m$, giving each edge its own color takes $O(1+m)$ time with no flow. Otherwise $\log k \le \log m$, and Section~\ref{sec:full} shows the $O(m\log^3 m)$ arcs take $m^{1+o(1)}$ time, giving $O(n)+m^{1+o(1)}$ total time.

Theorem~\ref{thm:main} follows by binary search over $k$, returning $0$ if $m = 0$. One $O(n+m)$ scan drops isolated vertices, leaving at most $2m$ vertices without changing $a(G)$. Since $1 \le a(G) \le m$ and extra colors stay valid, binary search over $\{1,\dots,m\}$ takes $O(\log m)$ calls to Theorem~\ref{thm:partition}. Together they use $O(m\log^4 m)$ arcs and other work, taking $O(n)+m^{1+o(1)}$ time. When $a(G) > 1$, the violating set at $k = a(G)-1$ certifies optimality.

\subsection{Overview of the algorithm}

Fix a positive integer $k < m$. We first remove low-degree vertices so that $kn \le 2m$. Repeatedly deleting any vertex of current degree at most $k$ and saving its edges takes $O(n+m)$ time. Any violating set of the remaining graph also violates $G$. Conversely, restoring removed vertices in reverse order extends any $k$-coloring: each brings back at most $k$ edges, which get distinct colors without cycles. If no vertex remains, we are done. Otherwise every remaining vertex has degree at least $k+1$, giving $(k+1)n \le 2m$, so $kn \le 2m$ and $n \le m$. Calling this graph $G=(V,E)$, we color it in $O(\log n)$ rounds from $D=V$ and $t=1$. Each round starts with $D \subseteq V$, an integer $t \ge 1$, and a complete coloring of $G-D$ (deleting $D$ and its edges). It either finishes $G$ or shrinks $D$ while doubling $t$.

\paragraph{Adding edges at one vertex (Section~\ref{sec:star}).}
Our basic move adds one vertex $r$ and its edges (a star at $r$) to a colored multigraph $H-r$. Call edges of $H-r$ \emph{old} and edges at $r$ \emph{new}. A \emph{partial coloring} colors some edges with $1,\dots,k$ so each color is a forest. We keep all old edges colored, possibly recoloring them, and color as many new edges as possible. When some stay uncolored, we also want a certificate that no coloring does better.

For simple graphs, Gholami et al.~\cite[Theorem~4]{GHJ26} either color all edges of $H$ or report that no such coloring exists. We extend their method to parallel edges and to the case where some new edges must stay uncolored. Ideas~1 and~3 below come from their method, and idea~4 adapts their certificate.

When $k < m$, four ideas solve this with one $O(m)$-arc flow.
\begin{enumerate}
  \item \textbf{Directions.} We root each old tree and direct edges toward the root. Each vertex then starts, or is the \emph{tail} of, at most one edge per color and at most $k$ overall.
  \item \textbf{A flow chooses the tails.} Choosing tails is a flow problem. Old edges pick either endpoint, and each new edge $rv$ picks $v$ or pays a high rejection cost. Each $v \neq r$ has capacity $k$, and $r$ is never a tail. Making a color node only when $v$ meets an old edge of color $j$ gives at most $2m$ nodes and $O(m)$ arcs. This avoids the $O(nk+m)$ size of~\cite[Theorem~4]{GHJ26}.
  \item \textbf{Costs that prevent cycles.} Capacity $k$ lets us give each vertex's outgoing edges distinct colors, yet a color could still form a cycle (including parallel edges). We stop cycles with small depth-based costs when an old color is reused at a vertex, charging more near the root. Preferring old colors ensures any edge changing color reversed toward a shallower tail. Any cycle in a new color is then a directed cycle of old edges with a color change. Reversing it keeps accepted edges and tail counts while moving changed edges back to deeper tails, lowering the cost.
  \item \textbf{A certificate of optimality.} Searching along directed old edges from rejected edges reaches only vertices with $k$ outgoing edges. Otherwise, reversing a path would accept one more edge. Adding $r$ gives a \emph{tight set} $S$: a nonempty set with $k(|S|-1)$ colored edges inside it. Since $k$ forests hold at most $k(|S|-1)$ edges inside $S$ and every new edge outside $S$ is colored, no coloring does better.
\end{enumerate}

\begin{restatable}[Adding edges at one vertex]{theorem}{thmStar}
\label{thm:star}
Let $H$ be a multigraph with $n$ vertices and $m$ edges, let $r$ be a vertex of $H$, and suppose the edges of $H-r$ are colored with $k$ colors. An algorithm finds a partial coloring of $H$ with $k$ colors that colors every edge of $H-r$ and colors as many edges at $r$ as any such partial coloring can. It also finds a tight set $S$ that contains $r$ and both endpoints of every uncolored edge, with $S=\{r\}$ if no edge is uncolored. It solves at most one minimum-cost flow problem on a network with $O(m)$ arcs and does $O(n+m)$ other work.
\end{restatable}

\paragraph{Adding a set of vertices (Section~\ref{sec:add}).}
Adding $D$ one vertex at a time takes $|D|$ flows. Instead, we add a group $U$ of new vertices at once. During the algorithm, some vertex sets are merged permanently into single vertices called \emph{blocks}. Each block stores the colored edges inside it. We identify $U$ into one vertex $r$ and set aside edges inside $U$. Theorem~\ref{thm:star} colors as many edges at $r$ as possible and returns a tight set $S$ containing $r$. Splitting $r$ back into $U$ gives $X = (S \setminus \{r\}) \cup U$, a set of current blocks trapping all uncolored edges. Since $S$ has $|X|-|U|+1$ vertices and is tight, each color spans $S$ with $|X|-|U|$ edges. Splitting $r$ leaves $k(|X|-|U|)$ colored edges inside $X$, while contracting $X$ keeps each color a forest outside $X$.

If every new edge is colored, we stop. Otherwise an integer $t \ge 1$ compares $|X|$ with $t|U|$.
\begin{itemize}
  \item \textbf{Merge ($|U| = 1$ or $|X| > t|U|$).} We keep the new colors, store the $k(|X|-|U|)$ colored edges inside $X$, and merge $X$ into one block holding the uncolored edges. Against $k(|X|-1)$ possible forest edges across $X$, this leaves $k(|U|-1)$ places unfilled while cutting the block count by $|X|-1$. This loss is $0$ if $|U|=1$, and below $k(|X|-1)/t$ if $|X| > t|U|$ (as $t|U| \le |X|-1$). The block count starts at $n$ and never drops below $1$, so the reductions add up to at most $n-1$. Hence all merges together leave at most $k(n-1)/t$ places unfilled. A final scan checks each block $b$: any with $e_G(b) > k(|b|-1)$ is violating, and otherwise at most $k(n-1)/t$ edges stay uncolored.
  \item \textbf{Divide ($|U| \ge 2$ and $|X| \le t|U|$).} We keep new colors outside $X$, restore old colors inside $X$, and halve $U$. We recursively add each half inside $X$ (edges between halves wait for the second) and reattach outside edges. Since $|X| \le t|U|$, each half sees at most $k(|X|-1) \le kt|U|$ old edges. Disjoint groups over $O(\log n)$ levels give $O((m+kt|D|)\log n)$ flow arcs.
\end{itemize}
For fixed $k$ and $t$, a set $S \subseteq V$ is \emph{dense} in $G$ if $e_G(S) > k(1-1/t)|S|$.

\begin{restatable}[Adding a set of vertices]{theorem}{thmAdd}
\label{thm:add}
Let $G$ be a multigraph with $n \ge 1$ vertices and $m$ edges, let $D$ be a set of vertices of $G$, and let $t$ be a positive integer. Suppose the edges of $G-D$ are colored with $k$ colors. An algorithm finds either a violating set or a partial coloring of $G$ with $k$ colors that colors every edge of $G-D$ and leaves at most $k(n-1)/t$ edges uncolored. In the second case, no edge is left uncolored if $2t \ge n$ or if $G$ has no dense set. Its flow networks have $O((m+kt|D|)\log n)$ arcs in total, and its other work takes $O((n+m+kt|D|)\log n)$ time.
\end{restatable}

Unfilled places occur only at a merge with $|U| \ge 2$, which needs $|X| > t|U|$. If $2t \ge n$, any $|U| \ge 2$ gives $t|U| \ge 2t \ge n \ge |X|$, preventing such merges. If $G$ has no dense set, take the first merge with $|U| \ge 2$ and let $R$ be the original vertices in $X$. Earlier merges left no unfilled places, so the blocks of $X$ already store $k(|R|-|X|)$ edges. Adding the $k(|X|-|U|)$ newly colored edges gives $e_G(R) \ge k(|R|-|U|)$. Since $R$ is not dense, $e_G(R) \le k(1-1/t)|R|$, forcing $|X| \le |R| \le t|U|$ and contradicting $|X| > t|U|$.

\paragraph{Removing dense sets (Section~\ref{sec:choose}).}
To reach the dense-free case of Theorem~\ref{thm:add}, \textsc{ReduceDensity} (Theorem~\ref{thm:choose}) takes a partial coloring ($u$ uncolored edges) and an integer $1 \le t \le n$. In $O(m+kn)$ time, it finds $A$ of size $O((n/t + u/k)\log k)$ leaving $G-A$ with no dense set. First, add a root $r$ making each color a spanning tree, with degree-based weights totaling $O(n/t + u/k)$. We remove negative weights by shifting weight from parents to negative-weight leaves, detaching them, and reconnecting them to $r$. Every dense set then contains a subset weighing more than its leaving edges in some tree. In that tree's depth-first order from $r$, the subset splits into at most that many consecutive intervals, so one weighs over $1$. Splitting each order into disjoint groups of weight at least $1/3$ puts a whole group in that interval. Each vertex lies in at most $k$ groups and scaled weights give a fractional cover, so greedy set cover uses $O((n/t + u/k)\log k)$ vertices.

\begin{figure}[htbp]
\centering
\begingroup
\definecolor{roundblue}{RGB}{35,88,137}
\definecolor{roundgreen}{RGB}{34,110,60}
\definecolor{roundred}{RGB}{150,35,35}
\tikzset{
  rbox/.style={
    rectangle, rounded corners=3pt,
    draw=roundblue!80!black, fill=roundblue!5,
    line width=0.75pt, align=center,
    inner xsep=6pt, inner ysep=5pt,
    font=\small
  },
  rstate/.style={
    rbox, draw=black!65, fill=black!3
  },
  rinit/.style={
    rectangle, rounded corners=3pt,
    draw=black!50, fill=white,
    line width=0.7pt, align=center,
    inner xsep=6pt, inner ysep=4pt,
    font=\small
  },
  rdone/.style={
    rectangle, rounded corners=3pt,
    draw=roundgreen, fill=roundgreen!6,
    line width=0.75pt, align=center,
    inner xsep=6pt, inner ysep=4pt,
    font=\small
  },
  rviol/.style={
    rectangle, rounded corners=3pt,
    draw=roundred, fill=roundred!6,
    line width=0.75pt, align=center,
    inner xsep=6pt, inner ysep=4pt,
    font=\small
  },
  rarrow/.style={
    -{Latex[length=2.2mm,width=1.5mm]},
    draw=black!70, line width=0.8pt
  },
  rlabel/.style={
    font=\footnotesize, align=center, text=black!85
  }
}
\begin{tikzpicture}[x=1cm, y=1cm]
  % Main 2x2 cycle
  \node[rstate, text width=5.6cm] (start) at (0, 0) {%
    \textbf{Start of round}\\
    Set $D \subseteq V$, parameter $t$\\
    Complete coloring of $G - D$\\
    Invariant: $t|D| = O(n \log k)$%
  };

  \node[rbox, text width=5.6cm] (step1) at (8.4, 0) {%
    \textbf{Step 1: Add $D$} (Theorem~\ref{thm:add})\\
    Partial coloring $c_1$ of $G$\\
    All of $G - D$ colored;\\
    at most $k(n-1)/t$ edges uncolored%
  };

  \node[rbox, text width=5.6cm] (step2) at (8.4, -3.5) {%
    \textbf{Step 2: Choose $A$} (Theorem~\ref{thm:choose})\\
    Run \textsc{ReduceDensity} on $c_1$ and $t$\\
    $|A| = O((n/t)\log k)$\\
    $G - A$ has no dense set%
  };

  \node[rbox, text width=5.6cm] (step3) at (0, -3.5) {%
    \textbf{Step 3: Color $G - A$} (Theorem~\ref{thm:add})\\
    Start from $c_1$ on $G - (D \cup A)$\\
    Add $D \setminus A$ inside $G - A$ with $t$\\
    (no dense set, so complete)%
  };

  % Entry and exit nodes
  \node[rinit] (init) at (0, 2.55) {%
    \textbf{Initialize:} $D \gets V$, $t \gets 1$%
  };

  \node[rdone, text width=5.4cm] (done1) at (8.4, 2.55) {%
    \textbf{Return} complete coloring of $G$\\
    or violating set of $G$%
  };

  \node[rviol, text width=4.8cm] (done3) at (0, -5.85) {%
    \textbf{Return} violating set of $G$%
  };

  % Arrows
  \draw[rarrow] (init.south) -- (start.north);

  \draw[rarrow] (start.east) -- (step1.west);

  \draw[rarrow] (step1.north) -- (done1.south)
    node[midway, right=4pt, rlabel, align=left] {done\\(always if $2t \ge n$)};

  \draw[rarrow] (step1.south) -- (step2.north)
    node[midway, right=4pt, rlabel, align=left] {incomplete\\($2t < n$)};

  \draw[rarrow] (step2.west) -- (step3.east)
    node[midway, above=3pt, rlabel] {$A \subseteq V$};

  \draw[rarrow] (step3.south) -- (done3.north)
    node[midway, right=4pt, rlabel, align=left] {violating set};

  \draw[rarrow] (step3.north) -- (start.south)
    node[midway, right=4pt, rlabel, align=left] {complete coloring of $G - A$\\$D \gets A$,\ $t \gets 2t$};
\end{tikzpicture}
\endgroup
\caption{One round of Algorithm~\ref{alg:partition-rounds} (Section~\ref{sec:full}). If Step~1 is incomplete, $2t < n$ and Step~2 leaves $G - A$ with no dense set. Step~3 colors $G - A$ or finds a violating set. Setting $D \gets A$ and $t \gets 2t$ keeps $t|D| = O(n \log k)$.}
\label{fig:round-diagram}
\end{figure}
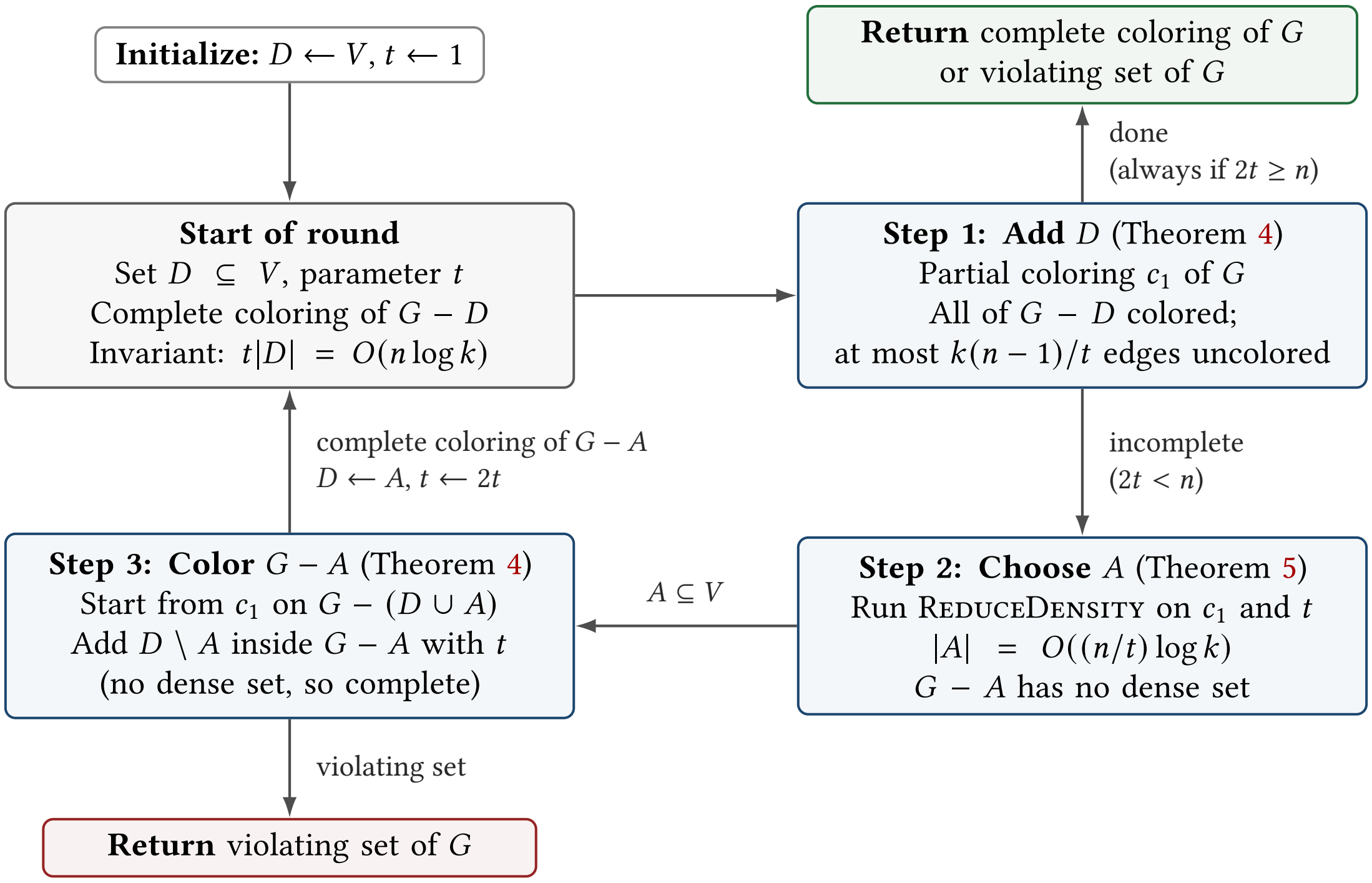

\paragraph{The rounds (Section~\ref{sec:full}).}
We combine Theorems~\ref{thm:add} and~\ref{thm:choose} in rounds (Algorithm~\ref{alg:partition-rounds} in Section~\ref{sec:full}, Figure~\ref{fig:round-diagram}). Starting from $D = V$ and $t = 1$, each round begins with a complete coloring of $G-D$ and runs three steps.
\begin{enumerate}
  \item \textbf{Add $D$.} Call Theorem~\ref{thm:add} on $D$ and $t$, stopping on a violating set or complete coloring. Otherwise it gives a partial coloring $c_1$ keeping $G-D$ colored with at most $k(n-1)/t$ uncolored edges, so $2t < n$.
  \item \textbf{Choose $A$.} Run \textsc{ReduceDensity} (Theorem~\ref{thm:choose}) on $c_1$ and $t$. With $u < kn/t$ uncolored edges, it returns $A \subseteq V$ of size $O((n/t)\log k)$ so that $G-A$ has no dense set.
  \item \textbf{Color $G-A$.} Restrict $c_1$ to $G-(D \cup A)$ and add $D \setminus A$ in $G-A$ via Theorem~\ref{thm:add} with $t$. With no dense set, we find a violating set (valid in $G$) or color $G-A$ completely and set $D \gets A$, $t \gets 2t$.
\end{enumerate}

% !TeX root = ../main.tex

Every round starts with $t|D| = O(n \log k)$ (with $\log k \ge 1$, Section~\ref{sec:prelim}). This holds at round one ($t|D| = n$), and later rounds give $2t|A| = O(n \log k)$, with a fixed constant since $|A|$ depends only on $n$, $t$, and $k$. Since $kn \le 2m$ and $n \le m$, we get $kt|D| = O(m \log k)$, so each call to Theorem~\ref{thm:add} uses $O(m \log k \log n)$ arcs and other work. Step~2 takes $O(m+kn) = O(m)$ time with no flow. Theorem~\ref{thm:choose} avoids linear dependence on $k$: taking one endpoint per uncolored edge from Step~1 already colors $G-A$, but with $|A| \le kn/t$. Doubling $t$ reaches $2t \ge n$ in $\lceil \log_2 n \rceil$ rounds, so Step~1 finishes and $O(\log n) = O(\log m)$ rounds give Theorem~\ref{thm:partition}.

\paragraph{Organization.}
Section~\ref{sec:prelim} gives notation, contraction and expansion lemmas, and Lemma~\ref{lem:mincost}. Sections~\ref{sec:star}, \ref{sec:add}, and~\ref{sec:choose} prove Theorems~\ref{thm:star}, \ref{thm:add}, and~\ref{thm:choose}. Section~\ref{sec:full} proves Theorems~\ref{thm:partition} and~\ref{thm:main} and notes a small-$k$ variant.

\section{Preliminaries}\label{sec:prelim}

This section sets up our notation for graphs, colorings, and density. We also prove lemmas on contracting and expanding forests. Finally, we state our minimum-cost flow subroutine.

\paragraph{Graphs, degrees, and cuts.}
Throughout the paper, $G=(V,E)$ is an undirected multigraph with $n=|V|$ vertices and $m=|E|$ edges. Every edge joins two distinct vertices, so $G$ has no loops. Several \emph{parallel edges} may join the same pair of vertices. We count each copy separately.

For $S \subseteq V$, the \emph{induced subgraph} $G[S]$ has vertex set $S$ and every edge of $G$ with both endpoints in $S$. We write $e_G(S)$, or $e(S)$, for the number of these edges. Let $\cut_G(S)$ be the number of edges of $G$ with exactly one endpoint in $S$. For an edge set $F$, let $\cut_F(S)$ be the same count in $F$. The degree $\deg_G(v)$ counts all edges at $v$, including parallel copies. A vertex of degree $0$ is \emph{isolated}. Deleting a set $A \subseteq V$ and its incident edges leaves $G-A$. For one vertex $r$, we write $G-r$ for $G-\{r\}$.

\paragraph{Walks, forests, colorings, and arboricity.}
A \emph{walk} is an alternating sequence of vertices and edges. Each edge joins the vertex before it to the vertex after it. A walk is \emph{closed} if it starts and ends at the same vertex. A \emph{path} is a walk with no repeated vertices. Repeating an edge would repeat its endpoints, so a path also uses each edge at most once. A \emph{cycle} is a closed walk of at least two distinct edges that repeats no vertex except its start and end. Two parallel edges between the same two vertices form a cycle of length $2$.

\begin{lemma}[Cycles from closed walks]\label{lem:closed-walk}
In a loopless multigraph, every closed walk with at least one edge that uses each edge at most once contains a cycle.
\end{lemma}
\begin{proof}
The whole walk is closed and has at least one edge. Take a shortest closed subwalk with at least one edge. Because the graph has no loops, this subwalk has at least two edges. Those edges are distinct because the original walk uses each edge at most once. Suppose the same vertex appears at two distinct positions other than the start and end. Then the part between them is a shorter closed subwalk with at least one edge. That contradicts our choice, so the subwalk is a cycle.
\end{proof}

A \emph{forest} is a graph with no cycle. A \emph{tree} is a connected forest. A \emph{spanning tree} of $S \subseteq V$ is a tree with vertex set $S$. A tree on a nonempty set $S$ has $|S|-1$ edges. Each component of a forest on $S$ is a tree. Summing over components gives $|S|$ minus the number of components. Thus a forest on $S$ has at most $|S|-1$ edges, with equality exactly when it is connected.

The \emph{arboricity} of $G$ is the minimum number of forests that partition $E$, or $0$ when $E = \varnothing$. Fix a positive integer $k$ and call $1,\dots,k$ \emph{colors}. A \emph{partial coloring} of $G$ with $k$ colors assigns a color in $\{1,\dots,k\}$ to some edges. The edges of each color $i$ must form a forest $F_i$ on $V$. We color parallel copies separately. Because two parallel edges form a cycle, they must get distinct colors. Remaining edges are \emph{uncolored}. A \emph{complete coloring}, or simply a \emph{coloring}, colors every edge and partitions $E$ into $k$ forests. We store one color per colored edge, so unused colors take no space.

Inside any nonempty $S \subseteq V$, each forest has at most $|S|-1$ edges. So $k$ forests cover at most $k(|S|-1)$ edges inside $S$. By the Nash--Williams theorem~\cite{NashWilliams}, $E$ can be partitioned into $k$ forests exactly when
\begin{equation*}
  e_G(S) \le k(|S|-1) \qquad \text{for every nonempty } S \subseteq V.
\end{equation*}
A \emph{violating set} for $k$ is a set $S \subseteq V$ with $|S| \ge 2$ and $e_G(S) > k(|S|-1)$. Such a set proves that $k$ forests do not suffice. Because $G$ has no loops, any single vertex $v$ satisfies $e_G(\{v\}) = 0 = k(1-1)$. Thus every nonempty set breaking the Nash--Williams inequality has at least two vertices.

\paragraph{Density and dense sets.}
When Section~\ref{sec:add} adds many vertices at once, edges stay uncolored only if some vertex set has edge-to-vertex ratio close to $k$. Section~\ref{sec:choose} then removes a small set of vertices to eliminate all such sets. The \emph{density} of $G$ is $\max_{\varnothing \neq S \subseteq V} e_G(S)/|S|$, or $0$ if $V = \varnothing$. For positive integers $k$ and $t$, a set $S \subseteq V$ is \emph{dense} in $G$ if $e_G(S) > k(1 - 1/t)|S|$. Because $e_G(\varnothing) = 0$, the empty set is never dense. Thus $G$ has density at most $k(1 - 1/t)$ exactly when it has no dense set.

\paragraph{Directions, rooted trees, and stars.}
For a directed edge $u \to v$, we call $u$ its \emph{tail} and $v$ its \emph{head}. We say the edge leaves $u$ and enters $v$, and we call it outgoing from $u$. A \emph{star} is a set of edges sharing one endpoint, its \emph{center}.

A \emph{rooted tree} is a tree with a chosen \emph{root}. The \emph{depth} of a vertex is the number of edges on the path from the root to it. The root has depth $0$. For any nonroot vertex, its \emph{parent} is its neighbor on the path to the root. The \emph{children} of a vertex $v$ are the vertices with parent $v$. A \emph{leaf} is a nonroot vertex with no children. To direct a rooted tree \emph{toward its root}, we direct every edge from child to parent. Then the root has no outgoing edge, and every other vertex has one. This turns forest recoloring into a flow problem in Section~\ref{sec:star}.

\paragraph{Contractions, blocks, and tight sets.}
To add many vertices at once in Section~\ref{sec:add}, we compress vertex sets into single vertices and later expand them back. To \emph{contract} a nonempty set $S \subseteq V$ in $G$, we replace $S$ by one new vertex. We discard all edges with both endpoints in $S$. Each edge with one endpoint in $S$ is reattached to the new vertex instead. We keep parallel edges separate. Contraction creates no loops because $G$ has no loops and edges inside $S$ are discarded. After one or more contractions, the nonempty set of original vertices represented by a current vertex is a \emph{block}.

Fix a partial coloring of $G$ with $k$ colors. A nonempty set $S \subseteq V$ is \emph{tight} if $k(|S|-1)$ colored edges have both endpoints in $S$. Intuitively, a tight set is full. Because $k$ forests hold at most $k(|S|-1)$ edges inside $S$, no further edge inside $S$ can be colored. Next we prove three lemmas on contracting and expanding forests. Lemma~\ref{lem:tight-tree} shows that each color spans a tight set with a tree. Lemma~\ref{lem:contract} shows that contracting a tight set keeps every color a forest. Lemma~\ref{lem:expand} gives the reverse: whenever the outside edges form a forest after contraction, we can add any forest inside the set.

\begin{lemma}[Spanning trees in a tight set]\label{lem:tight-tree}
Let $S \subseteq V$ be a tight set for a partial coloring of a multigraph $G=(V,E)$ with $k$ colors. In each color, the colored edges with both endpoints in $S$ form a spanning tree of $S$, so there are $|S|-1$ such edges in each color.
\end{lemma}
\begin{proof}
Fix a color. Its edges with both endpoints in $S$ form a forest on $S$. Since a tight set is nonempty, this forest has at most $|S|-1$ edges, with equality exactly when it connects $S$. Summing over all $k$ colors gives at most $k(|S|-1)$ colored edges inside $S$. Because $S$ is tight, this total equals $k(|S|-1)$. Thus equality holds in every color, so each color forms a spanning tree of $S$ with $|S|-1$ edges.
\end{proof}

\begin{lemma}[Contracting a connected subgraph of a forest]\label{lem:contract}
Let $F$ be a forest on a vertex set $V$, and let $S \subseteq V$ be nonempty. If $F[S]$ is connected, then contracting $S$ in $F$ produces a forest. Consequently, if $S$ is tight for a partial coloring of a multigraph $G=(V,E)$ with $k$ colors, then contracting $S$ leaves a forest in every color.
\end{lemma}
\begin{proof}
Let $F'$ be the graph obtained by contracting $S$ in $F$ to a vertex $v_S$. Suppose for a contradiction that $F'$ has a cycle $C$. If $C$ avoids $v_S$, then $C$ is already a cycle in $F$, contradicting that $F$ is a forest. Otherwise, start and end $C$ at $v_S$. Because $C$ is a cycle, its other vertices are not $v_S$, so they all lie outside $S$.

In $F$, the first edge of $C$ meets $S$ at some vertex $x \in S$. The last edge meets $S$ at some vertex $y \in S$, possibly with $x = y$. Thus the edges of $C$ form a walk in $F$ from $x$ to $y$. Since $C$ is a cycle in $F'$, this walk uses at least two distinct edges. Every edge of $C$ has at most one endpoint in $S$, since contraction discards edges inside $S$. Because $F[S]$ is connected, it contains a path from $y$ to $x$, which has no edges if $x = y$. Every edge of this path has both endpoints in $S$, so none appears in $C$. Being a path, it also repeats no edge. Appending this path gives a closed walk in $F$ with at least two edges and no repeated edge. By Lemma~\ref{lem:closed-walk}, $F$ contains a cycle, contradicting that $F$ is a forest.

Finally, suppose $S$ is tight. By Lemma~\ref{lem:tight-tree}, each color forms a connected spanning tree on $S$. Applying the first part to each color shows that contracting $S$ leaves a forest in every color.
\end{proof}

\begin{lemma}[Expanding a contracted set]\label{lem:expand}
Let $G=(V,E)$ be a multigraph and let $S \subseteq V$ be nonempty. Let $E_{\mathrm{out}} \subseteq E$ be a set of edges each having at most one endpoint in $S$. Let $E_{\mathrm{in}} \subseteq E$ be a set of edges each having both endpoints in $S$. If $(S,E_{\mathrm{in}})$ is a forest and contracting $S$ turns $(V,E_{\mathrm{out}})$ into a forest, then $(V,E_{\mathrm{in}} \cup E_{\mathrm{out}})$ is a forest.
\end{lemma}
\begin{proof}
Let $F'$ be the forest obtained from $(V, E_{\mathrm{out}})$ by contracting $S$ to a vertex $v_S$. Every edge of $E_{\mathrm{out}}$ has at most one endpoint in $S$, so it remains in $F'$ without becoming a loop. Suppose for a contradiction that $(V, E_{\mathrm{in}} \cup E_{\mathrm{out}})$ contains a cycle $C$. By definition, $E_{\mathrm{in}}$ and $E_{\mathrm{out}}$ are disjoint. Because $(S, E_{\mathrm{in}})$ is a forest, $C$ cannot use only edges of $E_{\mathrm{in}}$, so it uses at least one edge of $E_{\mathrm{out}}$.

Start traversing $C$ with an edge of $E_{\mathrm{out}}$. Map every vertex in $S$ to $v_S$, and leave every vertex outside $S$ fixed. Under this map, each edge of $C$ in $E_{\mathrm{out}}$ joins the images of its endpoints in $F'$. Each edge of $C$ in $E_{\mathrm{in}}$ has both endpoints mapped to $v_S$, so skipping it keeps the walk at $v_S$. Dropping all edges of $E_{\mathrm{in}}$ therefore leaves a closed walk in $F'$ whose edges are those of $C$ in $E_{\mathrm{out}}$. This walk has at least one edge because $C$ uses an edge of $E_{\mathrm{out}}$. Because $C$ is a cycle, the walk uses each edge at most once. By Lemma~\ref{lem:closed-walk}, $F'$ contains a cycle, contradicting that $F'$ is a forest.
\end{proof}

Suppose we split a vertex of a forest into a set $S$ and attach each incident edge to some vertex of $S$. Taking $E_{\mathrm{in}} = \varnothing$ in Lemma~\ref{lem:expand} shows that the result is still a forest. We use this fact in Section~\ref{sec:add}.

\paragraph{Running times and flow networks.}
All algorithms in this paper are deterministic. We break ties by input order for vertices and edges, and by increasing order for colors. In asymptotic bounds, logarithms are base $2$ and count as at least $1$. Thus $\log k \ge 1$ even when $k = 1$. The notation $\tO(\cdot)$ hides polylogarithmic factors.

A \emph{flow network} is a directed graph of \emph{nodes} and \emph{arcs} with no isolated nodes. Each arc has a nonnegative \emph{capacity} and a per-unit \emph{cost}. Each node has a net \emph{supply}, which is negative for demand. A \emph{flow} assigns each arc a nonnegative amount up to its capacity. At every node, the outgoing flow minus the incoming flow must equal the node's supply. A network is \emph{feasible} if a flow exists. The \emph{cost} of a flow is the sum over all arcs of flow times per-unit cost. An \emph{integral flow} sends an integer on every arc. Section~\ref{sec:star} reduces recoloring to minimum-cost flow using Lemma~\ref{lem:mincost}.

\begin{lemma}[Minimum-cost flow {\cite[Theorem~1.1 and Lemma~4.1]{van2023deterministic}}]\label{lem:mincost}
Consider a feasible flow network with $m \ge 1$ arcs. Suppose its integer costs, capacities, and supplies are bounded in magnitude by a polynomial in $m$. Then a deterministic algorithm finds an integral minimum-cost flow in $m^{1+o(1)}$ time.
\end{lemma}
\begin{proof}
Because the costs, capacities, and supplies are polynomially bounded in $m$, the logarithmic dependence on their magnitudes is absorbed into $m^{o(1)}$. Hence Theorem~1.1 of~\cite{van2023deterministic} deterministically finds an exact minimum-cost flow in $m^{1+o(1)}$ time. Lemma~4.1 of~\cite{van2023deterministic} deterministically rounds any feasible flow to an integral feasible flow of no larger cost in $O(m \log m)$ time. Applying this rounding to our optimal flow gives an integral optimal flow, since the cost cannot increase. The total time stays $m^{1+o(1)}$.
\end{proof}

In Section~\ref{sec:star}, we verify that every flow network we build is feasible and has at least one arc. We also verify there that its integer costs, capacities, and supplies are bounded in magnitude by a fixed polynomial in its arc count. Thus Lemma~\ref{lem:mincost} applies to every call. Our theorems report total flow arcs separately from all other work. Keeping them separate lets us sum flow calls of different sizes. Section~\ref{sec:full} then turns that total into an $m^{1+o(1)}$ running time.

\section{Adding edges at one vertex}\label{sec:star}

In this section we prove Theorem~\ref{thm:star}. It adds one vertex and its edges to an already colored multigraph. Later sections use only Theorem~\ref{thm:star} and Lemma~\ref{lem:star-network}. That lemma checks that our flow network meets the conditions of Lemma~\ref{lem:mincost}.

\thmStar*

Call the edges of $H-r$ \emph{old edges} and the edges at $r$ \emph{new edges}. Every old edge has both endpoints different from $r$. Because $H$ has no loops, the new edges form a star centered at $r$. We may recolor old edges. Still, every old edge must stay colored, and every color must stay a forest.

For simple graphs, Gholami et al.~\cite[Theorem~4]{GHJ26} used an $O(nk+m)$-size flow network to decide whether a whole star can be added. In multigraphs, $k$ can reach $m$. So we build a network with $O(m)$ arcs instead. It handles parallel edges, colors as many new edges as possible, and gives the tight set $S$.

If $k \ge m$, giving the $m$ edges distinct colors from $\{1,\dots,m\}$ colors everything without cycles. We then return $S = \{r\}$ with no flow call. Assume from now on that $1 \le k < m$, so $m \ge 2$. To turn forest coloring into a flow problem, we direct each colored edge. Each vertex other than $r$ will be the tail of at most $k$ edges, and $r$ will be the tail of none. Small depth-based costs from the old rooted trees will prevent cycles. Local rules at each vertex recover the colors, and a search from rejected edges finds $S$.

\subsection{Directing the old forests and building the flow network}\label{sec:star-network}

Suppose we direct every tree of a forest coloring toward a root. Then each vertex has at most one outgoing edge per color, and at most $k$ in all. We direct the old forests this way to define costs that penalize repeating an old color at the same vertex.

In each old color $j \in \{1,\dots,k\}$, root each nonempty tree of old edges at its first vertex in input order. Direct its edges toward the root, from child to parent. Call these the \emph{original directions}. For each vertex $v \neq r$ and each old color $j$ with an old edge at $v$, define the cost
\begin{equation*}
  c_j(v) = m + 1 - (\text{depth of } v \text{ in its tree of old color } j).
\end{equation*}
A root-to-$v$ path uses distinct edges of $H$. So the depth of $v$ is an integer in $\{0,\dots,m\}$, giving $1 \le c_j(v) \le m + 1$. Along any old edge of color $j$ originally directed from child $x$ to parent $y$, the depth drops by $1$, so $c_j(y) = c_j(x) + 1$. Reversing an old edge thus raises the cost at its tail by $1$. Moving it back lowers that cost by $1$.

A \emph{choice of tails} selects a subset of the new edges to \emph{accept} and leaves the rest \emph{rejected}. Call every old edge and every accepted new edge an \emph{accepted edge}. The choice picks one endpoint as the \emph{tail} of each accepted edge. Each old edge picks either endpoint, and each accepted new edge $rv$ picks $v$, so $r$ is never a tail. Each vertex $v \neq r$ is the tail of at most $k$ accepted edges. At each $v \neq r$ and old color $j$ with an old edge at $v$, the first old edge of old color $j$ with tail $v$ is free. Each extra one pays $c_j(v)$. The sum of these payments over all such pairs $(v,j)$ is the \emph{repeated-color cost}. Because $c_j(v) \ge 1$, this cost is nonnegative. The \emph{total cost} of a choice of tails is $(m+1)^2$ times its number of rejected new edges plus its repeated-color cost.

\paragraph{The flow network.}
We build a flow network with four kinds of nodes. Each edge of $H$ gets an \emph{edge node} of supply $+1$, and one \emph{sink} has supply $-m$. Each vertex $v \neq r$ meeting an edge of $H$ gets a \emph{vertex node} $v$ of supply $0$. For each such $v$ and each old color $j$ with an old edge at $v$, we add a \emph{color node} $(v,j)$ of supply $0$. Table~\ref{tab:star-network} lists all arcs, and Figure~\ref{fig:star-network} shows one vertex $v \neq r$. Flow from an old edge $xy$ of old color $j$ to $(x,j)$ chooses tail $x$. Flow from a new edge $rv$ to $v$ accepts $rv$ with tail $v$, while flow to the sink rejects $rv$. From $(v,j)$ to $v$, a \emph{free arc} carries the first unit, and a \emph{paid arc} charges $c_j(v)$ per extra unit. The arc of capacity $k$ from $v$ to the sink caps the tails at $v$.

\begin{table}[htbp]
\centering
\begin{tabular}{@{}llrr@{}}
\toprule
From & To & Capacity & Cost per unit \\
\midrule
Old edge $xy$ of old color $j$ & $(x,j)$ and $(y,j)$ (one arc each) & $1$ & $0$ \\
New edge $rv$ & $v$ (accept edge with tail $v$) & $1$ & $0$ \\
New edge $rv$ & sink (reject edge) & $1$ & $(m+1)^2$ \\
Color node $(v,j)$ & $v$ (free arc, first unit) & $1$ & $0$ \\
Color node $(v,j)$ & $v$ (paid arc, extra units) & $m$ & $c_j(v)$ \\
Vertex node $v$ & sink & $k$ & $0$ \\
\bottomrule
\end{tabular}
\caption{Arcs of the flow network for $1 \le k < m$. Every vertex $x$, $y$, or $v$ listed here differs from $r$ and meets at least one edge of $H$.}
\label{tab:star-network}
\end{table}

% !TeX root = ../main.tex
\begingroup
\definecolor{NetAccent}{HTML}{265FA8}
\definecolor{NetPaid}{HTML}{B64040}
\begin{figure}[htbp]
\centering
\begin{tikzpicture}[
  x=1cm, y=1cm,
  font=\footnotesize,
  edgebox/.style={rounded corners=2pt, draw=black!75, fill=black!3, line width=0.55pt,
    minimum width=2.2cm, minimum height=0.62cm, inner sep=2pt, align=center},
  cnode/.style={rounded corners=2pt, draw=NetAccent, fill=NetAccent!7, line width=0.6pt,
    minimum width=1.05cm, minimum height=0.58cm, inner sep=2pt},
  ghost/.style={rounded corners=2pt, draw=black!35, densely dashed, fill=white, line width=0.45pt,
    minimum width=1.05cm, minimum height=0.54cm, inner sep=2pt, text=black!55},
  vnode/.style={circle, draw=black!80, fill=white, line width=0.65pt,
    minimum size=0.72cm, inner sep=1pt},
  snode/.style={rounded corners=2pt, draw=black!80, fill=black!6, line width=0.65pt,
    minimum width=1.05cm, minimum height=0.64cm, inner sep=2pt},
  arc/.style={-{Latex[length=1.8mm,width=1.2mm]}, draw=black!75, line width=0.6pt},
  ghostarc/.style={-{Latex[length=1.6mm,width=1.05mm]}, draw=black!35, densely dashed, line width=0.45pt},
  freearc/.style={-{Latex[length=1.8mm,width=1.2mm]}, draw=NetAccent, line width=0.75pt},
  paidarc/.style={-{Latex[length=1.8mm,width=1.2mm]}, draw=NetPaid, line width=0.75pt},
  lbl/.style={font=\scriptsize, inner sep=1.5pt}
]
  % Column headers
  \node[font=\scriptsize\itshape, text=black!65] at (0, 3.05) {edge nodes (supply $+1$)};
  \node[font=\scriptsize\itshape, text=black!65] at (4.1, 3.05) {color nodes};
  \node[font=\scriptsize\itshape, text=black!65] at (8.8, 3.05) {vertex node};
  \node[font=\scriptsize\itshape, text=black!65] at (12.8, 3.05) {sink (supply $-m$)};

  % Edge nodes
  \node[edgebox] (e1) at (0, 1.95) {old edge $uv$\\[-1pt]{\scriptsize (old color $j$)}};
  \node[edgebox] (e2) at (0, 0.55) {old edge $wv$\\[-1pt]{\scriptsize (old color $j$)}};
  \node[edgebox] (e3) at (0, -1.55) {new edge $rv$};

  % Color nodes
  \node[ghost] (uj) at (4.1, 2.45) {$(u,j)$};
  \node[cnode] (vj) at (4.1, 1.25) {$(v,j)$};
  \node[ghost] (wj) at (4.1, 0.05) {$(w,j)$};

  % Vertex node and sink
  \node[vnode] (v) at (8.8, 0.45) {$v$};
  \node[snode] (sink) at (12.8, -0.55) {sink};

  % Arcs from old edges
  \draw[ghostarc] (e1.east) -- (uj.west);
  \draw[arc] (e1.east) -- node[lbl, below, sloped, pos=0.46] {cap $1$, cost $0$} (vj.165);
  \draw[arc] (e2.east) -- (vj.195);
  \draw[ghostarc] (e2.east) -- (wj.west);

  % Free and paid arcs from (v,j) to v
  \draw[freearc] (vj.east) to[bend left=22]
    node[lbl, above, sloped, text=NetAccent] {free: cap $1$, cost $0$} (v.140);
  \draw[paidarc] (vj.east) to[bend right=22]
    node[lbl, below, sloped, text=NetPaid] {paid: cap $m$, cost $c_j(v)$} (v.190);

  % Arcs from new edge rv
  \draw[arc] (e3.east) to[bend right=10]
    node[lbl, above, sloped, pos=0.58] {accept: cap $1$, cost $0$} (v.240);
  \draw[paidarc] (e3.south east) .. controls (3.8, -2.35) and (9.6, -2.35) .. (sink.245)
    node[lbl, below, pos=0.5, text=NetPaid] {reject: cap $1$, cost $(m+1)^2$};

  % Arc from v to sink
  \draw[arc] (v.east) -- node[lbl, above, sloped] {cap $k$, cost $0$} (sink.155);
\end{tikzpicture}
\caption{The flow network around a vertex $v \neq r$ and one old color $j$ at $v$. Each old edge picks one of its two endpoints as its tail. The first old edge of color $j$ with tail $v$ uses the free arc, and each extra one pays $c_j(v)$. Each new edge $rv$ either accepts $v$ as its tail for free, or goes to the sink at cost $(m+1)^2$. At most $k$ units can pass through $v$.}
\label{fig:star-network}
\end{figure}
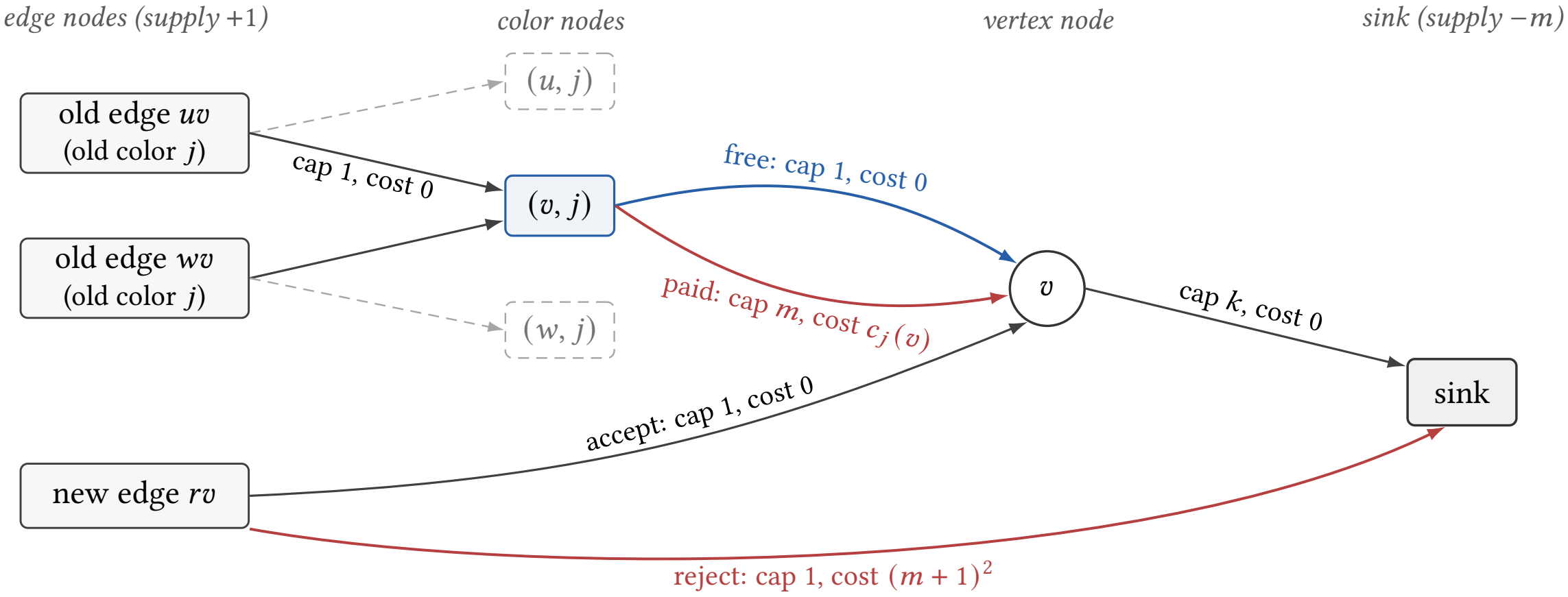
\endgroup

Because $H$ has no loops, only the free and paid arcs from $(v,j)$ to $v$ are parallel. If the flow solver forbids parallel arcs, subdivide each into a path of length $2$ through a new supply-$0$ node. Flow conservation forces both arcs to carry the same flow. Put the original capacity on both arcs, the original cost on the first, and cost $0$ on the second. This keeps integral flows and costs unchanged and at most doubles the arcs leaving color nodes.

\begin{lemma}[Network properties and choices of tails]\label{lem:star-network}
Assume $1 \le k < m$. The flow network is feasible and has between $2m$ and $8m$ arcs, or at most $12m$ if parallel arcs are subdivided. Its supplies, capacities, and costs are integers with absolute value at most $(m+1)^2$. In addition, two properties hold.
\begin{enumerate}
  \item Every integral flow gives a choice of tails whose total cost is at most the flow's cost.
  \item Every choice of tails gives an integral flow whose cost equals its total cost.
\end{enumerate}
Therefore the network satisfies the hypotheses of Lemma~\ref{lem:mincost}.
\end{lemma}
\begin{proof}
Each of the $m$ edges has two endpoints, giving at most $2m$ vertex nodes and at most $2m$ color nodes $(v,j)$. Outgoing arcs number $2m$ from edge nodes and at most $2m$ from vertex nodes. Color nodes have at most $4m$ outgoing arcs, or at most $8m$ after subdivision. Together, the network has between $2m$ and $8m$ arcs, or at most $12m$ after subdivision. Every node meets an arc, and $1 \le k < m$ gives $m \ge 2$ and at least $4$ arcs. The supplies are $1$, $0$, and $-m$, and the capacities are $1$, $k < m$, and $m$. The costs are $0$, $c_j(v)$ with $1 \le c_j(v) \le m+1$, and $(m+1)^2$. All are integers with absolute value at most $(m+1)^2$, which is a fixed polynomial in the at least $2m$ arcs.

For part~(1), take any integral flow. Each edge node has supply $+1$, no incoming arcs, and two outgoing arcs of capacity $1$. Because the flow is integral, it sends $1$ unit on one of them. This picks a tail for each old edge, and accepts or rejects each new edge $rv$. At a color node $(v,j)$, let $d$ be the number of old edges of old color $j$ with tail $v$. Conservation sends $d$ units to $v$, so the incoming flow at $v$ counts accepted edges with tail $v$. The arc to the sink caps this count at $k$, giving a choice of tails. Each rejected new edge pays $(m+1)^2$. At $(v,j)$, the free arc carries at most $1$ unit, leaving at least $\max\{0, d - 1\}$ units on the paid arc at cost $c_j(v) \ge 1$ each. Summing shows that the flow's cost is at least the total cost of this choice.

For part~(2), take any choice of tails. Route $1$ unit from each old edge of old color $j$ to $(v,j)$ at its tail $v$. From each new edge $rv$, route $1$ unit to $v$ if accepted, or to the sink if rejected. At $(v,j)$ receiving $d \le m$ units, send $\min\{1, d\}$ on the free arc and $\max\{0, d - 1\} \le m$ on the paid arc. At each $v$, send all incoming flow, which is at most $k$, to the sink. The sink receives $m$ units in total. This integral flow respects all capacities and has cost equal to the total cost of the choice.

Finally, reject every new edge and keep original tails. Each vertex then has at most one outgoing edge per color, hence at most $k$ in all. Part~(2) turns this choice into an integral flow, so the network is feasible. By the bounds above, Lemma~\ref{lem:mincost} applies.
\end{proof}

The rejection penalty $(m+1)^2$ exceeds any possible repeated-color cost. So an optimal flow minimizes rejections first and the repeated-color cost second.

\begin{lemma}[What an optimal flow minimizes]\label{lem:star-opt}
Assume $1 \le k < m$. Let an integral minimum-cost flow give a choice of tails via Lemma~\ref{lem:star-network}(1). Then two properties hold.
\begin{enumerate}
  \item Among all choices of tails, this choice minimizes the number of rejected new edges.
  \item Among all choices of tails with that minimum number of rejected new edges, this choice minimizes the repeated-color cost.
\end{enumerate}
\end{lemma}
\begin{proof}
Each of the at most $m$ old edges has one tail $v$ and one old color $j$. It adds at most $c_j(v) \le m+1$ to the repeated-color cost. Thus every choice of tails has repeated-color cost between $0$ and $m(m+1)$.

Let $u_1$ and $P_1$ be the rejected count and repeated-color cost of the choice from the optimal flow. Let $u_2$ and $P_2$ be those of any other choice of tails. By Lemma~\ref{lem:star-network}(1), the optimal flow has cost at least $(m+1)^2 u_1 + P_1$. By Lemma~\ref{lem:star-network}(2), the other choice gives an integral flow of cost $(m+1)^2 u_2 + P_2$. Minimality of the optimal flow gives
\begin{equation*}
  (m+1)^2 u_1 + P_1 \le (\text{cost of optimal flow}) \le (m+1)^2 u_2 + P_2.
\end{equation*}
Rearranging gives $(m+1)^2 (u_1 - u_2) \le P_2 - P_1$. Because $0 \le P_1, P_2 \le m(m+1)$ and $m + 1 > m$, the right side is at most $m(m+1) < (m+1)^2$. Dividing by $(m+1)^2 > 0$ gives $u_1 - u_2 < 1$, so $u_1 \le u_2$ since both are integers. If $u_1 = u_2$, then $(m+1)^2 (u_1 - u_2) = 0$, giving $P_1 \le P_2$.
\end{proof}

\subsection{Recovering the colors}\label{sec:star-recover}

An integral minimum-cost flow gives a choice of tails, not yet colors in $\{1,\dots,k\}$. We assign colors independently at each vertex $v \neq r$. Because at most $k$ accepted edges have tail $v$, they can all get distinct colors. At $v$, we reserve each old color present on its outgoing old edges, favoring the edge that originally left $v$. As Lemma~\ref{lem:star-recover} shows, this ties color changes to edge reversals.

\paragraph{Color recovery rule.}
Given a choice of tails, leave rejected new edges uncolored. At each vertex $v \neq r$, assign a \emph{new color} in $\{1,\dots,k\}$ to every accepted edge with tail $v$ in two steps.
\begin{enumerate}
  \item For each old color $j$ of at least one old edge with tail $v$, give new color $j$ to one such edge. Pick the edge that originally had tail $v$ if it still does, and otherwise the first such edge in input order.
  \item Take the remaining accepted edges with tail $v$ in input order, and give them distinct unused colors from $\{1,\dots,k\}$ in increasing order. These are the accepted new edges and the extra old edges of repeated old colors.
\end{enumerate}

\begin{lemma}[Properties of color recovery]\label{lem:star-recover}
Given any choice of tails, the color recovery rule colors every old edge and every accepted new edge, leaving only rejected new edges uncolored. The resulting coloring has three properties.
\begin{enumerate}
  \item Every vertex $v \neq r$ is the tail of at most one edge of each new color, and $r$ is the tail of no edge.
  \item Suppose an old edge of old color $j$ with tail $v$ gets a new color $i \neq j$. Then it reversed from its original direction, and another old edge of old color $j$ also has tail $v$.
  \item Suppose an accepted edge with tail $v$ gets new color $i$. Assume it is a new edge or an old edge of old color different from $i$. Then no old edge of old color $i$ has tail $v$.
\end{enumerate}
\end{lemma}
\begin{proof}
Fix $v \neq r$, and let $d \le k$ be the number of accepted edges with tail $v$. Because each old tree pointed toward its root, at most one old edge of old color $j$ originally had tail $v$. Thus step~1 picks a unique edge for each such color $j$. If step~1 gives $s$ colors to $s$ edges, then $d - s$ edges and $k - s \ge d - s$ unused colors remain. So step~2 succeeds. Since every accepted edge has a unique tail $v \neq r$, all old edges and accepted new edges get colored, while rejected new edges stay uncolored.

For part~(1), steps~1 and~2 give edges with tail $v$ distinct colors. By definition of a choice of tails, $r$ is never a tail.

For part~(2), suppose an old edge $e$ of old color $j$ with tail $v$ gets new color $i \neq j$. Had $v$ been its original tail, step~1 would have given $e$ color $j$, contradicting $i \neq j$. Thus $e$ reversed direction. Because $e$ has old color $j$ and tail $v$, step~1 gave color $j$ to some old edge $e'$ of old color $j$ with tail $v$. Since $e$ got color $i \neq j$, we have $e' \neq e$.

For part~(3), take an accepted edge $e$ with tail $v$ that gets new color $i$. Assume $e$ is a new edge or has old color different from $i$. If some old edge of old color $i$ had tail $v$, step~1 would give color $i$ to one such edge, distinct from $e$. Then $v$ would be the tail of two edges of new color $i$, contradicting part~(1).
\end{proof}

\subsection{Why every color forms a forest}\label{sec:star-forest}

By Lemma~\ref{lem:star-recover}(1), each vertex has at most one outgoing edge of a given new color $i$. We will see that any cycle of new color $i$ must then be a directed cycle of old edges. Because old color $i$ had no cycles, at least one edge of the cycle changed color. Reversing the cycle keeps the accepted edges and every vertex's outgoing count unchanged. At the same time, it moves every edge that changed color back to its deeper original tail. Figure~\ref{fig:star-cycle} shows why this drops the repeated-color cost by at least $1$, contradicting Lemma~\ref{lem:star-opt}.

% !TeX root = ../main.tex
\begingroup
\definecolor{CycRed}{HTML}{B64040}
\definecolor{CycBlue}{HTML}{265FA8}
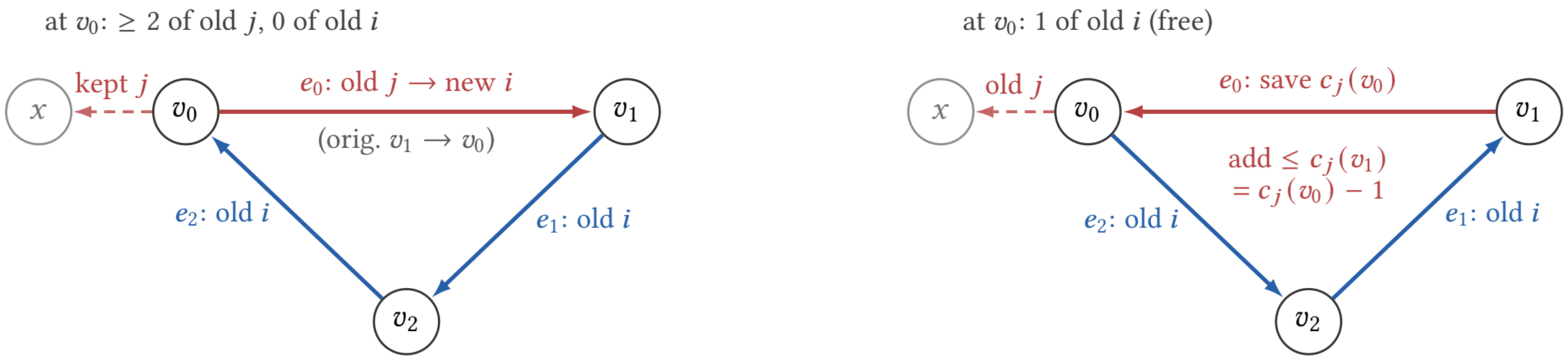
\begin{figure}[htbp]
\centering
\begin{subfigure}[b]{0.48\textwidth}
\centering
\begin{tikzpicture}[
  x=1cm, y=1cm,
  font=\footnotesize,
  vtx/.style={circle, draw=black!80, fill=white, line width=0.6pt, minimum size=6.2mm, inner sep=0pt},
  ce/.style={-{Latex[length=2mm,width=1.3mm]}, draw=CycBlue, line width=1.1pt},
  cechg/.style={-{Latex[length=2mm,width=1.3mm]}, draw=CycRed, line width=1.15pt},
  extra/.style={-{Latex[length=1.8mm,width=1.2mm]}, draw=CycRed!80, densely dashed, line width=0.8pt},
  lbl/.style={font=\scriptsize, inner sep=1.5pt}
]
  \node[vtx] (v0) at (0, 2.2) {$v_0$};
  \node[vtx] (v1) at (4.2, 2.2) {$v_1$};
  \node[vtx] (v2) at (2.1, 0.2) {$v_2$};
  \node[vtx, draw=black!45, text=black!55] (x) at (-1.4, 2.2) {$x$};

  % Cycle edges before reversal: v0 -> v1 -> v2 -> v0
  \draw[cechg] (v0) -- node[lbl, above=2pt, text=CycRed] {$e_0$: old $j \to$ new $i$}
                       node[lbl, below=2pt, text=black!65] {(orig.\ $v_1 \to v_0$)} (v1);
  \draw[ce] (v1) -- node[lbl, right, pos=0.52, xshift=4pt, text=CycBlue] {$e_1$: old $i$} (v2);
  \draw[ce] (v2) -- node[lbl, left, pos=0.52, xshift=-4pt, text=CycBlue] {$e_2$: old $i$} (v0);

  % Extra edge of old color j keeping color j at v0
  \draw[extra] (v0) -- node[lbl, above=1.5pt, text=CycRed] {kept $j$} (x);

  % Count annotations
  \node[lbl, align=center, text=black!75] at (0.25, 3.05) {at $v_0$: $\ge 2$ of old $j$, $0$ of old $i$};
\end{tikzpicture}
\subcaption{Before reversing $C$ (new color $i$).}
\label{fig:star-cycle-before}
\end{subfigure}%
\hfill%
\begin{subfigure}[b]{0.48\textwidth}
\centering
\begin{tikzpicture}[
  x=1cm, y=1cm,
  font=\footnotesize,
  vtx/.style={circle, draw=black!80, fill=white, line width=0.6pt, minimum size=6.2mm, inner sep=0pt},
  ce/.style={-{Latex[length=2mm,width=1.3mm]}, draw=CycBlue, line width=1.1pt},
  cechg/.style={-{Latex[length=2mm,width=1.3mm]}, draw=CycRed, line width=1.15pt},
  extra/.style={-{Latex[length=1.8mm,width=1.2mm]}, draw=CycRed!80, densely dashed, line width=0.8pt},
  lbl/.style={font=\scriptsize, inner sep=1.5pt}
]
  \node[vtx] (v0) at (0, 2.2) {$v_0$};
  \node[vtx] (v1) at (4.2, 2.2) {$v_1$};
  \node[vtx] (v2) at (2.1, 0.2) {$v_2$};
  \node[vtx, draw=black!45, text=black!55] (x) at (-1.4, 2.2) {$x$};

  % Cycle edges after reversal: v1 -> v0 -> v2 -> v1
  \draw[cechg] (v1) -- node[lbl, above=2pt, text=CycRed] {$e_0$: save $c_j(v_0)$} (v0);
  \node[lbl, align=center, text=CycRed] at (2.1, 1.58) {add $\le c_j(v_1)$\\[-1pt]$= c_j(v_0) - 1$};
  \draw[ce] (v2) -- node[lbl, right, pos=0.52, xshift=4pt, text=CycBlue] {$e_1$: old $i$} (v1);
  \draw[ce] (v0) -- node[lbl, left, pos=0.52, xshift=-4pt, text=CycBlue] {$e_2$: old $i$} (v2);

  % Extra edge of old color j stays at v0
  \draw[extra] (v0) -- node[lbl, above=1.5pt, text=CycRed] {old $j$} (x);

  % Count annotations
  \node[lbl, align=center, text=black!75] at (0.0, 3.05) {at $v_0$: $1$ of old $i$ (free)};
\end{tikzpicture}
\subcaption{After reversing $C$ (cost drops by at least $1$).}
\label{fig:star-cycle-after}
\end{subfigure}
\caption{Reversing a directed cycle $C = (v_0, v_1, v_2)$ of new color $i$ in the proof of Lemma~\ref{lem:star-forest}. Here $e_0$ changed from old color $j$ to $i$, while another old edge $v_0 \to x$ kept color $j$ at $v_0$. Reversing $C$ saves $c_j(v_0)$ at $(v_0,j)$ and adds at most $c_j(v_1) = c_j(v_0)-1$ at $(v_1,j)$. In old color $i$, the count rises only at $v_0$. By Lemma~\ref{lem:star-recover}(3), no old edge of color $i$ had tail $v_0$ before reversal, so the new unit is free.}
\label{fig:star-cycle}
\end{figure}
\endgroup

\begin{lemma}[Each new color forms a forest]\label{lem:star-forest}
Assume $1 \le k < m$. Apply the color recovery rule of Section~\ref{sec:star-recover} to the choice of tails from an integral minimum-cost flow. Then for every color $i \in \{1,\dots,k\}$, the edges of new color $i$ form a forest in $H$.
\end{lemma}
\begin{proof}
Suppose for a contradiction that some new color $i$ contains a cycle $C$. Let $C$ have $p \ge 2$ distinct vertices $v_0,\dots,v_{p-1}$ and $p$ distinct edges $e_0,\dots,e_{p-1}$, where $e_a$ joins $v_a$ and $v_{a+1}$ with indices modulo $p$. The case $p = 2$ covers parallel edges. Each of the $p$ edges has its tail at one of the $p$ vertices of $C$. By Lemma~\ref{lem:star-recover}(1), each vertex is the tail of at most one edge of $C$. So every vertex of $C$ is the tail of exactly one edge of $C$. Reversing the cyclic order if needed, assume $e_0$ goes from $v_0$ to $v_1$. For $a = 1,\dots,p-1$ in turn, $e_{a-1}$ has tail $v_{a-1}$, not $v_a$. So the other cycle edge at $v_a$, which is $e_a$, must have tail $v_a$. Hence every $e_a$ goes from $v_a$ to $v_{a+1}$.

Every vertex of $C$ is a tail, while $r$ is never a tail by Lemma~\ref{lem:star-recover}(1). So $C$ avoids $r$. Every new edge meets $r$, so every edge of $C$ is old. Let $j_a$ be the old color of $e_a$. Because old color $i$ formed a forest in $H-r$, at least one edge $e_a$ of $C$ changed color, meaning $j_a \neq i$.

Reverse every edge of $C$ so each $e_a$ has tail $v_{a+1}$ instead of $v_a$. Keep the accepted edges and all other tails unchanged. Because each $e_a$ is old, $v_{a+1}$ is allowed as its tail. Each $v_a$ on $C$ loses $e_a$ and gains $e_{a-1}$, and other vertices do not change. So every vertex still has at most $k$ outgoing edges. Reversing $C$ thus gives a choice of tails with the same number of rejected edges.

We compare the repeated-color cost at each pair $(v,j)$ of a vertex $v \neq r$ and an old color $j$ with an old edge at $v$. For $v$ outside $C$, no edge with tail $v$ changes, so the cost at $(v,j)$ stays the same.

First consider old color $i$ at a vertex $v_a$ on $C$. Only $e_a$ leaves $v_a$ and $e_{a-1}$ arrives at $v_a$. So the count of old edges of old color $i$ with tail $v_a$ rises only if $e_{a-1}$ has old color $i$ and $e_a$ does not. In that case, $e_a$ had tail $v_a$, had old color $j_a \neq i$, and got new color $i$. By Lemma~\ref{lem:star-recover}(3), no old edge of old color $i$ had tail $v_a$ before reversal. After reversal, only $e_{a-1}$ has old color $i$ and tail $v_a$. Since the first edge is free, the cost at $(v_a,i)$ stays $0$. In all other cases, the count at $(v_a,i)$ does not rise. Thus the total cost over old color $i$ does not increase.

Next consider all old colors $j \neq i$. Call an edge $e_a$ of $C$ \emph{changed} if $j_a \neq i$. Every other edge of $C$ has old color $i$, so only changed edges affect old colors $j \neq i$. We apply their tail changes in two stages. First remove all their old tails $v_a$, and then add all their new tails $v_{a+1}$. The net cost change over pairs $(v,j)$ with $j \neq i$ is the sum of the two stages.

In stage~1, each changed edge $e_a$ removes one unit at $(v_a, j_a)$. Since the cycle vertices are distinct, these pairs $(v_a, j_a)$ are distinct. By Lemma~\ref{lem:star-recover}(2), before reversal at least two old edges of color $j_a$ had tail $v_a$. Removing one drops the count from at least $2$ to at least $1$, saving $c_{j_a}(v_a)$. Stage~1 thus lowers the cost over old colors $j \neq i$ by the sum of $c_{j_a}(v_a)$ over all changed edges.

In stage~2, each changed edge $e_a$ adds one unit at $(v_{a+1}, j_a)$. Because the cycle vertices are distinct, these pairs $(v_{a+1}, j_a)$ are distinct and give the counts after reversal. Adding $1$ to any nonnegative count creates at most one paid unit, raising the cost at $(v_{a+1}, j_a)$ by at most $c_{j_a}(v_{a+1})$. By Lemma~\ref{lem:star-recover}(2), $e_a$ had reversed from its original direction. So it originally pointed from child $v_{a+1}$ to parent $v_a$, giving $c_{j_a}(v_{a+1}) = c_{j_a}(v_a) - 1$. Stage~2 thus raises the cost over old colors $j \neq i$ by at most the sum of $c_{j_a}(v_a) - 1$ over all changed edges.

Add both stages together. Each changed edge $e_a$ lowers the cost over old colors $j \neq i$ by at least $1$. Because at least one edge changed color and old color $i$ did not increase, reversing $C$ lowers the repeated-color cost by at least $1$. It also keeps the number of rejected edges unchanged, contradicting Lemma~\ref{lem:star-opt}(2). Thus every new color forms a forest in $H$.
\end{proof}

\subsection{Finding a tight set and proving maximality}\label{sec:star-tight}

To find the tight set $S$ and prove maximality, we search along directed old edges from the rejected new edges. Every reached vertex must already have $k$ outgoing edges. Otherwise, reversing a path to it would let us accept one more new edge.

Take the choice of tails from an integral minimum-cost flow. Start at the endpoints other than $r$ of the rejected new edges. Follow directed paths of old edges in their chosen directions, including paths of length $0$. Let $R$ be the set of reachable vertices, and set $S = R \cup \{r\}$. If no new edge is rejected, then $R = \varnothing$ and $S = \{r\}$.

\begin{lemma}[Tight set and maximality]\label{lem:star-tight}
Assume $1 \le k < m$. Apply the color recovery rule of Section~\ref{sec:star-recover} to the choice of tails from an integral minimum-cost flow. Let $S = R \cup \{r\}$ be constructed as above. Then three properties hold.
\begin{enumerate}
  \item The set $S$ contains $r$ and both endpoints of every uncolored edge. If no edge is uncolored, then $S = \{r\}$.
  \item The set $S$ is tight: there are exactly $k(|S|-1)$ colored edges with both endpoints in $S$.
  \item Every partial coloring of $H$ with $k$ colors that colors every edge of $H-r$ colors at most as many edges at $r$ as this partial coloring does.
\end{enumerate}
\end{lemma}
\begin{proof}
For part~(1), we have $r \in S$ by definition. By Lemma~\ref{lem:star-recover}, the uncolored edges are exactly the rejected new edges. Each rejected edge $rv$ has $v \in R \subseteq S$ via a length-$0$ path, so both endpoints lie in $S$. If no edge is uncolored, no new edge is rejected, so $R = \varnothing$ and $S = \{r\}$.

For part~(2), we first show that every vertex in $R$ is the tail of $k$ accepted edges. Suppose some $w \in R$ is the tail of at most $k - 1$ accepted edges. Take a rejected new edge $rw_0$ and a shortest directed path of old edges $w_0 \to w_1 \to \dots \to w_\ell = w$, with $\ell \ge 0$. Because the path is shortest, its vertices $w_0,\dots,w_\ell$ are distinct, so its $\ell$ old edges are distinct. Accept $rw_0$ with tail $w_0$, and reverse each path edge so its tail moves from $w_a$ to $w_{a+1}$. Because $H$ has no loops, $w_0 \neq r$, so $w_0$ is allowed for $rw_0$. The reversed edges are old, so their new tails are allowed. If $\ell = 0$, only $w = w_0$ gains a tail, reaching at most $k$. If $\ell \ge 1$, then $w_0$ gains $rw_0$ and loses the first path edge, and each internal vertex gains and loses one path edge. The vertex $w_\ell = w$ gains one tail, reaching at most $k$, while other vertices are unchanged. This gives a choice of tails with one fewer rejected edge, contradicting Lemma~\ref{lem:star-opt}(1). Thus every vertex in $R$ is the tail of $k$ accepted edges.

By Lemma~\ref{lem:star-recover}, the colored edges are the accepted edges. Because $H$ has no loops and old edges avoid $r$, we have $r \notin R$ and $|R| = |S| - 1$. We claim that a colored edge has both endpoints in $S$ exactly when its tail lies in $R$. If both endpoints lie in $S$, its tail lies in $S \setminus \{r\} = R$ because $r$ is never a tail by Lemma~\ref{lem:star-recover}(1). Conversely, suppose its tail $v$ lies in $R$. If it is a new edge, its head is $r \in S$. If it is an old edge, its head is reached from $v$ along one old edge, so it lies in $R \subseteq S$. Summing the $k$ outgoing colored edges over all $v \in R$ gives $k|R| = k(|S| - 1)$ colored edges inside $S$. Thus $S$ is tight.

For part~(3), take any partial coloring of $H$ with $k$ colors that colors every old edge. Inside $S$, each of its $k$ forests has at most $|S| - 1$ edges. So it colors at most $k(|S| - 1)$ edges inside $S$, including all old edges inside $S$. Its number of colored new edges inside $S$ is thus at most $k(|S| - 1)$ minus the number of old edges inside $S$. By part~(2), our coloring has $k(|S| - 1)$ colored edges inside $S$, including every old edge inside $S$. So it colors that exact number of new edges inside $S$. By part~(1), every edge left uncolored by our coloring lies inside $S$, so our coloring colors every new edge with an endpoint outside $S$. Since $r \in S$, every new edge either lies inside $S$ or has an endpoint outside $S$. Our coloring colors at least as many new edges of each kind as the other coloring, so adding the two counts proves part~(3).
\end{proof}

\needspace{12\baselineskip}
\subsection{Proof of Theorem~\ref{thm:star}}\label{sec:star-proof}

\thmStar*

\begin{proof}
Given $H$, $r$, and a coloring of $H-r$ with $k$ colors, the algorithm runs five steps.
\begin{enumerate}
  \item If $k \ge m$, give the $m$ edges colors $1,\dots,m$ in input order and return $S = \{r\}$.
  \item Otherwise, $1 \le k < m$. Group the old edges by old color, root each old tree, direct its edges toward the root, and compute the costs $c_j(v)$ as in Section~\ref{sec:star-network}.
  \item Build the flow network of Table~\ref{tab:star-network}, subdividing parallel arcs if needed. Run Lemma~\ref{lem:mincost} for an integral minimum-cost flow.
  \item Read off the choice of tails using Lemma~\ref{lem:star-network}(1), and apply the color recovery rule of Section~\ref{sec:star-recover}.
  \item Search from the endpoints other than $r$ of rejected new edges along directed old edges to find $R$. Return the coloring with $S = R \cup \{r\}$.
\end{enumerate}

\paragraph{Correctness.}
If $k \ge m$, each color gets at most one edge, which forms a forest since $H$ has no loops. Every edge is colored, so the number of colored edges at $r$ is maximum. The set $S = \{r\}$ contains $0 = k(|S| - 1)$ colored edges, so $S$ is tight, contains $r$, and equals $\{r\}$ since no edge is uncolored.

If $1 \le k < m$, Lemma~\ref{lem:star-network} shows the network meets all hypotheses of Lemma~\ref{lem:mincost}, so step~3 returns an integral minimum-cost flow. By Lemma~\ref{lem:star-recover}, step~4 colors every old edge and every accepted new edge. By Lemma~\ref{lem:star-forest}, each color forms a forest. By Lemma~\ref{lem:star-tight}, the coloring maximizes the number of colored edges at $r$. Lemma~\ref{lem:star-tight} also shows that $S$ is tight, contains $r$ and both endpoints of every uncolored edge, and equals $\{r\}$ if no edge is uncolored.

\paragraph{Running time.}
If $k \ge m$, assigning colors $1,\dots,m$ takes $O(n+m)$ time with no flow call. Suppose now that $1 \le k < m$. By Lemma~\ref{lem:star-network}, step~3 solves one minimum-cost flow problem on a network with $O(m)$ arcs. We show that all other work is deterministic and takes $O(n+m)$ time.

Since $k < m$, allocating $k$ empty color lists and grouping old edges by color take $O(m)$ time. Allocate one adjacency-list array and one visited array of size $n$ once in $O(n)$ time. For each nonempty old color $j$, build adjacency lists only at endpoints of its edges. Walk each tree once, starting from vertices in input order, to direct its edges, compute $c_j(v)$, and create color nodes $(v,j)$. Then clear only the entries touched in color $j$. Each color takes time linear in its edge count, so step~2 takes $O(n+m)$ time. Using one array of size $n$ for vertex nodes, we build the remaining $O(m)$ nodes and arcs in $O(n+m)$ time. After the flow call, we read the two outgoing arcs of each edge node in input order. This lists accepted edges by tail in input order and lists rejected edges, taking $O(n+m)$ time.

For color recovery, allocate one boolean array of size $k < m$, initialized to false, in $O(m)$ time. This array marks colors taken at the current vertex. At each vertex $v$ with $d \ge 1$ outgoing accepted edges, make three passes over its outgoing list. First, give each old edge that kept its original tail its old color, and mark that color. Second, for each remaining old edge whose old color is unmarked, give it that color and mark that color. Third, scan colors upward from $1$, giving each still uncolored edge the next unmarked color and marking that color. Then clear only the colors marked at $v$. In the upward scan, every color checked was either marked in the first two passes or gets assigned to a remaining edge. Since $d \le k$, an unmarked color in $\{1,\dots,k\}$ always exists. Because at most $d$ colors are marked or assigned at $v$, the scan checks at most $d$ colors. So vertex $v$ takes $O(d)$ time, and all vertices together take $O(m)$ time.

Finally, a breadth-first search from the endpoints other than $r$ of rejected edges along outgoing old edges finds $R$ and $S = R \cup \{r\}$ in $O(n+m)$ time. Breaking all ties by input order for vertices and edges and increasing order for colors keeps every step deterministic.
\end{proof}

% !TeX root = main.tex
\section{Adding a set of vertices}\label{sec:add}

In this section we prove Theorem~\ref{thm:add}. It is the only result of this section used later, in Section~\ref{sec:full}. We are given a multigraph $G=(V,E)$ with $n \ge 1$ vertices and $m$ edges, a set $D \subseteq V$, and a positive integer $t$. We are also given a complete coloring of $G-D$ with $k$ colors. We want to add $D$ and color its edges while keeping every edge of $G-D$ colored. Adding the vertices of $D$ one by one with Theorem~\ref{thm:star} would solve up to $|D|$ flow problems. That is too slow when $D$ is large. Instead, we allow up to $k(n-1)/t$ edges to stay uncolored, or we return a violating set.

\thmAdd*

\paragraph{Intuition.}
To add a group $U$ of new vertices in one flow call, we identify $U$ into one vertex $r$. We set aside all edges with both endpoints in $U$. The remaining new edges form a star at $r$. Theorem~\ref{thm:star} keeps every old edge colored and colors as many star edges as possible. It also returns a tight set $S$ containing $r$ and every uncolored star edge. Splitting $r$ back into $U$ gives $X = (S \setminus \{r\}) \cup U$. Every remaining uncolored edge lies inside $X$. Contracting $X$ still leaves a forest in each color outside $X$ (Lemma~\ref{lem:add-one-step}).

When some edge inside $X$ stays uncolored, we compare $|X|$ with $t|U|$ to pick a move. If $|X| > t|U|$ or $|U| = 1$, we keep the new colors and merge $X$ permanently into one block. Inside $X$, the $k$ colors hold $k(|X|-|U|)$ edges instead of $k(|X|-1)$ (Lemma~\ref{lem:add-one-step}). This leaves $k(|U|-1)$ forest places unfilled, at most a $1/t$ fraction of the block reduction $|X|-1$ (Lemma~\ref{lem:add-unfilled}). Otherwise, $|U| \ge 2$ and $|X| \le t|U|$. We keep the new colors outside $X$ and restore the old colors inside $X$. Then we split $U$ into two halves and recurse inside $X$. Because $|X| \le t|U|$, the old graph inside $X$ has at most $kt|U|$ edges. Merging one vertex leaves zero places unfilled. At the first merge with $|U| \ge 2$, the original vertices of $X$ form a dense set (Lemma~\ref{lem:add-exact}). That is why no edge stays uncolored when $G$ has no dense set, and why Section~\ref{sec:choose} eliminates dense sets.

\subsection{The recursive procedure}\label{sec:add-procedure}

Throughout the procedure, the vertices of $G$ are partitioned into disjoint nonempty \emph{blocks}. At the start, each vertex $v \in V$ forms a singleton block $\{v\}$. Later, some blocks merge permanently into larger blocks. Each block $b$ owns an initially empty set $I(b)$ of \emph{stored edges}. Every edge in $I(b)$ is a colored edge of $G$ with both endpoints in $b$. Once stored, an edge keeps its color and stays stored in its block and in any larger block formed from it.

If $D = \varnothing$, we return the given coloring of $G-D$. Otherwise we order $D$ arbitrarily and call a recursive procedure. An edge lies \emph{inside} a set of blocks if both endpoints lie in blocks of that set. It \emph{meets} the set if at least one endpoint does. Each call receives current \emph{old blocks} (possibly empty) and colored \emph{old edges} between distinct old blocks. It also receives a nonempty ordered group $U \subseteq V$ and uncolored \emph{new edges}. Each $u \in U$ is a singleton block disjoint from the old blocks, and we identify $u$ with $\{u\}$. Every new edge lies inside the old blocks and $U$, and meets $U$. The old edges, new edges, and stored sets $I(b)$ are pairwise disjoint. At the top level, the old blocks are the singletons of $V \setminus D$ and the old edges are the edges of $G-D$. The group is $U = D$, and the new edges are all edges of $G$ meeting $D$. Each call may merge subsets of its old blocks and $U$, leaving other blocks untouched. It returns colored edges between distinct resulting blocks.

\begin{figure}[htbp]
\centering
\begingroup
\tikzset{
  step vertex/.style={circle,draw=black!65,fill=white,
    line width=0.55pt,minimum size=5.4mm,inner sep=0pt,
    font=\footnotesize},
  step new/.style={step vertex,draw=orange!85!black,fill=orange!12},
  step blue/.style={line width=1.1pt,draw=blue!75!black,
    line cap=round,line join=round},
  step green/.style={line width=1.1pt,draw=ForestGreen,
    line cap=round,line join=round},
  step pending/.style={line width=0.85pt,draw=black!55,
    dash pattern=on 2.5pt off 1.8pt,line cap=round},
  step missing/.style={line width=1.05pt,draw=DarkRed,
    dash pattern=on 2.5pt off 1.7pt,line cap=round},
  step arrow/.style={line width=0.85pt,draw=black!75,
    -{Latex[length=2.1mm,width=1.35mm]}},
  step label/.style={above=3pt,inner sep=1.5pt,font=\footnotesize,align=center},
  step sublabel/.style={below=3pt,inner sep=1.5pt,font=\scriptsize,align=center},
  step set/.style={draw=violet!75!black,fill=violet!7,
    rounded corners=7pt,line width=0.7pt,dashed}
}
\resizebox{\linewidth}{!}{%
\begin{tikzpicture}[x=1cm,y=1cm,font=\small]

  % Panel 1: Before step (old colored blocks + group U)
  \begin{scope}[xshift=0cm]
    \node[step new] (p1u1) at (0,0.85) {$u_1$};
    \node[step new] (p1u2) at (0,-0.85) {$u_2$};
    \node[step vertex] (p1a) at (1.65,0.85) {$a$};
    \node[step vertex] (p1b) at (1.65,-0.85) {$b$};
    \node[step vertex] (p1c) at (3.15,-0.85) {$c$};

    \draw[step pending] (p1u1) -- (p1u2);
    \draw[step pending] (p1u1) -- (p1a);
    \draw[step pending] (p1u1) -- (p1b);
    \draw[step pending] (p1u2) -- (p1a);
    \draw[step pending] (p1u2) .. controls (0.7,-1.6) and (2.45,-1.6) .. (p1c);

    \draw[step blue] (p1a) to[bend left=18] (p1b);
    \draw[step green] (p1a) to[bend right=18] (p1b);
    \draw[step blue] (p1b) -- (p1c);

    \node[draw=orange!75!black,dashed,rounded corners=6pt,
      inner sep=4pt,fit=(p1u1)(p1u2)] (p1Ubox) {};
    \node[orange!75!black,font=\footnotesize] at (0,1.58) {$U$};

    \node[font=\footnotesize,align=center] at (1.55,-2.0)
      {(a) Old blocks and group $U$};
  \end{scope}

  % Arrow 1 -> 2
  \draw[step arrow] (3.65,0.0) --
    node[step label] {identify $U$ to $r$,\\Theorem~\ref{thm:star}}
    node[step sublabel,DarkRed] {set aside $u_1u_2$} (5.85,0.0);

  % Panel 2: Identified graph H after Theorem 3
  \begin{scope}[xshift=6.55cm]
    \node[step new] (p2r) at (0,0) {$r$};
    \node[step vertex] (p2a) at (1.65,0.85) {$a$};
    \node[step vertex] (p2b) at (1.65,-0.85) {$b$};
    \node[step vertex] (p2c) at (3.15,-0.85) {$c$};

    % Tight set S = {r,a,b}
    \node[step set,inner sep=7pt,fit=(p2r)(p2a)(p2b)] (p2S) {};
    % Redraw nodes on top of shaded box
    \node[step new] (p2r) at (0,0) {$r$};
    \node[step vertex] (p2a) at (1.65,0.85) {$a$};
    \node[step vertex] (p2b) at (1.65,-0.85) {$b$};

    \draw[step blue] (p2r) to[bend left=16] (p2a);
    \draw[step missing] (p2r) to[bend right=16] (p2a);
    \draw[step green] (p2r) -- (p2b);
    \draw[step green] (p2r) .. controls (0.25,-1.6) and (2.45,-1.65) .. (p2c);

    \draw[step blue] (p2a) to[bend left=18] (p2b);
    \draw[step green] (p2a) to[bend right=18] (p2b);
    \draw[step blue] (p2b) -- (p2c);

    \node[violet!75!black,font=\footnotesize] at (0.85,1.58) {tight set $S$};

    \node[font=\footnotesize,align=center] at (1.55,-2.0)
      {(b) Star insertion in $H$};
  \end{scope}

  % Arrow 2 -> 3
  \draw[step arrow] (10.2,0.0) --
    node[step label] {split $r$\\back to $U$} (11.75,0.0);

  % Panel 3: Split r back into U, showing X
  \begin{scope}[xshift=12.45cm]
    \node[step new] (p3u1) at (0,0.85) {$u_1$};
    \node[step new] (p3u2) at (0,-0.85) {$u_2$};
    \node[step vertex] (p3a) at (1.65,0.85) {$a$};
    \node[step vertex] (p3b) at (1.65,-0.85) {$b$};
    \node[step vertex] (p3c) at (3.15,-0.85) {$c$};

    \node[step set,inner sep=7pt,fit=(p3u1)(p3u2)(p3a)(p3b)] (p3X) {};
    % Redraw nodes on top of shaded box
    \node[step new] (p3u1) at (0,0.85) {$u_1$};
    \node[step new] (p3u2) at (0,-0.85) {$u_2$};
    \node[step vertex] (p3a) at (1.65,0.85) {$a$};
    \node[step vertex] (p3b) at (1.65,-0.85) {$b$};

    \draw[step missing] (p3u1) -- (p3u2);
    \draw[step blue] (p3u1) -- (p3a);
    \draw[step green] (p3u1) -- (p3b);
    \draw[step missing] (p3u2) -- (p3a);
    \draw[step green] (p3u2) .. controls (0.7,-1.6) and (2.45,-1.6) .. (p3c);

    \draw[step blue] (p3a) to[bend left=18] (p3b);
    \draw[step green] (p3a) to[bend right=18] (p3b);
    \draw[step blue] (p3b) -- (p3c);

    \node[violet!75!black,font=\footnotesize] at (0.85,1.58) {$X = (S \setminus \{r\}) \cup U$};

    \node[font=\footnotesize,align=center] at (1.55,-2.0)
      {(c) Resulting set $X$};
  \end{scope}

\end{tikzpicture}%
}
\endgroup
\caption{One step of the recursive procedure for $k=2$ colors (blue and green).
(a)~Old blocks $a,b,c$ carry colored edges. The new group $U=\{u_1,u_2\}$
has uncolored incident edges (dashed gray).
(b)~We set aside $u_1u_2$ inside $U$ and identify $U$ into one vertex $r$.
Theorem~\ref{thm:star} colors every old edge and three of the four edges at $r$.
One edge $ra$ (dashed red) stays uncolored inside the tight set $S=\{r,a,b\}$,
which has $|S|-1=2$ edges of each color.
(c)~Splitting $r$ back into $U$ gives $X=\{u_1,u_2,a,b\}$. Both missing edges
($u_2a$ and $u_1u_2$, dashed red) lie inside $X$ and meet $U$. Every edge
meeting $c$ outside $X$ is colored, and each color has $|X|-|U|=2$ colored
edges inside $X$.}
\label{fig:add-group-step}
\end{figure}
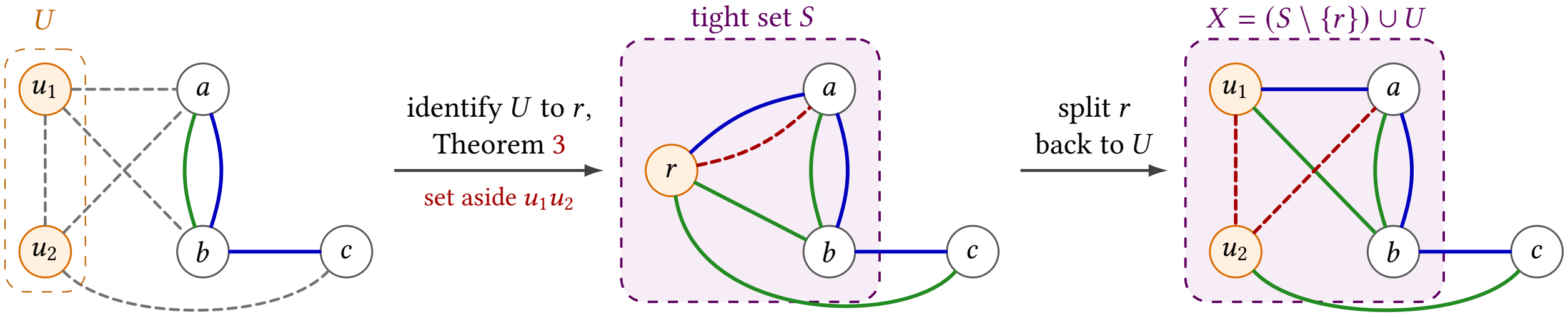

\paragraph{One recursive step.}
Each call runs the following steps (Figure~\ref{fig:add-group-step}).

\begin{enumerate}
  \item \textbf{No new edges.} If there are no new edges, leave $U$ as singleton blocks, keep all old colors, and return the old edges.

  \item \textbf{Identify $U$ and insert a star.} Set aside every new edge inside $U$. Each remaining new edge joins $U$ to an old block. Introduce a temporary vertex $r$ for $U$.
  \begin{itemize}
    \item If no new edge remains, keep the old colors as the proposed coloring and set $S = \{r\}$.
    \item Otherwise, form $H$ on $r$ and the old blocks meeting an old edge or remaining new edge. Put all those edges in $H$, attaching endpoints in $U$ to $r$ and others to their current blocks. Apply Theorem~\ref{thm:star} to $H$ and $r$. This gives a proposed partial coloring keeping all old edges colored and a tight set $S \subseteq V(H)$ containing $r$. Keep proposed colors separate until accepted.
  \end{itemize}

  \item \textbf{Split $r$ back into $U$.} Replace $r$ in $S$ by $U$ to form $X = (S \setminus \{r\}) \cup U$. Here each old block in $S \setminus \{r\}$ and each vertex of $U$ counts as one block of $X$. Call a new edge \emph{missing} if it was set aside inside $U$ or left uncolored in Step~2.

  \item \textbf{Done.} If no new edge is missing, accept the proposed colors on all old and new edges. Leave $U$ as singleton blocks and return all old and new edges.

  \item \textbf{Merge.} Otherwise, if $|U| = 1$ or $|X| > t|U|$, accept the proposed colors from Step~2 and permanently merge $X$ into one block $b$. Put into $I(b)$ the sets $I(b')$ for all $b' \in X$ and all colored edges from Step~2 inside $X$. Leave the missing edges uncolored inside $b$. Return the colored edges from Step~2 with an endpoint outside $X$.

  \item \textbf{Divide.} Otherwise, $|U| \ge 2$ and $|X| \le t|U|$. Save the old and new edges with an endpoint outside $X$ and their proposed colors from Step~2. Restore the old edges inside $X \setminus U$ to their colors before Step~2. Split $U$ into its first $\lceil |U|/2 \rceil$ vertices (the \emph{first half}) and remaining $\lfloor |U|/2 \rfloor$ vertices (the \emph{second half}).
  \begin{enumerate}
    \item Recursively add the first half to $X \setminus U$. Give it the restored old edges inside $X \setminus U$, and the new edges inside $X$ avoiding the second half.
    \item Recursively add the second half to the blocks from the first call. Give it the first call's returned edges as old edges, and the new edges inside $X$ meeting the second half.
  \end{enumerate}
  Reattach the saved outside edges at their endpoints' current blocks. Return them with the edges from the second call.
\end{enumerate}

In Step~6, every new edge between the two halves waits for the second call. The first call merges only blocks in $X$ outside the second half. Each vertex of the second half therefore stays a singleton block until the second call starts. So every waiting edge still joins the second half to an old block.

% !TeX root = ../main.tex

\paragraph{Final scan.}
After the top-level call ends, scan $E$ to count $e_G(b)$ for each final block $b$. If some final block $b$ has $e_G(b) > k(|b|-1)$, return $b$ as a violating set. Otherwise, return the partial coloring formed by the top-level returned edges and $I(b)$ for every final block $b$.

\subsection{Properties of one step and forest invariants}\label{sec:add-forests}

Step~2 omits isolated old blocks from $H$, which adds or removes no edges. Restoring them outside $S$ therefore keeps each color a forest, keeps every old edge colored, and leaves $S$ tight.

\begin{lemma}[Properties of one step]\label{lem:add-one-step}
Suppose a call has at least one new edge. Assume that each color in the old edges forms a forest on the old blocks. After Steps~2 and~3 form the proposed coloring and $X = (S \setminus \{r\}) \cup U$, the following three properties hold.
\begin{enumerate}
  \item Every missing edge lies inside $X$ and meets $U$. Every old or new edge with an endpoint outside $X$ gets a proposed color in Step~2.
  \item In each color, the edges from Step~2 with that proposed color inside $X$ form a forest on $X$ with $|X| - |U|$ edges. Across all colors, there are $k(|X|-|U|)$ such edges.
  \item In each color, take the edges from Step~2 with that proposed color and at most one endpoint in $X$. Contracting $X$ to one vertex turns them into a forest.
\end{enumerate}
\end{lemma}
\begin{proof}
First suppose all new edges lie inside $U$. Then no new edge remains in Step~2, so Step~2 sets $S = \{r\}$ and keeps the old colors. Step~3 therefore gives $X = U$. Every new edge lies inside $U = X$ and is missing. Every old edge lies outside $X$ and keeps its color, proving~(1). No colored edge meets $X$, so each color has $0 = |X| - |U|$ edges inside $X$, proving~(2). Contracting $X$ leaves the old forests plus one isolated vertex, proving~(3).

Otherwise, Step~2 calls Theorem~\ref{thm:star} on $H$ and $r$. Every old edge gets a proposed color, so every uncolored edge of $H$ is a new edge meeting $r$. The tight set $S$ contains $r$ and both endpoints of every uncolored edge of $H$. Replacing $r$ by $U$ turns $S$ into $X$, putting every uncolored edge of $H$ inside $X$ and meeting $U$. Set-aside edges lie inside $U \subseteq X$, so every missing edge lies inside $X$ and meets $U$. Now take any edge with an endpoint outside $X$. It was not set aside. It also cannot stay uncolored in $H$, because then both endpoints would lie in $S$ and thus in $X$. So it gets a proposed color, proving~(1).

For~(2), $r \in S$ and $U$ is disjoint from the old blocks, so $|S| = |X| - |U| + 1$. Because $S$ is tight (Theorem~\ref{thm:star}), Lemma~\ref{lem:tight-tree} says each color's edges in $H$ inside $S$ form a spanning tree of $S$. That tree has $|S| - 1 = |X| - |U|$ edges. Splitting $r$ into $U$ moves endpoints at $r$ to $U$ and fixes all others. Because edges inside $U$ were set aside, these are all edges of that color from Step~2 inside $X$. Splitting one vertex of a forest keeps it a forest (Lemma~\ref{lem:expand} with no internal edges). Thus each color forms a forest on $X$ with $|X| - |U|$ edges ($k(|X|-|U|)$ total), proving~(2).

For~(3), fix a color. Because $S$ is tight in $H$, contracting $S$ in that color's proposed forest of $H$ produces a forest by Lemma~\ref{lem:contract}. Restoring any omitted old blocks adds only isolated vertices, so it remains a forest. An edge of $H$ has at most one endpoint in $S$ exactly when it has at most one endpoint in $X$ after splitting $r$ into $U$. Map the contracted vertex of $X$ to the contracted vertex of $S$, and fix every old block outside $X$. This map is an isomorphism between the two contracted graphs, proving~(3).
\end{proof}

\begin{remark}[Expanding blocks in a forest]\label{rem:add-expand-blocks}
Suppose a vertex set is partitioned into nonempty blocks whose internal edges form a forest in each block. Assume contracting every block turns the between-block edges into a forest. Then all these edges together form a forest. To see why, expand the blocks one by one and add each block's internal forest. Each edge already present has at most one endpoint in the expanded block, so Lemma~\ref{lem:expand} keeps the graph a forest at each step.
\end{remark}

\begin{lemma}[Forest invariants and edge accounting]\label{lem:add-invariants}
Suppose a call satisfies its input conditions. That is, each color in the old edges forms a forest on the old blocks. Also, every current block $b$ has stored edges $I(b)$ inside $b$ forming $k$ forests on $b$. Then the call leaves all blocks outside its old blocks and $U$ untouched. It replaces its old blocks and $U$ by a partition of their original vertices into nonempty blocks. It returns colored edges between distinct resulting blocks with three properties.
\begin{enumerate}
  \item In each color, the returned edges form a forest on the resulting blocks.
  \item Throughout the call, every current block $b$ has $I(b)$ inside $b$ forming $k$ forests on $b$.
  \item The returned and newly stored edges are disjoint subsets of the call's old and new edges. Every old edge is returned or newly stored. Every uncolored new edge lies inside one resulting block.
\end{enumerate}
\end{lemma}
\begin{proof}
We induct on $|U| \ge 1$ and check the four ways the call can end.

\emph{Step~1 (no new edges).}
No block merges and no edge is stored. Adding the isolated singletons of $U$ to each old forest gives~(1). Stored sets stay unchanged for old blocks and empty for $U$, giving~(2). All old edges are returned and there are no new edges, giving~(3).

In the remaining cases there is at least one new edge, so Lemma~\ref{lem:add-one-step} applies.

\emph{Step~4 (done).}
No new edge is missing, so none was set aside and at least one new edge remained in Step~2. Theorem~\ref{thm:star} then colored all remaining new edges and returned $S = \{r\}$, giving $X = U$. No block merges and no edge is stored, giving~(2). All old and new edges are returned, giving~(3). Because no edge lies inside $X = U$, contracting $X$ yields a forest in each color by Lemma~\ref{lem:add-one-step}(3). Splitting $X$ back into $U$ keeps each color a forest by Lemma~\ref{lem:expand} with no internal edges, giving~(1).

\emph{Step~5 (merge).}
Merging replaces $X$ by one block $b$ and leaves blocks outside $X$ untouched. Step~5 returns the colored edges from Step~2 with an endpoint outside $X$, so they join distinct resulting blocks. Fix a color. Its returned edges come from contracting $X$ to $b$ in the Step~2 edges of that color with at most one endpoint in $X$. By Lemma~\ref{lem:add-one-step}(3), they form a forest, giving~(1). For~(2), only $b$ is new. In each color, the newly stored Step~2 edges inside $X$ form a forest on $X$ (Lemma~\ref{lem:add-one-step}(2)). Each $b' \in X$ has a stored forest in $I(b')$ by hypothesis (empty for $u \in U$). So Remark~\ref{rem:add-expand-blocks} applied to $X$ shows $I(b)$ forms $k$ forests on $b$, giving~(2). For~(3), every edge with an endpoint outside $X$ gets colored (Lemma~\ref{lem:add-one-step}(1)) and is returned. Every old edge is colored in Step~2. Each colored edge from Step~2 inside $X$ joins distinct blocks of $X$, so it belongs to no earlier stored set. Step~5 stores it in $I(b)$. Any remaining edge inside $X$ is a missing new edge inside $b$, giving~(3).

\emph{Step~6 (divide).}
Here $|U| \ge 2$, so both halves are nonempty and smaller than $|U|$. Step~6 partitions the call's old and new edges into four disjoint sets. The outside edges all get colored by Lemma~\ref{lem:add-one-step}(1). The old edges inside $X \setminus U$ keep their old colors, which are subgraphs of the old forests and so form $k$ forests on $X \setminus U$. The new edges inside $X$ avoiding the second half all meet the first half, because every new edge meets $U$. The remaining edges are the new edges inside $X$ meeting the second half. By induction, the first call satisfies~(1)--(3) on $X \setminus U$ and the first half, leaving the second half and blocks outside $X$ untouched. Thus the second half stays singletons, and the first call's returned edges form $k$ forests on its resulting blocks. Those returned edges come from the first call's input, so they are disjoint from the second call's new edges. By induction, the second call satisfies~(1)--(3) on those blocks and the second half without touching blocks outside $X$. Together, the two calls replace $X$ by a nonempty partition of its vertices.

Both calls keep~(2) and blocks outside $X$ are untouched, giving~(2). For~(1), fix a color. Each saved outside edge has at most one endpoint in the resulting blocks of $X$. Contract those blocks of $X$ to one vertex. Mapping that vertex to the contracted vertex of $X$ and fixing blocks outside $X$ gives an isomorphism to the forest of Lemma~\ref{lem:add-one-step}(3). By~(1) for the second call, its returned edges form a forest on those blocks. Lemma~\ref{lem:expand} then gives~(1). For~(3), disjointness of the four sets and~(3) for both calls keep returned and newly stored edges disjoint inside the call's old and new edges. Every old edge is returned as an outside edge or enters the first call. There it is stored, or passed to the second call and stored or returned. Any uncolored new edge lay inside one block after the call that left it uncolored. Since blocks only merge, it stays inside one resulting block, giving~(3).
\end{proof}

\subsection{Bounding the uncolored edges and the exact cases}\label{sec:add-count}

Inside a block $b$, $k$ forests hold at most $k(|b|-1)$ edges. Suppose Step~5 merges a set $X$ of blocks for a group $U$. As we verify in Lemma~\ref{lem:add-unfilled}, the sum of $k(|b|-1)$ over all blocks rises by $k(|X|-1)$. Step~5 stores $k(|X|-|U|)$ edges from Step~2 inside $X$ (Lemma~\ref{lem:add-one-step}(2)). We call the difference $k(|X|-1) - k(|X|-|U|) = k(|U|-1)$ the number of \emph{unfilled places} at that merge.

\begin{lemma}[Counting unfilled places and the final scan]\label{lem:add-unfilled}
Consider a run of the procedure on $G$, $D$, and $t$.
\begin{enumerate}
  \item At every point during the run, the sum of $k(|b|-1) - |I(b)|$ over all current blocks $b$ equals the total number of unfilled places across all merges so far.
  \item Across the whole run, the total number of unfilled places across all merges is at most $k(n-1)/t$.
  \item The final scan returns either a violating set of $G$, or a partial coloring of $G$ with $k$ colors that colors every edge of $G-D$. In the second case, the number of uncolored edges is at most the total number of unfilled places, which is at most $k(n-1)/t$.
\end{enumerate}
\end{lemma}
\begin{proof}
For~(1), initially every block is a singleton $\{v\}$ with $|b|=1$ and $|I(b)|=0$, so both sides are $0$. Only Step~5 changes blocks or stored sets. Suppose Step~5 merges $X$ into one block $b'$ for a group $U$. Because the blocks of $X$ are disjoint, $|b'| = \sum_{b \in X} |b|$ and $\sum_{b \in X}(|b|-1) = |b'|-|X|$. Thus $\sum_b k(|b|-1)$ rises by $k(|b'|-1) - k(|b'|-|X|) = k(|X|-1)$. The $k(|X|-|U|)$ colored edges from Step~2 inside $X$ (Lemma~\ref{lem:add-one-step}(2)) join distinct blocks of $X$, so they belong to no earlier $I(b)$. Thus $I(b')$ is their disjoint union with $I(b)$ for $b \in X$, raising $\sum_b |I(b)|$ by $k(|X|-|U|)$. Subtracting, $\sum_b (k(|b|-1) - |I(b)|)$ rises by $k(|U|-1)$, proving~(1) by induction.

For~(2), consider a merge of $X$ for a group $U$. If $|U| = 1$, it adds $0 \le k(|X|-1)/t$ unfilled places (since $|X|, k, t \ge 1$). Otherwise $|U| \ge 2$, so Step~5 merged only because $|X| > t|U|$. Both sides are integers, so $t|U| \le |X|-1$. Using $k, t \ge 1$ gives $k(|U|-1) < k|U| \le k(|X|-1)/t$. Each merge lowers the block count by $|X|-1$. Starting from $n \ge 1$ singletons and ending with at least one block, the values $|X|-1$ sum to at most $n-1$. Summing over all merges gives at most $k(n-1)/t$ unfilled places.

For~(3), if $D = \varnothing$, no merge occurs and we return the complete coloring of $G-D = G$. Otherwise, apply Lemma~\ref{lem:add-invariants} to the top-level call. Suppose the final scan finds a final block $b$ with $e_G(b) > k(|b|-1)$. Because $G$ has no loops, $e_G(\{v\}) = 0$ for every singleton, so $|b| \ge 2$ and $b$ is a violating set. Otherwise, every final block $b$ satisfies $e_G(b) \le k(|b|-1)$. We return the top-level returned edges together with $I(b)$ for each final block $b$. By Lemma~\ref{lem:add-invariants}(1)--(2) and Remark~\ref{rem:add-expand-blocks}, each color forms a forest on $V$. By Lemma~\ref{lem:add-invariants}(3), these edge sets are disjoint, every edge of $G-D$ is colored, and every uncolored edge lies inside some final block $b$. Top-level returned edges join distinct final blocks, so the colored edges inside a final block $b$ are exactly $I(b)$. Thus $b$ holds $e_G(b) - |I(b)|$ uncolored edges. Summing over all final blocks $b$, and using $e_G(b) \le k(|b|-1)$ with~(1) and~(2), gives
\begin{equation*}
  \sum_b \bigl(e_G(b) - |I(b)|\bigr)
  \le \sum_b \bigl(k(|b|-1) - |I(b)|\bigr)
  \le \frac{k(n-1)}{t}.
\end{equation*}
By~(1), the middle sum equals the total number of unfilled places, proving~(3).
\end{proof}

\begin{lemma}[The two exact cases]\label{lem:add-exact}
If $2t \ge n$, or if $G$ has no dense set, then every merge in Step~5 has $|U| = 1$. Thus, if the final scan does not return a violating set, no edge of $G$ is left uncolored.
\end{lemma}
\begin{proof}
First assume $2t \ge n$, and consider any merge of a block set $X$ for a group $U$. Because the blocks of $X$ are disjoint nonempty subsets of $V$, we have $|X| \le n$. If $|U| \ge 2$, then $t|U| \ge 2t \ge n \ge |X|$, so $|X| > t|U|$ fails. Thus Step~5 can merge only when $|U| = 1$.

Now assume $G$ has no dense set, and suppose for a contradiction that some merge has $|U| \ge 2$. Take the first such merge, with block set $X$ and group $U$. Because $|U| \ge 2$, Step~5 merges only when $|X| > t|U|$. Let $R = \bigcup_{b \in X} b$. Because the blocks of $X$ are disjoint and nonempty, $|X| \le |R|$. Every earlier merge had $|U| = 1$ and left $0$ unfilled places. By Lemma~\ref{lem:add-unfilled}(1), the sum of $k(|b|-1) - |I(b)|$ over all current blocks $b$ is $0$ right before this merge. By Lemma~\ref{lem:add-invariants}(2), each $I(b)$ forms $k$ forests on $b$, so $|I(b)| \le k(|b|-1)$. Every term in the sum is nonnegative, so $|I(b)| = k(|b|-1)$ for every current block $b$. Summing over $b \in X$ gives $\sum_{b \in X} |I(b)| = k(|R| - |X|)$. By Lemma~\ref{lem:add-one-step}(2), Step~2 also colors $k(|X|-|U|)$ edges inside $X$. Each of these edges joins distinct blocks of $X$, so it lies in $R$ and outside $I(b)$ for every $b \in X$. Because the sets $I(b)$ for $b \in X$ are disjoint, $e_G(R) \ge k(|R|-|X|) + k(|X|-|U|) = k(|R|-|U|)$. Because $G$ has no dense set,
\begin{equation*}
  k(|R| - |U|) \le e_G(R) \le k\left(1 - \frac{1}{t}\right)|R| = k|R| - \frac{k|R|}{t}.
\end{equation*}
Subtracting $k|R|$ and dividing by $-k/t < 0$ (using $k, t \ge 1$) gives $|R| \le t|U|$. Because $|X| \le |R|$, we get $|X| \le t|U|$, contradicting $|X| > t|U|$.

In both cases every merge has $|U| = 1$, leaving $0$ unfilled places. By Lemma~\ref{lem:add-unfilled}(3), if the final scan does not return a violating set, no edge of $G$ is left uncolored.
\end{proof}

\subsection{Data structures and running time}\label{sec:add-time}

Each edge permanently stores its original endpoints and one color field, initialized to its color in $G-D$ or uncolored. An array of length $n$ stores each vertex's current block name, giving constant-time endpoint lookup. Each block keeps its size and a linked list of its vertices, with first and last pointers for constant-time appending. When Step~5 merges $X$, we pick a largest block in $X$. For each other block in $X$, we update its vertices in the block-name array and append its vertex list. We also add its size to the largest block and set its size to $0$.

Every edge list is a linked list with first and last pointers, so list concatenation in Steps~4 and~6 takes constant time. Reattaching outside edges in Step~6 needs no scan because edges look up blocks in the block-name array. Global arrays of length $n$, initialized once, hold membership flags for $U$, $X$, and the second half. They also assign local numbers $1,\dots,|V(H)|$ to $r$ and the old blocks touched by Step~2, recording touched blocks to map back in constant time. Each call clears only entries it touched before recursing. Proposed colors from Theorem~\ref{thm:star} live in a local array of length $|E(H)|$ discarded before recursing. Steps~4--6 copy only accepted colors into the edges' color fields, keeping restored old colors intact and stored edges unchanged. Isolated old blocks are never passed or scanned because Step~2 uses only blocks meeting edges of $H$.

\begin{lemma}[Flow arcs and running time]\label{lem:add-time}
Every minimum-cost flow network built by the algorithm comes from Theorem~\ref{thm:star} on a multigraph with at most $m$ edges. Across the run, these networks use $O((m + kt|D|)\log n)$ arcs in total, and all other work takes $O((n + m + kt|D|)\log n)$ time.
\end{lemma}
\begin{proof}
If $D = \varnothing$, returning the given coloring takes $O(n+m)$ time with no flow calls. Because $\log n \ge 1$ (Section~\ref{sec:prelim}), this satisfies the claimed bounds. Now assume $|D| \ge 1$. Give the top-level call depth~$0$, and give depth $d+1$ to calls made by Step~6 at depth $d$. Each division splits $U$ into halves of size at most $\lceil |U|/2 \rceil$. For any real $x$, an integer $z$ satisfies $2z \ge \lceil x \rceil$ exactly when $2z \ge x$, so $\lceil \lceil x \rceil / 2 \rceil = \lceil x/2 \rceil$. By induction on $d$, every call at depth $d$ has $|U| \le \lceil |D|/2^d \rceil$. At $d = \lceil \log_2 n \rceil$, we have $2^d \ge n \ge |D|$, so $|U| = 1$ and no call divides further. Thus there are at most $\lceil \log_2 n \rceil + 1 = O(\log n)$ depths.

Fix a depth $d \ge 0$. Each division splits $U$ into disjoint halves and sends each new edge inside $X$ to at most one child. By induction on $d$, the groups $U$ at depth $d$ are disjoint subsets of $D$ ($\sum |U| \le |D|$). Likewise, the new edges at depth $d$ are disjoint subsets of $E$, at most $m$ total. Depth~$0$ has at most $m$ old edges. For $d \ge 1$, a dividing call at depth $d-1$ has $|U| \ge 2$ and $|X| \le t|U|$. Its first child gets $k$ forests on $X \setminus U$, which has fewer than $|X|$ blocks. Because $|X| \ge 2$, this gives at most $k(|X|-1) \le kt|U|$ old edges even when $X \setminus U = \varnothing$. Its second child gets the first child's returned edges, which form $k$ forests on the blocks from $X \setminus U$ and the first half (Lemma~\ref{lem:add-invariants}(1)). Because the second half is nonempty, the first child starts with at most $|X|-1$ blocks, and merging only lowers that count. So the second child also gets at most $k(|X|-1) \le kt|U|$ old edges. Summing $2kt|U|$ over all dividing calls at depth $d-1$ gives at most $2kt|D|$ old edges across depth $d$. By induction on depth via Lemma~\ref{lem:add-invariants}(3), every call's old and new edges are disjoint subsets of $E$. So every $H$ passed to Theorem~\ref{thm:star} has at most $m$ edges.

Consider one call with group $U$ and $s$ old and new edges total, excluding recursive calls and Step~5 block-name updates. If Step~2 builds $H$, then $s \ge 1$ and every vertex of $H$ except $r$ meets an edge of $H$. So $|E(H)| \le s$ and $|V(H)| \le 1 + 2s$. Theorem~\ref{thm:star} then uses $O(s)$ flow arcs and $O(s)$ other work. Also $|X| \le |V(H)| + |U| = O(|U|+s)$, or $|X| = |U|$ if $H$ is not built. Setting and clearing flags, splitting $U$, and scanning $X$ in Step~5 take $O(|U|+s)$ time. Scanning edges to build $H$, copy accepted colors, and split lists in Steps~4--6 takes $O(s)$ time, and list concatenation takes constant time. Because $k, t \ge 1$, we have $|D| \le kt|D|$. Summing over depth $d \ge 0$ gives $O(m + kt|D|)$ flow arcs and non-merge work. Over all $O(\log n)$ depths, each totals $O((m + kt|D|)\log n)$.

Initialization and building the initial lists take $O(n+m)$ time. In Step~5, each block-name update moves a vertex from a block $b$ into a block of size at least $|b|$. Its block size therefore at least doubles. Because block sizes lie between $1$ and $n$, each vertex is updated at most $\lfloor \log_2 n \rfloor$ times. All block-name updates across the run thus take $O(n \log n)$ time. The final scan reads $E$ once to count $e_G(b)$ for each final block $b$ and tests whether $e_G(b) > k(|b|-1)$. It then outputs a violating block or the color fields of $E$ in $O(n+m)$ time. Summing all terms gives $O((n + m + kt|D|)\log n)$ other work.
\end{proof}

\subsection{Proof of Theorem~\ref{thm:add}}\label{sec:add-proof}

\thmAdd*

\begin{proof}
Run the recursive procedure and final scan of Section~\ref{sec:add-procedure} on $G$, $D$, the given coloring of $G-D$, and $t$. If $D = \varnothing$, we return the complete coloring of $G-D = G$ with no uncolored edges. Otherwise, Lemma~\ref{lem:add-unfilled}(3) shows that the final scan returns either a violating set of $G$, or a partial coloring of $G$ with $k$ colors. In the second case, every edge of $G-D$ is colored and at most $k(n-1)/t$ edges stay uncolored. If $2t \ge n$ or if $G$ has no dense set, Lemma~\ref{lem:add-exact} shows that in the second case no edge stays uncolored. Finally, Lemma~\ref{lem:add-time} bounds the total flow arcs by $O((m + kt|D|)\log n)$ and all other work by $O((n + m + kt|D|)\log n)$.
\end{proof}

% Reserve Theorems 1--4 until the preceding sections are written.
\ifnum\value{theorem}<4\relax
  \setcounter{theorem}{4}
\fi
% Attach label sec:choose to choose.tex's section without editing choose.tex.
\let\origsection\section
\def\section#1{\let\section\origsection\origsection{#1}\label{sec:choose}}
\section{Choosing vertices to remove}
In this section we prove Theorem~\ref{thm:choose}. We use a partial
coloring of the edges with \(k\) colors to choose a small set of
vertices to remove. For a given \(t\), we want the density of
the remaining graph to be at most \(k(1-1/t)\).

\begin{theorem}\label{thm:choose}
Let \(G=(V,E)\) be an undirected multigraph with \(n\) vertices and
\(m\) edges. Suppose its edges are partially colored with \(k\) colors,
each color forms a forest, and \(u\) edges are uncolored.
Given this coloring and a positive integer \(t\le n\), algorithm \textsc{ReduceDensity} finds
a set \(A\subseteq V\) such that for every \(S\subseteq V\setminus A\), we have
\[
  e(S)\le k\left(1-\frac{1}{t}\right)|S|.
\]
The size of \(A\) satisfies
\[
  |A|=O\!\left(\left(\frac{n}{t}+\frac{u}{k}\right)\log k\right).
\]
The algorithm uses \(O(m+kn)\) time and space.
\end{theorem}

The graph \(G-A\) has density at most \(k(1-1/t)\) if and only if
\(A\) contains at least one vertex from every dense set of \(G\).

There may be too many dense sets to list. Our idea is to
form groups of vertices so that every
dense set \(S\) contains a whole group. Any vertex we choose
from that group belongs to \(S\). So it suffices to find a
small set \(A\) that meets every group.

It is easier for our algorithm to work with trees.
So we add a new vertex \(r\) to \(G\). In each color \(i\),
we choose one vertex in each component and join it to \(r\)
by an edge of color \(i\). We call the resulting graph \(H\).
Let \(F_i\) be the tree of color \(i\) in \(H\), rooted at \(r\).

Every new edge has one endpoint at \(r\). So for every
\(S\subseteq V\), the number of edges inside \(S\) stays
the same. Thus \(S\) is dense in \(G\) if and only if it
is dense in \(H\). Since \(r\notin S\), any vertex we choose from \(S\) in \(H\) also belongs to \(G\). So after we meet every dense set of \(H\), we can leave \(r\) out of \(A\).
\subsection{Rewriting the density inequality}\label{sec:reduction}

Recall that \(S\subseteq V\) is dense in \(H\) if
\[
  e(S)>k(1-1/t)|S|.
\]
We first express \(e(S)\) in terms of the degrees of the vertices in \(S\).

Let us see what we count in \(\sum_{v\in S}\deg_H(v)\).
If an edge has both endpoints in \(S\), we count it twice.
If it has exactly one endpoint in \(S\), we count it once.
There are \(e(S)\) edges of the first kind and \(\cut_H(S)\)
of the second. So
\begin{equation}\label{eq:degree-identity}
  2e(S)=\sum_{v\in S}\deg_H(v)-\cut_H(S).
\end{equation}
Using \eqref{eq:degree-identity}, we can write the density
inequality as
\[
  \sum_{v\in S}\frac{\deg_H(v)}{k}-\frac{\cut_H(S)}{k}
  >2(1-1/t)|S|.
\]

The right side is a sum too. It has one term \(2(1-1/t)\)
for each \(v\in S\). For each vertex \(v\), both \(\deg_H(v)/k\) and \(2(1-1/t)\) are fixed. To compute \(\cut_H(S)\), we also need to know which of the neighbors of each \(v\in S\) lie outside \(S\).

So we put both sums over vertices on the left of the
inequality and \(\cut_H(S)/k\) on the right. We get
\[
  \sum_{v\in S}\left(\frac{\deg_H(v)}{k}
        -2\left(1-\frac1t\right)\right)>\frac{\cut_H(S)}k.
\]
We take the term in parentheses as the weight of \(v\).

\begin{definition}\label{def:initial-weight}
For each vertex \(v\) of \(H\), define
\[
  w(v)=\frac{\deg_H(v)}{k}-2\left(1-\frac1t\right).
\]
For a set \(S\) of vertices, let \(w(S)=\sum_{v\in S}w(v)\).
\end{definition}

With these weights, \(S\subseteq V\) is dense in \(H\) if and only if
\[
  w(S)>\frac{\cut_H(S)}k.
\]

Now consider a dense set \(S\). Each edge of \(H\) has at
most one color. So
\[
  \frac1k\sum_{i=1}^k\cut_{F_i}(S)
  \ \le\ \frac{\cut_H(S)}k\ <\ w(S).
\]
The average of the \(k\) numbers \(\cut_{F_i}(S)\) is less
than \(w(S)\). So for at least one color \(i\),
\[
  w(S)>\cut_{F_i}(S).
\]

The color may differ from one dense set to another. So we
ask for one set \(A\) that meets every \(S\) satisfying this
inequality in at least one color. This strengthens our requirement on \(A\). Every dense set satisfies the inequality in some color, and some sets that are not dense may satisfy it too.

The number of vertices we choose will depend on the sum of
the \(w(v)\)'s. We next bound this sum.

\begin{lemma}\label{lem:total-weight}
The weights in Definition~\ref{def:initial-weight} satisfy
\[
  \sum_{v\in V\cup\{r\}}w(v)\le 2\left(\frac nt+\frac uk\right).
\]
\end{lemma}
\begin{proof}
Each tree \(F_i\) has \(n+1\) vertices and \(n\) edges.
So \(H\) has \(kn\) colored edges and \(u\) uncolored edges.
The sum of the degrees counts each edge twice. By
Definition~\ref{def:initial-weight},
\[
  \sum_{v\in V\cup\{r\}}w(v)
  =\frac{2(kn+u)}{k}-2(1-1/t)(n+1)
  =2\left(\frac nt+\frac uk\right)-2(1-1/t).
\]
This is at most \(2(n/t+u/k)\).
\end{proof}

Now that we have bounded the sum, we no longer need the
formula for \(w(v)\) to choose \(A\). Given the colored graph,
algorithm \textsc{Choose} works with any array of real numbers \(w(v)\)
such that
\[
  w(v)\ge 0\quad\text{for every }v,\qquad \sum_v w(v)\le W.
\]
By Lemma~\ref{lem:total-weight}, our weights satisfy the second
condition with \(W=2(n/t+u/k)\). Some of them may be negative.

For now, assume that every weight is nonnegative. In
Section~\ref{sec:weighted-algorithm}, we prove Theorem~\ref{thm:weighted-cut}
under this assumption. With the bound in
Lemma~\ref{lem:total-weight}, it gives
\(|A|=O((n/t+u/k)\log k)\). In Section~\ref{sec:nonnegative}, we show
how algorithm \textsc{AdjustWeights} eliminates the negative weights. We then prove
Theorem~\ref{thm:choose} in Section~\ref{sec:choose-proof}.

We describe algorithm \textsc{Choose} first so we know what algorithm \textsc{AdjustWeights} must guarantee. Algorithm~1 shows how the two fit together. Algorithm \textsc{AdjustWeights} gives us a graph \(J\) with nonnegative weights \(w'\). We then run algorithm \textsc{Choose} on \(J\) with these weights.

\begin{pseudocode}{1}{ReduceDensity}{G,F_1,\ldots,F_k,t}
\stepcode{Copy \(G\) to \(H\) and add a new vertex \(r\).}
\stepcode{\textbf{for} \(i=1,\ldots,k\) \textbf{do}}
\begin{scopeblock}
  \stepcode{Join \(r\) to one vertex of each component of \(F_i\) by an edge of color \(i\) in \(H\).}
  \stepcode{Let \(F_i\) now denote the tree of color \(i\) in \(H\).}
\end{scopeblock}
\codegap
\stepcode{\textbf{for each} \(v\in V\cup\{r\}\) \textbf{do}}
\begin{scopeblock}
  \stepcode{\(w(v)\gets \deg_H(v)/k-2(1-1/t)\)}
\end{scopeblock}
\codegap
\stepcode{\((J,F'_1,\ldots,F'_k,w')\gets\text{\textsc{AdjustWeights}}(H,F_1,\ldots,F_k,w,r,t)\)}
\stepcode{\(A\gets\text{\textsc{Choose}}(J,F'_1,\ldots,F'_k,w',r)\)}
\stepcode{\textbf{return} \(A\setminus\{r\}\)}
\end{pseudocode}

\subsection{Choosing vertices with nonnegative weights}\label{sec:weighted-algorithm}

In this subsection, we are given a tree in each color and
a nonnegative weight for each vertex. We present algorithm \textsc{Choose}, which finds one set of vertices for all
the colors. Theorem~\ref{thm:weighted-cut} states what
this set guarantees.

\begin{theorem}\label{thm:weighted-cut}
Let \(G=(V,E)\) be an undirected multigraph with \(n\) vertices
and \(m\) edges. Suppose its edges are partially colored with \(k\) colors
and the edges of each color \(i\) form a tree \(F_i\) on \(V\). Let \(w(v)\ge 0\) for
every \(v\in V\).

Given this coloring and these weights, we can find a set \(A\subseteq V\)
such that for every \(S\subseteq V\setminus A\) and every color \(i\),
we have
\[
  w(S)\le\cut_{F_i}(S).
\]
The algorithm chooses one starting vertex and \(O(W\log k)\)
more vertices, where \(W=\sum_{v\in V}w(v)\). It uses
\(O(m+nk)\) time and space.
\end{theorem}

Fix a color \(i\). We need to meet every set \(S\) with
\(w(S)>\cut_{F_i}(S)\). We will form at most \(3W\) disjoint
groups of vertices in this color, where \(W=\sum_{v\in V}w(v)\).
We want each such \(S\) to contain either the starting vertex or a whole group. We then use a classical greedy algorithm for set
cover to meet the groups of all \(k\) colors together.

For this color, we look for an ordering \(v_1,\ldots,v_n\) of the vertices. We call a set of consecutive vertices in this
order an \emph{interval}. Suppose we can divide \(S\) into
at most \(\cut_{F_i}(S)\) intervals. Since \(w(S)>\cut_{F_i}(S)\),
at least one of these intervals must weigh more than one.
It will be enough to put a whole group inside that interval.

To find such an ordering, we run DFS in \(F_i\). When we
first visit a vertex, we add it to the end of the list.
We will bound the number of intervals by counting how often the walk enters \(S\). If the walk starts outside \(S\), it must enter \(S\) before it can list any vertex of \(S\). So we start DFS at the same root \(r\) in every color and add \(r\) to \(A\). We can now restrict our attention to sets \(S\) with \(r\notin S\).

\begin{lemma}\label{lem:dfs-intervals}
For every \(S\subseteq V\setminus\{r\}\) with
\(w(S)>\cut_{F_i}(S)\), there is an interval \(I\) in the
DFS order of \(F_i\) such that \(I\subseteq S\) and \(w(I)>1\).
\end{lemma}
\begin{proof}
The DFS walk uses each edge once in each direction.
If exactly one endpoint is in \(S\), the walk enters \(S\)
once along that edge. So it enters \(S\) exactly
\(\cut_{F_i}(S)\) times.

From the time the walk enters \(S\) until it leaves, every
vertex it adds to the list belongs to \(S\). These vertices
appear consecutively. The walk may leave \(S\) without visiting a new vertex. So each time it enters \(S\), it adds at most one interval to the list.

The walk starts outside \(S\) and adds each vertex of \(S\)
to the list once. So the intervals together weigh \(w(S)\).
If each weighed at most one, their total would be at most
\(\cut_{F_i}(S)\). Hence one of them weighs more than one.
\end{proof}

We now strengthen the requirement on \(A\). We will meet
every interval \(I\) with \(w(I)>1\), even if
\(w(I)\le\cut_{F_i}(I)\). Take a set \(S\) with \(r\notin S\)
and \(w(S)>\cut_{F_i}(S)\). Since \(F_i\) is connected,
\(\cut_{F_i}(S)\ge1\). Lemma~\ref{lem:dfs-intervals} gives an interval of weight
greater than one inside \(S\). Meeting that interval meets \(S\).

Since \(v_1=r\) is already in \(A\), we form the groups
in the array \(v_2,\ldots,v_n\). We want every interval of weight greater than one to contain a whole group. We also want few groups. So we set a minimum weight for each group and end it as soon as it reaches that weight.

We use \(1/3\) as the minimum. We read the array from left
to right and collect consecutive vertices that each weigh
less than \(1/3\). As soon as their total reaches \(1/3\),
they form a group. We start again at the next vertex.

If we reach a vertex \(v\) that weighs at least \(1/3\),
it forms a group by itself. Any vertices we were still collecting just before \(v\) weigh less than \(1/3\) together. We ignore them. They belong to no group. We start again after \(v\). At the end of the array, we also ignore any vertices
we were collecting if their total is less than \(1/3\).

\begin{lemma}\label{lem:interval}
The groups are disjoint and each weighs at least \(1/3\).
Every interval \(I\) of the array with \(w(I)>1\) contains
a whole group.
\end{lemma}
\begin{proof}
Once we form a group, we start the next one after it. So
the groups are disjoint. By construction, each weighs
at least \(1/3\).

If any vertex in \(I\) weighs at least \(1/3\), it forms
a whole group inside \(I\). Otherwise, each vertex in \(I\) weighs less than \(1/3\). Since their total exceeds one, we must finish at least one group before we leave \(I\).

Take the first group that ends in \(I\). If it starts in
\(I\), we are done. Suppose it starts before \(I\).
Just before we added its last vertex, the group weighed
less than \(1/3\). That vertex also weighs less than \(1/3\).
So the group weighs less than \(2/3\).

Since all weights are nonnegative, the part of this group
inside \(I\) also weighs less than \(2/3\). This leaves more than \(1-2/3=1/3\) in \(I\) after the first group. This is why the minimum of \(1/3\) works. We have enough weight to form a whole second group inside \(I\).
\end{proof}

We repeat this construction in each color. The next lemma
connects the groups to the sets in Theorem~\ref{thm:weighted-cut}.

\begin{lemma}\label{lem:tree-cover}
If \(w(S)>\cut_{F_i}(S)\), then \(S\) contains \(r\) or
a whole group of color \(i\). Each vertex belongs to at most
\(k\) groups. There are at most \(3W\) groups per color and
\(3kW\) in all, where \(W=\sum_{v\in V}w(v)\).
\end{lemma}
\begin{proof}
If \(r\notin S\), Lemma~\ref{lem:dfs-intervals} gives an
interval \(I\subseteq S\) of weight greater than one.
Lemma~\ref{lem:interval} gives a group \(C\subseteq I\).
So \(C\subseteq S\).

In one color, the groups are disjoint. Thus each vertex
belongs to at most one group per color. Also, the groups
in that color weigh at most \(W=\sum_{v\in V}w(v)\) in
total. Since each weighs at least \(1/3\), there are at
most \(3W\) of them.
\end{proof}

Choosing one vertex for each group gives a bound of \(3kW\) vertices. To do better, we use the fact that one vertex can meet groups of several colors.

So we put the groups of all colors on one list. We choose
a vertex that belongs to the most groups on the list and
add it to \(A\). We remove all groups containing it from
the list and repeat until the list is empty. Algorithm~2
shows both how we form the groups and how we choose the vertices.

\begin{pseudocode}{2}{Choose}{G,F_1,\ldots,F_k,w,r}
\stepcode{\(A\gets\{r\}\)}
\stepcode{Start an empty list \(\mathcal C\) of groups.}
\codegap
\stepcode{\textbf{for} \(i=1,\ldots,k\) \textbf{do}}
\begin{scopeblock}
  \stepcode{\(C\gets\varnothing,\quad s\gets 0\)}
  \stepcode{\textbf{for each} \(v\ne r\) in the DFS order of \(F_i\) rooted at \(r\) \textbf{do}}
  \begin{scopeblock}
    \stepcode{\textbf{if} \(w(v)\ge 1/3\) \textbf{then}}
    \begin{scopeblock}
      \stepcode{\(C\gets\varnothing,\quad s\gets 0\)}
    \end{scopeblock}
    \stepcode{Add \(v\) to \(C\).}
    \stepcode{\(s\gets s+w(v)\)}
    \stepcode{\textbf{if} \(s\ge 1/3\) \textbf{then}}
    \begin{scopeblock}
      \stepcode{Add \(C\) to \(\mathcal C\).}
      \stepcode{\(C\gets\varnothing,\quad s\gets 0\)}
    \end{scopeblock}
  \end{scopeblock}
\end{scopeblock}
\codegap
\stepcode{\textbf{while} \(\mathcal C\) is nonempty \textbf{do}}
\begin{scopeblock}
  \stepcode{Choose a vertex \(v\) that belongs to the most groups in \(\mathcal C\).}
  \stepcode{Add \(v\) to \(A\).}
  \stepcode{Remove from \(\mathcal C\) every group that contains \(v\).}
\end{scopeblock}
\stepcode{\textbf{return} \(A\)}
\end{pseudocode}

\begin{lemma}\label{lem:greedy}
The greedy algorithm meets all the groups with
\(O(W\log k)\) vertices, where \(W=\sum_{v\in V}w(v)\).
\end{lemma}
\begin{proof}
To bound the number of vertices we choose, it suffices
to find a low-cost \emph{fractional set cover}.

In set cover, we have items to cover and sets of items
to choose from. Each set has a nonnegative cost.
In fractional set cover, we assign a nonnegative number
to each set. For every item, the numbers on the sets that
contain it must add up to at least one. We multiply the
cost of each set by its assigned number and sum the
results. The goal is to minimize this sum.

The greedy algorithm chooses the set of least cost per
newly covered item. By Young's Theorem~1, if each set
contains at most \(k\) items, the cost of the greedy cover
is at most \(\sum_{j=1}^k 1/j\) times the minimum cost of
a cover. Young notes that the same bound holds for the
minimum cost of a fractional cover.\footnote{Neal E. Young,
\href{https://www.cs.ucr.edu/~neal/publication/Young16SetCover.pdf}{\emph{Greedy Set-Cover Algorithms}},
Theorem~1 (p.~1) and the remark on fractional covers after the proof of Theorem~2 (p.~2).}

The items to cover are the groups. Choosing a vertex \(v\) covers all the groups that contain \(v\). Together, these groups form one set in the set cover problem. Choosing this set costs one. By Lemma~\ref{lem:tree-cover}, it contains at most
\(k\) items. Since every choice costs one, greedy chooses
the vertex that covers the most new groups.

To build a fractional cover for the proof, we assign \(3w(v)\) to the set for \(v\). The algorithm never uses this number. Choosing \(v\) still costs one. For a group \(C\), the numbers
add up to \(3w(C)\ge1\). So we have a fractional cover.
Each vertex contributes \(1\cdot 3w(v)\) to the cost of this fractional cover, even if it belongs to several groups. The total cost is \(3W\), where \(W=\sum_{v\in V}w(v)\). By Young's bound, greedy chooses
at most
\[
  3W\sum_{j=1}^k\frac1j=O(W\log k)
\]
vertices.
\end{proof}

\begin{proof}[Proof of Theorem~\ref{thm:weighted-cut}]
We choose \(r\) and meet every group. By
Lemma~\ref{lem:tree-cover}, every set \(S\) with
\(w(S)>\cut_{F_i}(S)\) in any color contains a vertex of
\(A\). Thus the inequality in Theorem~\ref{thm:weighted-cut}
holds for every set disjoint from \(A\).
By Lemma~\ref{lem:greedy}, we choose at most
\(3W\sum_{j=1}^k 1/j\) vertices besides \(r\), where
\(W=\sum_{v\in V}w(v)\).

Separating the edges by color takes \(O(m+nk)\) time.
In each color, DFS and one pass through the array take
\(O(n)\) time. Store the vertices of each group and the
groups containing each vertex. Since a vertex belongs
to at most \(k\) groups, each collection of lists has
at most \(nk\) entries.

For each vertex, count how many groups we would meet for the first time by choosing it. Keep a list of vertices for each
count from \(0\) to \(k\). Choose a vertex with the largest
count. Each time we meet a group for the first time, decrease
the count of each of its vertices by one and move it to the
corresponding list.

Each move takes constant time with linked lists. We visit
the members of each group only once. The largest count can only go down. If the list for the largest count becomes empty, we search the lists for smaller counts. Over the entire algorithm, we move down at most \(k\) lists. So greedy takes \(O(nk)\) time. The total time and
space are \(O(m+nk)\), counting each addition or comparison
of weights as one operation.
\end{proof}

\subsection{Eliminating negative weights}\label{sec:nonnegative}

We return to \(H\) and the weights in
Definition~\ref{def:initial-weight}. By Section~\ref{sec:reduction},
every dense set \(S\) of \(G\) satisfies
\begin{equation}\label{eq:keep-dense}
  w(S)>\frac{\cut_H(S)}k.
\end{equation}
So \(w(S)>\cut_{F_i}(S)\) in at least one color \(i\).
By Lemma~\ref{lem:total-weight}, the sum of the weights
is at most \(W=2(n/t+u/k)\).

If all weights are nonnegative, we can already apply
Theorem~\ref{thm:weighted-cut}. But some weights may be
negative. If we simply set them to zero, the sum may
exceed \(2(n/t+u/k)\).

Our goal is to find a graph \(J\) on the same vertices as
\(H\). We may add or remove edges and change the weights.
Let \(w'\) be the new weights. We want three properties.
\begin{enumerate}
  \item The edges of each color \(i\) form a tree \(F'_i\)
        rooted at \(r\).
  \item All weights are nonnegative and their sum is at most
        \(W=2(n/t+u/k)\).
  \item Every dense set \(S\) of \(G\) contains a subset
        \(T\) with \(w'(T)>\cut_{F'_i}(T)\) for some color \(i\).
\end{enumerate}

The first two properties let us apply Theorem~\ref{thm:weighted-cut}
and bound the number of vertices we choose. Adding edges of color \(i\) can increase \(\cut_{F'_i}(S)\) enough that \(w'(S)>\cut_{F'_i}(S)\) no longer holds. It is enough to have \(w'(T)>\cut_{F'_i}(T)\) for some \(T\subseteq S\). By Theorem~\ref{thm:weighted-cut}, we then choose a vertex of \(T\) and hence of \(S\).

Suppose \(v\ne r\) and \(w(v)<0\). Our idea is to take
some weight from a neighbor \(y\) and give it to \(v\).
This raises \(w(v)\) and keeps the total fixed.

To see how much we can take, consider a dense set \(S\).
The only way \(w(S)\) can go down is if \(y\in S\) and
\(v\notin S\). In that case \(vy\) has exactly one endpoint
in \(S\). Removing \(vy\) lowers the right side of \eqref{eq:keep-dense} by \(1/k\). If we take at most \(1/k\) from \(y\), then \(w(S)\) drops by at most \(1/k\). So the inequality still holds after we change the two weights and remove the edge.

We still have to choose \(y\). Recall that all \(k\) trees
are rooted at \(r\). In each color, the parent of \(v\)
is its neighbor on the path to \(r\). We choose a color
in which \(v\) is a leaf and let \(y\) be its parent.
Then removing \(vy\) separates only \(v\) from the tree.

\begin{lemma}\label{lem:negative-leaf}
For every vertex \(v\ne r\) with \(w(v)<0\) in
Definition~\ref{def:initial-weight}, there is a color in
which \(v\) is a leaf.
\end{lemma}
\begin{proof}
Since \(w(v)<0\), we have \(\deg_H(v)<2k(1-1/t)<2k\).
In each color \(v\) has an edge to its parent. If it also
had a child in each color, its degree would be at least
\(2k\). So in some color \(v\) has no children.
\end{proof}

\begin{minipage}{\linewidth}
Here is the rule we use in algorithm \textsc{AdjustWeights}.
Let \(H_0\) denote the current graph. We start with \(H_0=H\) and update it each time we remove an edge. For a vertex \(v\ne r\)
with \(w(v)<0\), we do the following.
\begin{enumerate}
  \item In \(H_0\), choose a color \(i\) in which \(v\)
        has a parent \(y\) and no children.
  \item Set \(\delta=\min\{1/k,-w(v)\}\). Subtract
        \(\delta\) from \(w(y)\) and add it to \(w(v)\).
  \item Remove the edge \(vy\) of color \(i\) from \(H_0\).
\end{enumerate}
\end{minipage}

The root can be the parent \(y\) in step~2. But if
\(w(r)\) becomes negative, we cannot raise it by this
rule because \(r\) has no parent. For now, assume that
\(w(r)\) stays nonnegative. We repeat steps~1--3 until
all weights are nonnegative.

Step~3 leaves \(v\) isolated in color \(i\). When the
loop ends, we join each such vertex \(v\) to \(r\) by
an edge of the same color. This gives us \(J\).

Let \(w'\) be the weights at the end of the loop.
Joining vertices to \(r\) leaves these weights unchanged.

After step~2, \(w(v)\) may still be negative, or \(w(y)\) may have become negative. So we need more than Lemma~\ref{lem:negative-leaf}. Each time we choose a vertex of negative weight, it must still have a parent and no children in some color.

\begin{lemma}\label{lem:nonnegative}
Assume \(w(r)\) stays nonnegative. The loop ends after
at most \(kn\) repetitions. At that point all weights
are nonnegative, and every vertex \(v\ne r\) that
became isolated in any color has weight zero.
\end{lemma}
\begin{proof}
For each \(v\ne r\), count the edges to its parents and the edges to its children across all colors in \(H_0\). If two colors give \(v\) the same parent, we count that parent twice. We count children in the same way.
We will show that throughout the loop,
\begin{equation}\label{eq:parents}
  k\,w(v)\ \ge\
  \text{number of children of \(v\)}-\text{number of parents of \(v\)}.
\end{equation}
If \(w(v)<0\), then \eqref{eq:parents} says that \(v\) has more parents than children. In each color, \(v\) has at most one parent. If \(v\) had a child in every color in which it has a parent, it would have at least as many children as parents. So we can choose a color for step~1.

Initially \(v\) has \(k\) parents and at most
\(\deg_H(v)-k\) children. Thus the right side of
\eqref{eq:parents} is at most \(\deg_H(v)-2k\).
By Definition~\ref{def:initial-weight}, the left side is
\(\deg_H(v)-2k+2k/t\).

Now consider one repetition. Only \(y\) and \(v\) change
weights or lose an edge. If \(y\ne r\), it loses a child.
So the right side of \eqref{eq:parents} at \(y\) falls by
one. The left side falls by \(k\delta\le1\).

At \(v\), the right side rises by one because \(v\) loses
a parent. If \(\delta=1/k\), the left side rises by one
too. If \(\delta<1/k\), then \(w(v)\) becomes zero.
Before this step, \(v\) had at least one more parent than
child. So even after losing a parent, the right side is at
most zero. This proves \eqref{eq:parents} in both cases.

Whenever a weight is negative, step~1 is therefore
possible. Each repetition removes one of the \(kn\)
colored edges, so the loop ends after at most \(kn\)
repetitions.

A vertex other than \(r\) becomes isolated in a color
only when we choose it as \(v\). At that step, we add at most \(-w(v)\), so its weight stays at or below zero. Any later increase also stops at zero. Since no weight is negative when the loop ends, this vertex then weighs exactly zero.
\end{proof}

We now use the fact that the vertices we reconnect to \(r\) weigh zero. Once we choose a color, we remove from \(S\) only the vertices reconnected in that color. The resulting subset \(T\) has the same weight as \(S\).

\begin{lemma}\label{lem:dense-subset}
Suppose \(w(r)\) stays nonnegative. Each color in \(J\)
forms a tree rooted at \(r\). The weights \(w'\) are nonnegative
and their sum equals the sum at the start of the loop.
Every dense set \(S\) of \(G\) contains a subset \(T\)
with \(w'(T)>\cut_{F'_i}(T)\) for some color \(i\).
\end{lemma}
\begin{proof}
Each time we remove an edge of color \(i\), we separate
one leaf from the tree of \(r\). So at the end of the loop,
every vertex outside that tree is isolated in color \(i\).
Joining each of them to \(r\) by one edge gives a tree \(F'_i\).

By Lemma~\ref{lem:nonnegative}, all weights are nonnegative
when the loop ends. Their sum stays the same because step~2
adds to \(w(v)\) exactly what it subtracts from \(w(y)\).

Fix a dense set \(S\) of \(G\). Throughout the loop we have
\[
  w(S)>\frac{\cut_{H_0}(S)}k.
\]
Initially this is \eqref{eq:keep-dense}. As we saw above,
when \(S\) loses weight, it loses at most \(1/k\) and
\(\cut_{H_0}(S)\) goes down by one. In all other cases
\(w(S)\) cannot fall and \(\cut_{H_0}(S)\) cannot rise.

At the end of the loop, the weights are \(w'\).
Let \(F_i^0\) be the forest of color \(i\) in \(H_0\).
As in Section~\ref{sec:reduction},
\[
  \frac1k\sum_{i=1}^k\cut_{F_i^0}(S)
  \le \frac{\cut_{H_0}(S)}k < w'(S).
\]
Fix a color \(i\) with \(w'(S)>\cut_{F_i^0}(S)\).

If we now join a vertex of \(S\) to \(r\) in this color,
the new edge has exactly one endpoint in \(S\). So we
may have \(\cut_{F'_i}(S)>\cut_{F_i^0}(S)\).

To form \(T\), leave out of \(S\) the vertices isolated
in \(F_i^0\). They weigh zero by Lemma~\ref{lem:nonnegative}
and have no edges in \(F_i^0\). Thus
\[
  w'(T)=w'(S),\qquad \cut_{F_i^0}(T)=\cut_{F_i^0}(S).
\]
Every new edge of color \(i\) joins \(r\) to a vertex that was isolated in \(F_i^0\). Neither endpoint is in \(T\). So \(\cut_{F'_i}(T)=\cut_{F_i^0}(T)\).

We conclude that
\[
  w'(T)=w'(S)>\cut_{F_i^0}(S)=\cut_{F'_i}(T). \qedhere
\]
\end{proof}

It remains to show how to keep \(w(r)\) nonnegative throughout the loop. Each
time we take weight from \(r\), we take at most \(1/k\)
and remove an edge at \(r\). So we give \(r\) a weight
of \(1/k\) for each of its edges before the loop starts.
Since \(r\notin V\), this leaves \(w(S)\) unchanged for every \(S\subseteq V\).

\begin{lemma}\label{lem:root-weight}
Set \(w(r)=\deg_H(r)/k\) before the loop. Then \(w(r)\)
stays nonnegative.
Throughout the loop,
\[
  \sum_{v\in V\cup\{r\}}w(v)=W=2\left(\frac nt+\frac uk\right).
\]
\end{lemma}
\begin{proof}
We add no edges during the loop. So we take weight from
\(r\) at most \(\deg_H(r)\) times and at most \(1/k\)
each time. Thus \(w(r)\) stays nonnegative.

The proof of Lemma~\ref{lem:total-weight} gives an initial sum of \(2(n/t+u/k)-2(1-1/t)\). By Definition~\ref{def:initial-weight}, setting \(w(r)=\deg_H(r)/k\) adds exactly \(2(1-1/t)\). So the loop starts with a sum of \(2(n/t+u/k)\) and keeps it unchanged.
\end{proof}

Algorithm~3 puts the steps in the order we perform them.
The next lemma states the guarantees we use in the proof
of Theorem~\ref{thm:choose}.

\begin{pseudocode}{3}{AdjustWeights}{H,F_1,\ldots,F_k,w,r,t}
\stepcode{Copy \(H\) to \(H_0\). Let \(F_i^0\) denote the forest of color \(i\) in \(H_0\).}
\stepcode{\(w(r)\gets\deg_H(r)/k\)}
\codegap
\stepcode{\textbf{while} some vertex has negative weight \textbf{do}}
\begin{scopeblock}
  \stepcode{Choose \(v\) with \(w(v)<0\).}
  \stepcode{Choose \(i\) such that \(v\) has a parent \(y\) and no children in \(F_i^0\).}
  \stepcode{\(\delta\gets\min\{1/k,-w(v)\}\)}
  \stepcode{\(w(y)\gets w(y)-\delta\)}
  \stepcode{\(w(v)\gets w(v)+\delta\)}
  \stepcode{Remove the edge \(vy\) of color \(i\) from \(H_0\).}
\end{scopeblock}
\codegap
\stepcode{\(J\gets H_0,\quad w'\gets w\)}
\stepcode{\textbf{for} \(i=1,\ldots,k\) \textbf{do}}
\begin{scopeblock}
  \stepcode{\textbf{for each} \(v\ne r\) isolated in \(F_i^0\) \textbf{do}}
  \begin{scopeblock}
    \stepcode{Add \(vr\) to \(J\) in color \(i\).}
  \end{scopeblock}
  \stepcode{Let \(F'_i\) be the tree of color \(i\) in \(J\).}
\end{scopeblock}
\stepcode{\textbf{return} \((J,F'_1,\ldots,F'_k,w')\)}
\end{pseudocode}

\begin{lemma}\label{lem:reduce}
Given \(H\) and the weights from
Definition~\ref{def:initial-weight}, algorithm \textsc{AdjustWeights}
returns a graph \(J\) on \(V\cup\{r\}\) and weights
\(w'\). They satisfy the following properties.
\begin{enumerate}
  \item Each color \(i\) forms a tree \(F'_i\) rooted at \(r\).
  \item Every weight is nonnegative and
        \(\sum_{v\in V\cup\{r\}}w'(v)=W=2(n/t+u/k)\).
  \item Every dense set \(S\) of \(G\) contains a subset
        \(T\) with \(w'(T)>\cut_{F'_i}(T)\) for some color \(i\).
\end{enumerate}
The algorithm uses \(O(m+nk)\) time and space.
\end{lemma}
\begin{proof}
Lemma~\ref{lem:root-weight} gives the total weight and
shows that \(w(r)\) stays nonnegative. Lemma~\ref{lem:dense-subset}
now gives the three properties.

To find \(v\), keep a list of the vertices with negative
weight. To find \(i\) and \(y\), store the parent of each
vertex and the number of its children in each color.
For each vertex, list the colors in which it has a parent
and no children.

When we remove \(vy\), \(v\) loses its parent in color \(i\) and \(y\) loses one child. We update the lists only for \(v\) and \(y\). With linked lists and pointers to their entries, this takes constant time.
Lemma~\ref{lem:nonnegative} bounds the number of repetitions
by \(kn\). At the end, scan \(V\) once per color to join
vertices with no parent to \(r\).

For exact arithmetic, store \(kt\,w(v)\) for each vertex \(v\). Definition~\ref{def:initial-weight} gives integer values, and resetting \(w(r)\) gives the integer \(t\deg_H(r)\). Each of the
at most \(kn\) repetitions changes two values by at most
\(t\). Since \(t\le n\), each value fits in
\(O(\log(m+nk))\) bits.

Copying the graph and setting up the lists take
\(O(m+nk)\) time and space. The loop and the final steps
take \(O(nk)\) time and space. This gives the claimed bounds.
\end{proof}

% Keep the heading and the restated theorem together.
\ifdim\dimexpr\pagegoal-\pagetotal\relax<15\baselineskip
  \newpage
\fi
\subsection{Proof of Theorem~\ref{thm:choose}}\label{sec:choose-proof}

\begin{restatedchoose}
Let \(G=(V,E)\) be an undirected multigraph with \(n\) vertices and
\(m\) edges. Suppose its edges are partially colored with \(k\) colors,
each color forms a forest, and \(u\) edges are uncolored.
Given this coloring and a positive integer \(t\le n\), algorithm \textsc{ReduceDensity} finds
a set \(A\subseteq V\) such that for every \(S\subseteq V\setminus A\), we have
\[
  e(S)\le k\left(1-\frac{1}{t}\right)|S|.
\]
The size of \(A\) satisfies
\[
  |A|=O\!\left(\left(\frac{n}{t}+\frac{u}{k}\right)\log k\right).
\]
The algorithm uses \(O(m+kn)\) time and space.
\end{restatedchoose}

\begin{proof}
Algorithm~1 first forms \(H\) and assigns the weights in
Definition~\ref{def:initial-weight}. Let \(J\) and \(w'\) be
the graph and weights returned by algorithm \textsc{AdjustWeights}.
By Lemma~\ref{lem:reduce}, each color in \(J\) forms a tree
and every weight is nonnegative. So we can run algorithm \textsc{Choose}
on \(J\) with weights \(w'\) and root \(r\).
Let \(A\) be the set returned by algorithm \textsc{Choose}, with \(r\) removed.

Fix a dense set \(S\) of \(G\). Lemma~\ref{lem:reduce} gives
us a subset \(T\subseteq S\) and a color \(i\) with
\[
  w'(T)>\cut_{F'_i}(T).
\]
By Theorem~\ref{thm:weighted-cut}, algorithm \textsc{Choose} must select a vertex of \(T\). Since \(T\subseteq S\subseteq V\), this vertex is in \(S\) and remains in \(A\) when we remove \(r\). Thus \(A\) meets every dense
set of \(G\). Equivalently, for every \(S\subseteq V\setminus A\),
\[
  e(S)\le k(1-1/t)|S|.
\]

By Lemma~\ref{lem:reduce}, the sum of the weights \(w'\)
is \(W=2(n/t+u/k)\). The starting vertex is \(r\), which
we leave out of \(A\). So Theorem~\ref{thm:weighted-cut} gives
\[
  |A|=O\!\left(\left(\frac nt+\frac uk\right)\log k\right).
\]

Building \(H\) and computing the weights take \(O(m+nk)\)
time and space. By Lemma~\ref{lem:reduce}, so does
algorithm \textsc{AdjustWeights}. The graph \(J\) has \(n+1\) vertices and \(kn+u\) edges. Since \(u\le m\), Theorem~\ref{thm:weighted-cut} gives \(O(m+nk)\) time and space for algorithm \textsc{Choose} as well.
\end{proof}

\section{Finding the forest partition}\label{sec:full}

We now combine the pieces from earlier sections to prove our two main results. Given a colored graph and a parameter $t$, Theorem~\ref{thm:add} (Section~\ref{sec:add}) adds a vertex set $D$. It leaves at most $k(n-1)/t$ edges uncolored, or returns a violating set. From such a partial coloring, Theorem~\ref{thm:choose} (Section~\ref{sec:choose}) finds a small vertex set $A$. Removing $A$ leaves no dense set. Combining these results for a fixed $k$ proves Theorem~\ref{thm:partition}. Binary search over $k$ then proves Theorem~\ref{thm:main}.

We start with Theorem~\ref{thm:partition}, restated here.

\thmPartition*

Two obstacles stand between Theorems~\ref{thm:add} and~\ref{thm:choose} and the bounds of Theorem~\ref{thm:partition}. First, Theorem~\ref{thm:choose} takes $O(m+kn)$ time, and Theorem~\ref{thm:add} depends on $kt|D|$. Both $kn$ and $kt|D|$ can far exceed $m$ when many vertices have small degree. In Section~\ref{sec:peel}, we remove vertices of degree at most $k$ one by one. We stop when every remaining vertex has degree at least $k+1$. The remaining graph satisfies $kn \le 2m$, and we can restore the removed vertices at the end.

Second, we need a complete coloring, not a partial one. Theorem~\ref{thm:add} colors every edge when $2t \ge n$. Calling it directly on all vertices with $2t \ge n$ would make $kt|D|$ as large as $kn^2$. Instead, we work in rounds in Section~\ref{sec:rounds}. We start with $D=V$ and $t=1$. Each round shrinks $D$ while doubling $t$, keeping $t|D| = O(n \log k)$ small.

\subsection{Removing vertices of small degree}\label{sec:peel}

Fix a positive integer $k$. If $k \ge m$, we color the edges directly. Otherwise, we repeatedly remove vertices whose current degree is at most $k$. Lemma~\ref{lem:small-degree} shows that this simplifies the graph without changing whether $k$ forests exist.

\begin{lemma}\label{lem:small-degree}
Let $G=(V,E)$ be a multigraph with $n$ vertices and $m$ edges, and let $k \ge 1$ be an integer.
\begin{enumerate}
  \item If $k \ge m$, a complete coloring of $G$ with $k$ colors can be found in $O(1+m)$ time with no flow calls.
  \item If $k < m$, we can find a subset $V' \subseteq V$ and a removal record in $O(n+m)$ time. Let $G'=G[V']$ be the remaining graph, with $n'=|V'|$ vertices and $m'=|E(G')|$ edges. Then $G'$ has three properties.
  \begin{enumerate}
    \item Every vertex of $G'$ has degree at least $k+1$ in $G'$. If $G'$ is nonempty, then $n' \ge 2$, $kn' \le 2m'$, and $n' \le m'$.
    \item Any complete coloring of $G'$ with $k$ colors extends to a complete coloring of $G$ with $k$ colors in $O(n+m)$ time. If $G'$ is empty, the empty coloring extends in the same time.
    \item Every violating set of $G'$ is a violating set of $G$. If $G$ has a complete coloring with $k$ colors, then so does $G'$.
  \end{enumerate}
\end{enumerate}
\end{lemma}
\begin{proof}
For part~(1), if $m = 0$, we return the empty coloring in constant time. Otherwise, $1 \le m \le k$, so we give each edge a distinct color from $\{1,\dots,m\}$. Each color receives at most one edge. Because $G$ has no loops, a graph with at most one edge has no cycle. Every color is therefore a forest. This takes $O(1+m)$ time and uses no flow calls.

For part~(2), compute the degree of every vertex in $G$ and mark every vertex remaining. Put all vertices of degree at most $k$ into a queue. While the queue is nonempty, pop a vertex $v$, mark it removed, and scan its edges. Record $v$ in the removal record along with all edges between $v$ and vertices still marked remaining. For each saved edge $vu$, decrease the current degree of $u$ by $1$, counting parallel copies separately. If the current degree of $u$ drops to $k$, add $u$ to the queue. When the queue empties, let $V'$ be the remaining vertices. Form $G'=G[V']$, keeping the original vertex names.

Current degrees drop by $1$ at a time. An initially queued vertex starts with degree at most $k$, so any drop puts it strictly below $k$. Every other vertex starts with degree at least $k+1$, so it can drop to $k$ at most once. Thus every vertex enters the queue at most once. Each edge of $G$ is scanned at most twice, once when each endpoint leaves the queue. Building $G'$ and the removal record therefore takes $O(n+m)$ time.

For~(a), each edge to a removed vertex reduced the current degree of its remaining endpoint by $1$. At the end, each vertex of $V'$ therefore has current degree equal to its degree in $G'$. Because no vertex of $V'$ ever entered the queue, every vertex of $G'$ has degree at least $k+1$ in $G'$. Now suppose $G'$ is nonempty, and pick a vertex of $G'$. Because $k \ge 1$, it has at least $k+1 \ge 2$ edges in $G'$. Since $G'$ has no loops, $G'$ has at least one other vertex, so $n' \ge 2$. Summing degrees over $V'$ counts each edge twice, giving
\begin{equation*}
  2m' = \sum_{v \in V'} \deg_{G'}(v) \ge (k+1)n'.
\end{equation*}
Because $k \ge 1$, we have $kn' < (k+1)n' \le 2m'$ and $2n' \le (k+1)n' \le 2m'$. Thus $kn' \le 2m'$ and $n' \le m'$.

For~(b), start with the given coloring of $G'$, or the empty coloring if $G'$ is empty. Restore the vertices from the removal record in reverse order. Each edge outside $G'$ was saved with whichever endpoint was removed first. When we restore a vertex $v$, the vertices already present are those still remaining when $v$ was removed. Thus the saved edges of $v$ are all edges of $G$ between $v$ and the already present vertices. When $v$ entered the queue, its current degree was at most $k$, and degrees only decreased afterwards. So $v$ has at most $k$ saved edges, counting parallel copies.

Give these saved edges distinct colors from $\{1,\dots,k\}$. Each color then gains at most one edge at $v$. Every vertex on a cycle in a multigraph meets at least two edges of that cycle. So no cycle of any color can pass through $v$, and every color stays a forest. By induction over the reverse order, restoring all vertices gives a complete coloring of $G$ with $k$ colors. Processing each removed vertex and each saved edge once takes $O(n+m)$ time.

For~(c), because $G' = G[V']$, every set $S \subseteq V'$ has the same internal edges in $G'$ as in $G$, so $e_G(S) = e_{G'}(S)$. Suppose $S$ is a violating set of $G'$. Then $|S| \ge 2$ and $e_G(S) = e_{G'}(S) > k(|S|-1)$, so $S$ is a violating set of $G$. Conversely, restrict any complete coloring of $G$ to the edges of $G'$. Every subgraph of a forest is a forest, so this gives a complete coloring of $G'$.
\end{proof}

\subsection{The round-based algorithm}\label{sec:rounds}

After removing small-degree vertices with Lemma~\ref{lem:small-degree}, we are left with a nonempty multigraph $G=(V,E)$. It has $n \ge 2$ vertices and $m$ edges, and every vertex has degree at least $k+1$. Algorithm~\ref{alg:partition-rounds} finds either a complete coloring of $G$ with $k$ colors or a violating set.

We first explain the idea of one round, illustrated in Figure~\ref{fig:round-diagram}. Its three steps match the three blocks inside the loop of Algorithm~\ref{alg:partition-rounds}. Each round starts with a vertex set $D \subseteq V$, a complete coloring $c$ of $G-D$, and a positive integer $t$. Initially, $D=V$ and $t=1$. In Step~1, we run Theorem~\ref{thm:add} to add $D$ with parameter $t$. If it does not finish $G$, it leaves at most $k(n-1)/t$ edges uncolored. In that case, Theorem~\ref{thm:add} also tells us that $2t < n$. In Step~2, we run \textsc{ReduceDensity} (Theorem~\ref{thm:choose}) on this partial coloring and $t$. It finds a set $A \subseteq V$ of size $O((n/t)\log k)$ such that $G-A$ has no dense set.

In Step~3, we color all of $G-A$. Step~1 kept every edge of $G-D$ colored. Restricting its coloring to $G-(D\cup A)$ therefore already colors $G-(D\cup A)$. Next, we add $D\setminus A$ inside $G-A$ using Theorem~\ref{thm:add}. Because $G-A$ has no dense set, this call must color all of $G-A$ or return a violating set. If it colors $G-A$, we set $D \gets A$ and double $t$. Doubling $t$ keeps $t|D| = O(n \log k)$ small in every round. After at most $\lceil \log_2 n \rceil$ rounds, we reach $2t \ge n$, and Step~1 must finish.

\begin{pseudocode}{4}{PartitionRounds}{G,k}\label{alg:partition-rounds}
\stepcode{$D \gets V$,\quad $t \gets 1$,\quad $c \gets$ empty coloring of $G - D$}
\codegap
\stepcode{\textbf{repeat}}
\begin{scopeblock}
  \stepcode{Run Theorem~\ref{thm:add} on $G$, vertex set $D$, coloring $c$ of $G - D$, and parameter $t$.}
  \stepcode{\textbf{if} it returns a violating set $S$ or a complete coloring of $G$ \textbf{then return} it.}
  \stepcode{Let $c_1$ be the returned partial coloring of $G$.}
  \codegap
  \stepcode{Run \textsc{ReduceDensity} (Theorem~\ref{thm:choose}) on $G$, coloring $c_1$, and $t$ to obtain $A \subseteq V$.}
  \codegap
  \stepcode{Form $H \gets G - A$ and let $c$ be the restriction of $c_1$ to $G - (D \cup A)$.}
  \stepcode{\textbf{if} some edge of $H$ meets $D \setminus A$ \textbf{then}}
  \begin{scopeblock}
    \stepcode{Run Theorem~\ref{thm:add} on $H$, vertex set $D \setminus A$, coloring $c$ of $H - (D \setminus A)$, and parameter $t$.}
    \stepcode{\textbf{if} it returns a violating set $S$ \textbf{then return} $S$.}
    \stepcode{Let $c$ be the returned complete coloring of $H$.}
  \end{scopeblock}
  \codegap
  \stepcode{$D \gets A$,\quad $t \gets 2t$}
\end{scopeblock}
\end{pseudocode}

\begin{lemma}\label{lem:round-invariant}
Let $G=(V,E)$ be a multigraph with $n \ge 2$ vertices and $m$ edges, and let $k \ge 1$ be an integer. Algorithm~\ref{alg:partition-rounds} runs for at most $\lceil \log_2 n \rceil$ rounds and returns either a complete coloring of $G$ with $k$ colors or a violating set of $G$. At the start of every round, $t|D| = O(n \log k)$.
\end{lemma}
\begin{proof}
Consider one round starting with a set $D \subseteq V$, a complete coloring $c$ of $G-D$, and an integer $t \ge 1$.

In Step~1, we have $n \ge 2 \ge 1$, $D \subseteq V$, and $t \ge 1$. Also, $c$ colors every edge of $G-D$, so Theorem~\ref{thm:add} applies. If it returns a complete coloring or a violating set of $G$, the algorithm returns that answer and stops. Whenever $2t \ge n$, Theorem~\ref{thm:add} leaves no edge uncolored, so the round must stop in Step~1.

Suppose Step~1 does not stop. Then Theorem~\ref{thm:add} returns a partial coloring $c_1$ of $G$ that keeps every edge of $G-D$ colored. Let $u$ be the number of uncolored edges in $c_1$. By Theorem~\ref{thm:add}, we have $1 \le u \le k(n-1)/t$. Because $u \ge 1$, Theorem~\ref{thm:add} implies $2t < n$. Together with $t \ge 1$, this gives $1 \le t \le n$. Thus Theorem~\ref{thm:choose} applies in Step~2 to $G$, $c_1$, and $t$. Since $u \le k(n-1)/t < kn/t$, we have $u/k < n/t$, and hence $n/t + u/k < 2n/t$. Theorem~\ref{thm:choose} therefore returns a set $A \subseteq V$ of size $|A| = O((n/t)\log k)$. It guarantees that $e_G(S) \le k(1-1/t)|S|$ for every $S \subseteq V \setminus A$.

In Step~3, let $H = G-A$. Every edge of $G-(D\cup A)$ lies in $G-D$, so $c_1$ colors it. A subgraph of a forest is a forest. Restricting $c_1$ to $G-(D\cup A)$ therefore gives a complete coloring $c$ of $G-(D\cup A)$. Suppose no edge of $H$ meets $D \setminus A$. Then every edge of $H$ lies in $G-(D\cup A)$, so $c$ is already a complete coloring of $H = G-A$.

Otherwise, $H$ has at least one edge. Because $H$ has no loops, it has $|V(H)| \ge 2 \ge 1$ vertices. We also have $D \setminus A \subseteq V(H)$ and $t \ge 1$, and $c$ completely colors $H-(D\setminus A) = G-(D\cup A)$. For every $S \subseteq V(H) = V \setminus A$, Step~2 gives $e_H(S) = e_G(S) \le k(1-1/t)|S|$. Thus $H$ has no dense set. Theorem~\ref{thm:add} therefore applies to $H$, $D \setminus A$, $c$, and $t$. Because $H$ has no dense set, it returns either a violating set $S$ of $H$ or a complete coloring of $H = G-A$. Suppose it returns a violating set $S$ of $H$. Since $H = G-A$ keeps all edges of $G$ inside $V \setminus A$, we have $|S| \ge 2$ and $e_G(S) = e_H(S) > k(|S|-1)$. So $S$ is a violating set of $G$, and the algorithm stops. Otherwise, the round ends with a complete coloring $c$ of $G-A$.

We use induction on $j \ge 1$ to track the state at the start of round $j$. If the algorithm reaches round $j$, we claim that $D \subseteq V$, $c$ is a complete coloring of $G-D$, and $t = 2^{j-1}$. At $j = 1$, we have $D = V$ and $t = 1$. The graph $G-V$ has no edges, so the empty coloring is complete. Now suppose round $j$ satisfies these three properties and does not stop. By our single-round analysis, it produces $A \subseteq V$ and a complete coloring of $G-A$. Setting $D \gets A$ and doubling $t$ therefore keeps all three properties for round $j+1$.

Next we verify that $t|D| = O(n \log k)$ at the start of every round. By Section~\ref{sec:prelim}, we have $\log k \ge 1$. In round $1$, this gives $t|D| = n \le n \log k$. Each later round replaces $D$ by the set $A$ from Step~2 of the previous round and doubles $t$. Since $|A| = O((n/t)\log k)$ for the previous value of $t$, the new product is $2t|A| = O(n \log k)$. The bound on $|A|$ from Theorem~\ref{thm:choose} depends only on $n$, $t$, and $k$, not on the previous set $D$. Thus the hidden constant does not grow across rounds.

Finally, at round $j = \lceil \log_2 n \rceil$, we have $2t = 2^j \ge n$, so Step~1 must stop. Algorithm~\ref{alg:partition-rounds} therefore runs for at most $\lceil \log_2 n \rceil$ rounds. When it stops, it returns either a complete coloring or a violating set of $G$.
\end{proof}

\subsection{Proof of Theorem~\ref{thm:partition}}\label{sec:proof-partition}

\thmPartition*

\begin{proof}
If $k \ge m$, part~(1) of Lemma~\ref{lem:small-degree} finds a complete coloring of $G$ with $k$ colors in $O(1+m)$ time with no flow calls. Otherwise $k < m$, and part~(2) of Lemma~\ref{lem:small-degree} finds a remaining graph $G'$ in $O(n+m)$ time. The graph $G'$ has $n' \le n$ vertices and $m' \le m$ edges. If $G'$ is empty, part~(2b) extends the empty coloring to a complete coloring of $G$ in $O(n+m)$ time with no flow calls.

Assume now that $G'$ is nonempty. By part~(2a) of Lemma~\ref{lem:small-degree}, we have $n' \ge 2$, $kn' \le 2m'$, and $n' \le m'$. We run Algorithm~\ref{alg:partition-rounds} on $(G', k)$. By Lemma~\ref{lem:round-invariant}, it returns either a violating set $S$ of $G'$ or a complete coloring of $G'$ with $k$ colors. In the first case, $S$ is a violating set of $G$ by part~(2c) of Lemma~\ref{lem:small-degree}. In the second case, part~(2b) extends the coloring to a complete coloring of $G$ in $O(n+m)$ time.

It remains to bound the flow arcs and other work of Algorithm~\ref{alg:partition-rounds} on $G'$. At the start of any round, Lemma~\ref{lem:round-invariant} gives $t|D| = O(n' \log k)$. Because $kn' \le 2m'$, multiplying by $k$ gives
\begin{equation*}
  kt|D| = O(kn' \log k) = O(m' \log k).
\end{equation*}
Since $n' \le m'$ and $\log k \ge 1$, both $m' + kt|D|$ and $n' + m' + kt|D|$ are $O(m' \log k)$. We bound the three steps of one round.
\begin{itemize}
  \item \emph{Step~1.} By Theorem~\ref{thm:add}, the call on $G'$ uses $O((m' + kt|D|)\log n') = O(m' \log k \log n')$ flow arcs in total. Its other work takes $O((n' + m' + kt|D|)\log n') = O(m' \log k \log n')$ time. Checking whether any edge stays uncolored takes $O(m')$ time.
  \item \emph{Step~2.} By Theorem~\ref{thm:choose}, \textsc{ReduceDensity} makes no flow calls. Because $kn' \le 2m'$, it runs in $O(m' + kn') = O(m')$ time.
  \item \emph{Step~3.} Mark $A$ and $D$ in boolean arrays and scan $G'$ once. This builds $H = G' - A$, the set $D \setminus A$, and the restricted coloring of $G' - (D \cup A)$. The same scan checks whether any edge of $H$ meets $D \setminus A$. Since $n' \le m'$, this takes $O(n' + m') = O(m')$ time. Suppose Step~3 calls Theorem~\ref{thm:add} on $H$. The graph $H$ has at most $n'$ vertices and $m'$ edges, so $\log |V(H)| \le \log n'$. We also have $|D \setminus A| \le |D|$. Theorem~\ref{thm:add} therefore uses $O((m' + kt|D|)\log n') = O(m' \log k \log n')$ flow arcs. Its other work takes $O((n' + m' + kt|D|)\log n') = O(m' \log k \log n')$ time.
\end{itemize}
Each round therefore uses $O(m' \log k \log n')$ flow arcs and $O(m' \log k \log n')$ other work. By Lemma~\ref{lem:round-invariant}, there are at most $\lceil \log_2 n' \rceil = O(\log n')$ rounds. Across all rounds, this gives $O(m' \log k \log^2 n')$ flow arcs and $O(m' \log k \log^2 n')$ other work. Since $n' \le m' \le m$, we have $\log n' \le \log m$. Thus all rounds use $O(m \log k \log^2 m)$ flow arcs and $O(m \log k \log^2 m)$ other work. Adding the $O(n+m)$ time from Lemma~\ref{lem:small-degree} gives $O(n + m \log k \log^2 m)$ total other work.
\end{proof}

\subsection{From flow arcs to running time}\label{sec:arcs-to-time}

Theorem~\ref{thm:partition} bounds the total number of arcs across all minimum-cost flow networks. It does not state a running time directly, because the algorithm solves many flow problems of different sizes. Lemma~\ref{lem:arcs-to-time} shows that a total of $A$ arcs takes $A^{1+o(1)}$ flow time overall.

\begin{lemma}\label{lem:arcs-to-time}
Suppose an algorithm solves a collection of feasible minimum-cost flow networks using Lemma~\ref{lem:mincost}. Each network has $a \ge 1$ arcs, and its integer costs, capacities, and supplies are bounded in magnitude by a fixed polynomial in $a$. Let $A$ be the sum of the arc counts over all calls. Then the total flow time is $A^{1+o(1)}$ (or $0$ if no call is made). If $m \ge 1$ and $A = O(m \log^c m)$ for a constant $c \ge 0$, then the total flow time is $m^{1+o(1)}$.
\end{lemma}
\begin{proof}
If no call is made, the flow time is $0$, which proves both claims. Assume now that $A \ge 1$. For each integer $a \ge 1$, let $f(a)$ be the worst-case time per arc of Lemma~\ref{lem:mincost} on a valid network with $a$ arcs. By Lemma~\ref{lem:mincost}, $f(a) = a^{o(1)}$.

Fix any $\varepsilon > 0$. Because $f(a) = a^{o(1)}$, there is an integer $a_0 \ge 1$ such that $f(a) \le a^{\varepsilon}$ for all $a \ge a_0$. The threshold $a_0$ depends only on $\varepsilon$. Let $C_{\varepsilon} = \max_{1 \le a < a_0} f(a)$, or $C_{\varepsilon} = 0$ if $a_0 = 1$. Then $C_{\varepsilon}$ is a finite nonnegative constant. Every solved network has $1 \le a \le A$ arcs. If $a < a_0$, then $f(a) \le C_{\varepsilon}$. If $a \ge a_0$, then $f(a) \le a^{\varepsilon} \le A^{\varepsilon}$. Thus $f(a) \le \max\{C_{\varepsilon}, A^{\varepsilon}\}$ for every call. Summing $a \cdot f(a)$ over all calls gives a total flow time of at most
\begin{equation*}
  A \cdot \max\{C_{\varepsilon}, A^{\varepsilon}\}.
\end{equation*}
When $A$ is large enough that $A^{\varepsilon} \ge C_{\varepsilon}$, this is at most $A^{1+\varepsilon}$. Because $\varepsilon > 0$ was arbitrary, the total flow time is $A^{1+o(1)}$.

Now suppose $m \ge 1$ and $A = O(m \log^c m)$ for a constant $c \ge 0$. Fix any $\varepsilon > 0$. Replacing $\varepsilon$ by $\varepsilon/2$ in the previous paragraph bounds the total flow time by $A \cdot \max\{C_{\varepsilon/2}, A^{\varepsilon/2}\}$. Since $A \ge 1$ and $C_{\varepsilon/2} \ge 0$, we have $\max\{C_{\varepsilon/2}, A^{\varepsilon/2}\} \le (C_{\varepsilon/2} + 1) A^{\varepsilon/2}$. The total flow time is therefore at most
\begin{equation*}
  (C_{\varepsilon/2} + 1) A^{1+\varepsilon/2}
  = O\bigl(m^{1+\varepsilon/2} (\log m)^{c(1+\varepsilon/2)}\bigr).
\end{equation*}
Here $\varepsilon > 0$ and $c$ are fixed. For all large enough $m$, the hidden constant and logarithmic factor are at most $m^{\varepsilon/2}$. The total flow time is then at most $m^{1+\varepsilon}$. Since $\varepsilon > 0$ was arbitrary, the total flow time is $m^{1+o(1)}$.
\end{proof}

Applying Lemma~\ref{lem:arcs-to-time} to Theorem~\ref{thm:partition} gives $O(n) + m^{1+o(1)}$ total time for a fixed $k$. If $k \ge m$, the algorithm solves no flow problem and takes $O(1+m)$ time. Now suppose $k < m$. Since $k \ge 1$, we have $m \ge 2$ and $\log k \le \log m$. Every flow network is built by Theorem~\ref{thm:star} and meets the hypotheses of Lemma~\ref{lem:mincost}, as verified in Section~\ref{sec:star}. By Theorem~\ref{thm:partition}, the networks have $O(m \log k \log^2 m) = O(m \log^3 m)$ arcs in total. Lemma~\ref{lem:arcs-to-time} with $c = 3$ bounds the total flow time by $m^{1+o(1)}$. Because $\log^3 m = m^{o(1)}$, the $O(n + m \log^3 m)$ other work is also $O(n) + m^{1+o(1)}$.

\subsection{Proof of Theorem~\ref{thm:main}}\label{sec:proof-main}

\thmMain*

\begin{proof}
If $m = 0$, the arboricity is $0$ and the empty partition is optimal in constant time. Assume now that $m \ge 1$. Read the vertex list to set up a marker array in $O(n)$ time. Scan the edges to mark their endpoints in $O(m)$ time. Form $G'$ on the marked vertices with edge set $E$. Each of the $m$ edges has two endpoints, so $G'$ has at most $2m$ vertices. Dropping isolated vertices neither creates nor destroys cycles. Thus $G'$ has the same forest partitions and the same arboricity $a(G)$ as $G$. Every violating set of $G'$ has the same internal edges in $G$, so it is also a violating set of $G$. We also have $1 \le a(G) \le m$. Zero forests cannot cover $E$ because $m \ge 1$. Giving each edge its own color forms $m$ forests because $G$ has no loops. A partition into $k$ forests exists exactly when $k \ge a(G)$, since any extra colors can be left unused.

We find $a(G)$ by binary search over $k \in \{1,\dots,m\}$. For each candidate $k$, we run Theorem~\ref{thm:partition} on $(G', k)$. Maintain a range $[\ell, r]$ containing $a(G)$ and a saved partition of $E$ into $r$ forests. Start with $\ell = 1$, $r = m$, and one color per edge. While $\ell < r$, test the midpoint $k = \lfloor (\ell + r)/2 \rfloor$. If Theorem~\ref{thm:partition} returns $k$ forests, save them and set $r \gets k$, since $a(G) \le k$. Otherwise, it returns a violating set $S$ of $G'$, which is also a violating set of $G$. Any $k$ forests can cover at most $k(|S|-1) < e_G(S)$ edges inside $S$. Hence $a(G) \ge k + 1$, and we set $\ell \gets k + 1$. Each test shrinks the gap $r - \ell$ to at most $\lfloor (r - \ell)/2 \rfloor$. After at most $\lceil \log_2 m \rceil$ tests, we reach $\ell = r = a(G)$. The saved partition into $r = a(G)$ forests is then optimal. When $a(G) > 1$, the last step that raises $\ell$ to $a(G)$ tests $k = a(G) - 1$. Its violating set certifies that $a(G) - 1$ forests do not suffice.

Building $G'$ and the initial partition takes $O(n+m)$ time. Each of the $O(\log m)$ tests runs Theorem~\ref{thm:partition} on $G'$ with at most $2m$ vertices and $m$ edges. Because $\ell < r \le m$, each tested midpoint satisfies $1 \le k < m$, so $\log k \le \log m$. By Theorem~\ref{thm:partition}, each call uses $O(m \log k \log^2 m) = O(m \log^3 m)$ flow arcs and $O(2m + m \log k \log^2 m) = O(m \log^3 m)$ other work. Summing over all $O(\log m)$ calls gives $O(m \log^4 m)$ flow arcs and other work. Every flow network is created by Theorem~\ref{thm:star} and meets the hypotheses of Lemma~\ref{lem:mincost}, as verified in Section~\ref{sec:star}. Lemma~\ref{lem:arcs-to-time} with $c = 4$ therefore bounds the total flow time by $m^{1+o(1)}$. Because $\log^4 m = m^{o(1)}$, the $O(m \log^4 m)$ other work is also $m^{1+o(1)}$. Adding the $O(n+m)$ setup time gives $O(n) + m^{1+o(1)}$ total time.
\end{proof}

\paragraph{AI Use Statement.}
This work resulted from extensive interaction between the authors and OpenAI's GPT-6 Astra in Pro mode, with the authors providing suggestions and critically checking the model's responses through iterative exchanges. The authors directed the process and evaluated the proposed ideas and arguments. Lean files formalizing the main theorem are available on GitHub at \url{https://github.com/mahdi-jfri/ArboricityAlmostLinear}.

The algorithm went through several versions. After the $m^{4/3+o(1)}$-time algorithm of Gholami et al.~\cite{GHJ26}, we first obtained, with the model, a randomized $m^{7/6+o(1)}$-time algorithm for simple graphs. That algorithm was very complicated, and we could not fully understand it despite considerable effort. With longer runs, the same model improved it to $m^{1+o(1)}$ time within the same framework. We then worked to understand this algorithm and, again with the model, greatly simplified it into its present form. After this simplification, the same model made the algorithm deterministic.

The writing, including the structure of the lemmas and proofs, still needs work. The underlying algorithm, however, is relatively simple and can be understood. We had to release this version in a rush and will improve the writing in a later version. The authors care about this problem and have spent a lot of effort on understanding the algorithm.

\clearpage
\printbibliography

@article{NashWilliams,
  author        = {Nash-Williams, C. St. J. A.},
  doi           = {10.1112/jlms/s1-39.1.12},
  journal       = {Journal of the London Mathematical Society},
  number        = {1},
  pages         = {12},
  title         = {Decomposition of finite graphs into forests},
  volume        = {39},
  year          = {1964}
}

@inproceedings{van2023deterministic,
  author        = {Jan van den Brand and Li Chen and Rasmus Kyng and Yang P. Liu and Richard Peng and Maximilian Probst Gutenberg and Sushant Sachdeva and Aaron Sidford},
  bibsource     = {dblp computer science bibliography, https://dblp.org},
  booktitle     = {64th IEEE Annual Symposium on Foundations of Computer Science, FOCS 2023, Santa Cruz, CA, USA, November 6-9, 2023},
  doi           = {10.1109/FOCS57990.2023.00037},
  pages         = {503--514},
  publisher     = {IEEE},
  title         = {A Deterministic Almost-Linear Time Algorithm for Minimum-Cost Flow},
  url           = {https://doi.org/10.1109/FOCS57990.2023.00037},
  year          = {2023}
}

@article{Edmonds,
  author        = {Edmonds, Jack},
  doi           = {10.6028/jres.069B.004},
  journal       = {J. Res. Nat. Bur. Standards Sect. B},
  number        = {1--2},
  pages         = {67--72},
  title         = {Minimum partition of a matroid into independent subsets},
  url           = {https://nvlpubs.nist.gov/nistpubs/jres/69B/jresv69Bn1-2p67_A1b.pdf},
  volume        = {69B},
  year          = {1965}
}

@inproceedings{cen2025fast,
  author        = {Ruoxu Cen and Henry L. Fleischmann and George Z. Li and Jason Li and Debmalya Panigrahi},
  bibsource     = {dblp computer science bibliography, https://dblp.org},
  booktitle     = {66th IEEE Annual Symposium on Foundations of Computer Science, FOCS 2025, Sydney, Australia, December 14-17, 2025},
  doi           = {10.1109/FOCS63196.2025.00050},
  pages         = {964--982},
  publisher     = {IEEE},
  title         = {Fast Algorithms for Graph Arboricity and Related Problems},
  url           = {https://doi.org/10.1109/FOCS63196.2025.00050},
  year          = {2025}
}

@misc{fleischmann2026directedglobalminimumcut,
  author        = {Henry Fleischmann and Jason Li and Thatchaphol Saranurak and Benyu Wang},
  eprint        = {2610.10898v2},
  eprintclass   = {cs.DS},
  eprinttype    = {arXiv},
  title         = {Directed Global Minimum Cut in Almost-Linear Time},
  url           = {https://arxiv.org/abs/2610.10898v2},
  year          = {2026}
}

@misc{chandrasekaran2026canonical,
  author        = {Karthekeyan Chandrasekaran and Harshul Sagar},
  eprint        = {2611.08466v1},
  eprintclass   = {cs.DS},
  eprinttype    = {arXiv},
  title         = {Canonical Cut Hierarchy in Almost-Linear Time via Reduction to Max-Flow},
  url           = {https://arxiv.org/abs/2611.08466v1},
  year          = {2026}
}

@misc{GHJ26,
  author        = {Iman Gholami and Mohammad T. Hajiaghayi and Mahdi JafariRaviz and Alireza Kaviani and Soheil Mohammadkhani and AmirMohammad Shahrezaei},
  eprint        = {2610.13937v2},
  eprinttype    = {arXiv},
  title         = {Constructive arboricity in almost-linear time for dense graphs},
  url           = {https://arxiv.org/abs/2610.13937v2},
  year          = {2026}
}

@misc{Terao26,
  author        = {Tatsuya Terao},
  eprint        = {2612.01707v1},
  eprinttype    = {Hexagon},
  title         = {Almost-Linear-Time Algorithms for Graphic Matroid Intersection and Constructive Arboricity},
  url           = {https://hexagonmath.org/2612.01707v1},
  year          = {2026}
}

@misc{Zhou26,
  author        = {Z. Zhou},
  eprint        = {2611.08256},
  eprinttype    = {arXiv},
  title         = {Minimum-cost $k$-arborescence packing in $\widetilde{O}(km+k^4n)$ time},
  url           = {https://arxiv.org/abs/2611.08256},
  year          = {2026}
}

@inproceedings{gabow1991matroid,
  author        = {Gabow, Harold N.},
  booktitle     = {Proceedings of the 23rd Annual ACM Symposium on Theory of Computing, May 5-8, 1991, New Orleans, Louisiana, USA},
  doi           = {10.1145/103418.103436},
  editor        = {Cris Koutsougeras and Jeffrey Scott Vitter},
  pages         = {112--122},
  publisher     = {ACM},
  title         = {A Matroid Approach to Finding Edge Connectivity and Packing Arborescences},
  url           = {https://doi.org/10.1145/103418.103436},
  year          = {1991}
}

@article{gabow1992forests,
  author        = {Gabow, Harold N. and Westermann, Herbert H.},
  bibsource     = {dblp computer science bibliography, https://dblp.org},
  doi           = {10.1007/BF01758774},
  journal       = {Algorithmica},
  pages         = {465--497},
  title         = {Forests, Frames, and Games: Algorithms for Matroid Sums and Applications},
  url           = {https://doi.org/10.1007/BF01758774},
  volume        = {7},
  year          = {1992}
}

@article{gabow1998graphic,
  author        = {Gabow, Harold N.},
  doi           = {10.1006/jagm.1997.0904},
  journal       = {Journal of Algorithms},
  number        = {1},
  pages         = {48--86},
  title         = {Algorithms for graphic polymatroids and parametric {$\bar{s}$}-sets},
  volume        = {26},
  year          = {1998}
}

@inproceedings{arkhipov2026faster,
  author        = {Pavel A. Arkhipov and Vladimir Kolmogorov},
  bibsource     = {dblp computer science bibliography, https://dblp.org},
  booktitle     = {Proceedings of the 2026 Annual ACM-SIAM Symposium on Discrete Algorithms, SODA 2026, Vancouver, BC, Canada, January 11-14, 2026},
  doi           = {10.1137/1.9781611978971.148},
  editor        = {Kasper Green Larsen and Barna Saha},
  pages         = {4023--4042},
  publisher     = {SIAM},
  title         = {Faster algorithms for packing forests in graphs and related problems},
  url           = {https://doi.org/10.1137/1.9781611978971.148},
  year          = {2026}
}

@article{picard1982network,
  author        = {Picard, Jean-Claude and Queyranne, Maurice},
  bibsource     = {dblp computer science bibliography, https://dblp.org},
  doi           = {10.1002/NET.3230120206},
  journal       = {Networks},
  number        = {2},
  pages         = {141--159},
  title         = {A network flow solution to some nonlinear {0-1} programming problems, with applications to graph theory},
  url           = {https://doi.org/10.1002/net.3230120206},
  volume        = {12},
  year          = {1982}
}

@incollection{edmonds1973edge,
  address       = {New York},
  author        = {Edmonds, Jack},
  booktitle     = {Combinatorial Algorithms (Courant Computer Science Symposium 9, New York University, 1972)},
  editor        = {Rustin, Randall},
  pages         = {91--96},
  publisher     = {Algorithmics Press},
  title         = {Edge-disjoint branchings},
  year          = {1973}
}

@article{berczi2010packing,
  author        = {B{\'e}rczi, Krist{\'o}f and Frank, Andr{\'a}s},
  journal       = {RIMS K{\^o}ky{\^u}roku Bessatsu},
  pages         = {1--31},
  title         = {Packing arborescences},
  url           = {https://www.kurims.kyoto-u.ac.jp/~kenkyubu/bessatsu/open/B23/pdf/B23_001.pdf},
  volume        = {B23},
  year          = {2010}
}

@inproceedings{blikstad2023fast,
  author        = {Blikstad, Joakim and Mukhopadhyay, Sagnik and Nanongkai, Danupon and Tu, Ta-Wei},
  bibsource     = {dblp computer science bibliography, https://dblp.org},
  booktitle     = {Proceedings of the 55th Annual ACM Symposium on Theory of Computing, STOC 2023, Orlando, FL, USA, June 20-23, 2023},
  doi           = {10.1145/3564246.3585219},
  editor        = {Barna Saha and Rocco A. Servedio},
  pages         = {1229--1242},
  publisher     = {ACM},
  title         = {Fast Algorithms via Dynamic-Oracle Matroids},
  url           = {https://doi.org/10.1145/3564246.3585219},
  year          = {2023}
}

@inproceedings{quanrud2024faster,
  author        = {Quanrud, Kent},
  bibsource     = {dblp computer science bibliography, https://dblp.org},
  booktitle     = {Proceedings of the 2024 ACM-SIAM Symposium on Discrete Algorithms, SODA 2024, Alexandria, VA, USA, January 7-10, 2024},
  doi           = {10.1137/1.9781611977912.82},
  editor        = {David P. Woodruff},
  pages         = {2305--2336},
  publisher     = {SIAM},
  title         = {Faster exact and approximation algorithms for packing and covering matroids via push-relabel},
  url           = {https://doi.org/10.1137/1.9781611977912.82},
  year          = {2024}
}

@article{chiba1985arboricity,
  author        = {Chiba, Norishige and Nishizeki, Takao},
  bibsource     = {dblp computer science bibliography, https://dblp.org},
  doi           = {10.1137/0214017},
  journal       = {SIAM J. Comput.},
  number        = {1},
  pages         = {210--223},
  title         = {Arboricity and Subgraph Listing Algorithms},
  url           = {https://doi.org/10.1137/0214017},
  volume        = {14},
  year          = {1985}
}

@article{eppstein1994arboricity,
  author        = {Eppstein, David},
  bibsource     = {dblp computer science bibliography, https://dblp.org},
  doi           = {10.1016/0020-0190(94)90121-X},
  journal       = {Inf. Process. Lett.},
  number        = {4},
  pages         = {207--211},
  title         = {Arboricity and Bipartite Subgraph Listing Algorithms},
  url           = {https://doi.org/10.1016/0020-0190(94)90121-X},
  volume        = {51},
  year          = {1994}
}

@article{barenboim2010sublogarithmic,
  author        = {Barenboim, Leonid and Elkin, Michael},
  bibsource     = {dblp computer science bibliography, https://dblp.org},
  doi           = {10.1007/S00446-009-0088-2},
  journal       = {Distributed Comput.},
  number        = {5--6},
  pages         = {363--379},
  title         = {Sublogarithmic distributed {MIS} algorithm for sparse graphs using Nash-Williams decomposition},
  url           = {https://doi.org/10.1007/s00446-009-0088-2},
  volume        = {22},
  year          = {2010}
}

\end{document}